\documentclass[11pt]{article}
\pdfoutput=1
\usepackage{jheppub} 
\usepackage{amsmath,amssymb,epsfig,amsfonts}
\usepackage{epsf}
\usepackage{makeidx}
 \usepackage{slashed}
    \usepackage{verbatim} 
    \usepackage{float}
    \restylefloat{table}
    \usepackage{pdflscape}
    \usepackage{tikz}
    \usetikzlibrary{arrows.meta,calc}
    \usepackage{pifont}
    \usepackage{array}
    \usepackage{booktabs}
    \usepackage{youngtab}
    \usepackage{multirow}
    \usepackage{xcolor}
    \usepackage{ulem}
    \usepackage{cleveref}
    \usepackage{tensor}
    \usepackage{todonotes}
    \usepackage{mathrsfs}
    \usepackage{changepage}
    \usepackage{anyfontsize}
   \usepackage{caption}
\usepackage{orcidlink}

\makeatletter

\newcommand{\be}{\begin{equation}}
\newcommand{\ee}{\end{equation}}
\newcommand{\ba}{\begin{aligned}}
\newcommand{\ea}{\end{aligned}}

\newcommand{\dd}{\mathrm{d}}
\newcommand{\D}{\mathcal{D}}
\newcommand{\me}{\mathrm{e}}
\newcommand{\ii}{\mathrm{i}}
\newcommand{\vol}{\mathrm{vol}}
\newcommand{\Vol}{\mathrm{Vol}}

\newcommand{\ls}{\ell_s}
\newcommand{\lp}{\ell_{p}}
\newcommand{\del}{\partial}
\newcommand{\nn}{\nonumber}

\newcommand{\hook}{\mathbin{\rule[.2ex]{.4em}{.03em}\rule[.2ex]{.03em}{.9ex}}}

\makeatother

\renewcommand{\tilde}{\widetilde}
\renewcommand{\hat}{\widehat}
\renewcommand{\bar}{\overline}

\renewcommand{\Re}{\operatorname{Re}}

\DeclareMathOperator{\Ric}{Ric}

\newcommand{\Z}{\mathbb{Z}}

\newcommand{\R}{\mathbb{R}}
\newcommand{\CP}{\mathbb{CP}}

\newcommand{\mb}[1]{\mathbf{#1}}

\newcommand{\mf}[1]{\mathfrak{#1}}

\newcommand{\cC}{\mathcal{C}}
\newcommand{\cD}{\mathcal{D}}
\newcommand{\cE}{\mathcal{E}}
\newcommand{\cF}{\mathcal{F}}
\newcommand{\cG}{\mathcal{G}}

\newcommand{\cJ}{\mathcal{J}}

\newcommand{\cL}{\mathcal{L}}

\newcommand{\cN}{\mathcal{N}}

\newcommand{\cR}{\mathcal{R}}
\newcommand{\cS}{\mathcal{S}}

\newcommand{\cU}{\mathcal{U}}

\newcommand{\cX}{\mathcal{X}}
\newcommand{\cY}{\mathcal{Y}}

\newcommand{\vv}{\mathtt{v}}

\newcommand{\e}{{\rm e}}
\newcommand{\E}{{\rm E}}
\newcommand{\g}{\mf{g}}
\newcommand{\rd}{{\rm d}}

\newcommand{\ph}[1]{\phantom{#1}}

\newcommand{\rlambda}{{\color{black}\lambda}}

\DeclareMathAlphabet{\mathpzc}{OT1}{pzc}{m}{it}
\newcommand{\curly}[1]{\ensuremath{\mathpzc{#1}}}

\begin{document}

\baselineskip=18pt  
\numberwithin{equation}{section}  
\allowdisplaybreaks  


%
%


\thispagestyle{empty}


\vspace*{1cm} 
\begin{center}
{\fontsize{16pt}{23pt}\selectfont\textbf{Probe brane localization in AdS/CFT}\vspace{0mm}}

\vspace{3mm}
 
 \renewcommand{\thefootnote}{}
\begin{center}
 \fontsize{14pt}{23pt}\selectfont{Pietro Benetti Genolini,\textsuperscript{1 \orcidlink{0000-0002-2479-375X}}
 Christopher Couzens,\textsuperscript{2 \orcidlink{0000-0001-9659-8550}}
 and  Alice L\"uscher\textsuperscript{~3,4 \orcidlink{0009-0001-8231-3080}}
 
 }

\end{center}

 \vspace*{.5cm} 
${}^1$\fontsize{12pt}{14pt}\selectfont{{ Département de Physique Théorique, Université de Genève,\\ 24 quai Ernest-Ansermet, 1211 Genève, Suisse}}

 \vspace*{.25cm} 

${}^2$\fontsize{12pt}{14pt}\selectfont{{ Mathematical Institute, University of Oxford,\\ 
Woodstock Road, Oxford, OX2 6GG, U.K.}}

 \vspace*{.25cm} 

${}^3$\fontsize{12pt}{14pt}\selectfont{{ Dipartimento di Fisica e Astronomia ``Galileo Galilei'', Università di Padova,\\
Via Marzolo 8, 35131 Padova, Italy}}

 \vspace*{.25cm} 

${}^4$\fontsize{12pt}{14pt}\selectfont{{ INFN, Sezione di Padova, Via Marzolo 8, 35131 Padova, Italy}}
  
 {\tt {}}

\end{center}

\renewcommand{\thefootnote}{\arabic{footnote}}
 
\begin{center} {\bf Abstract } 
\end{center}

The classical on-shell actions of supersymmetric probe branes in ten- and eleven-dimensional supergravity capture important physical information, {such as} non-perturbative corrections to the superconformal index, giant graviton expansions, and the holographic duals of Wilson loops and defects.  Computing these quantities, however, usually requires an explicit solution, and few are known. In this paper, using equivariant localization, we develop a uniform method for evaluating these actions that bypasses this problem. On a probe brane preserving supersymmetry,  the action can be written in terms of spinor bilinears. Working in the uplift of a gauged supergravity, these bilinears factorize into lower-dimensional and internal bilinears and it follows that the actions depend only on global and fixed point data. Applying our formalism in different setups in type IIB and eleven-dimensional supergravity, we recover known results, and we make new predictions for various probe brane actions, including in backgrounds with no known explicit solutions.

\newpage

\tableofcontents
\printindex




\newpage

\section{Introduction}

Supersymmetric black holes in AdS can be studied entirely within gauged supergravity, where the on-shell action of a complexified saddle reproduces the leading large $N$ behaviour of the superconformal index of the dual field theory, e.g.\ \cite{Cabo-Bizet:2018ehj, Choi:2018hmj, Benini:2018ywd}.
The index itself, however, has a richer structure: it receives exponentially suppressed corrections \cite{Aharony:2021zkr}, and admits giant graviton expansions \cite{Imamura:2021ytr, Gaiotto:2021xce, Murthy:2022ien}.
These effects are invisible in the lower-dimensional theory, and they come from probe branes wrapping cycles of the ten- or eleven-dimensional uplift. 

Supersymmetry gives a method for computing the probe brane action without an explicit solution since supersymmetric supergravity solutions carry an equivariant structure \cite{BenettiGenolini:2023kxp}. 
The Killing spinor defines a Killing vector $K$, and the Killing spinor equation implies that suitable polyforms, built from bilinears in the Killing spinor and from the fluxes, are equivariantly closed with respect to $K$ (which is a consequence of the closure of superforms on supersymmetric backgrounds, as shown in four dimensions in \cite{Galli:2026lsl}), so their integrals localize \cite{BV:1982, Atiyah:1984px}.
Our main observations, put forward in \cite{BenettiGenolini:2026hmz}, are that firstly $\kappa$-symmetry ties probe branes to the same {bilinears}, and that these naturally split into lower-dimensional and internal bilinears in the uplift.
Indeed, on a supersymmetric brane, $\kappa$-symmetry identifies the volume form with the pullback of a bilinear, a generalized calibration \cite{Gutowski:1999tu, Martucci:2011dn}, and implies that $K$ is tangent to the worldvolume.
This structure allows us to phrase the action, including the Wess--Zumino term, as the integral of $\vartheta \wedge \Lambda$, where $\vartheta$ is any one-form with $\vartheta(K) = 1$ and $\Lambda$ is a closed form built from the ten- or eleven-dimensional bilinears and the potentials.
We further evaluate the integral of $\vartheta \wedge \Lambda$ using equivariant localization on the leaf space defined by the action of $K$ on the brane \cite{Goertsches:2015vga}.
On product cycles, it factorizes into the product of an integral of the gauged supergravity fields and bilinears, which depends only on data at the fixed points and closed orbits of the Killing vector and on the chemical potentials, and the contact volume of the wrapped cycle in the internal Sasaki--Einstein space, which depends only on the Reeb vector and the toric data.
Importantly, none of this is specific to black holes or to the index. Instead our construction offers a universal way to study probe branes in supergravity backgrounds given by the uplift of lower-dimensional supergravity solutions; it applies equally to D-branes and M-branes, and finally, while built in Lorentzian signature, it naturally incorporates a continuation to Euclidean.
This is particularly valuable because few supersymmetric solutions are known in closed form: the localized action depends only on data at the fixed points and closed orbits of $K$, which are largely determined by the topology and the boundary conditions, so it can be evaluated assuming only that a solution exists.

In this paper, we illustrate this structure both in type IIB and M-theory. We show that the brane action reduces to lower-dimensional data on the uplift of any supersymmetric solution of minimal gauged supergravity in five or four dimensions on a Sasaki--Einstein manifold, and on the uplift of supersymmetric solutions of five-dimensional STU gauged supergravity.
So, the same construction gives the actions of surface defects \cite{Chen:2023lzq} and interfaces, of M2-branes dual to Wilson loops \cite{Farquet:2013cwa, Farquet:2014bda}, of membrane instantons contributing to sphere partition functions and indices \cite{Gautason:2025per, Kurlyand:2026yke, BenettiGenolini:2026gjn, Peng:2026udd} and further subleading corrections.

In type IIB supergravity on a toric Sasaki--Einstein five-manifold, this recovers and extends the results of \cite{BenettiGenolini:2026hmz} for D3-branes on the Kerr--Newman-AdS$_5$ black hole: the instantons that give the $\me^{-N}$ corrections to the index \cite{Aharony:2021zkr}, instantons wrapping the horizon, and surface defects \cite{Chen:2023lzq}. 
Here we explain in detail how to derive them from $\kappa$-symmetry directly, showing that these are the only supersymmetric product cycles in absence of worldvolume flux, and allowing us to consider arbitrary supersymmetric solutions. In particular, the simplest case is thermal AdS$_5$, where the same branes give the classical weights of the giant graviton expansion. 
A brane wrapping a closed orbit $\gamma$ of the Killing vector times a cycle of R-charge $R$ has action
\begin{equation}
\label{eq:Intro_S_R}
    S = 2\pi \frac{R \Delta_R}{\omega_\gamma} \, ,
\end{equation}
with $\Delta_R$ the chemical potential conjugate to $R$ and $\omega_\gamma$ the weight of the Killing vector on $\gamma$: on the horizon this is an instanton, and on the thermal circle, where $\omega_\gamma = 2\pi\ii$, $\me^{\ii S} = \me^{\Delta_R R}$ is the Boltzmann weight of a giant graviton.
In general, a brane is an instanton when the thermal circle shrinks on its worldvolume, and otherwise it is the continuation of a Lorentzian brane that extends in time: a state, such as a giant graviton, when its cycle is compact, and a defect when it reaches the conformal boundary.

We also apply the formalism to study probe branes in five-dimensional gauged STU supergravity. 
This is a consistent truncation of type IIB on a five-sphere with three gauge fields. 
Few relevant analytic complexified solutions are known: for instance, the general black hole with two angular momenta and three charges \cite{Wu:2011gq}, whose supersymmetric and extremal limit is the black hole of \cite{Kunduri:2006ek}, has been continued to a complex supersymmetric saddle only for equal angular momenta \cite{Cassani:2019mms}.
However, in contrast with minimal gauged supergravity \cite{Kunduri:2006uh, Grover:2013hja}, it may be possible to have non-spherical horizons as well, in which case, though, no explicit metrics are known. This makes the method of equivariant localization even more relevant, and we consider D3-branes probing bubbling solitons, black rings, black lenses and black saddles.
One of the interesting aspects that arises from this analysis is that the action for probe branes on compact divisors can be obtained by taking a derivative of the on-shell action of the background solution with respect to a chemical potential, or a magnetic flux. 
This supports the recent interpretation of supersymmetric five-dimensional actions being controlled by anomalies \cite{Bobev:2015kza,Cabo-Bizet:2018ehj,Cassani:2021fyv,Colombo:2025ihp,Gaar:2026nqq,Cassani:2026teb,BenettiGenolini:2026cdw,Hristov:2026uxs}. 
The derivative relation then fixes the actions of branes on compact divisors in terms of the same anomaly data, at subleading order in $N$. This supports the interpretation of these branes as order-$N$ objects conjugate to the equivariant parameters, whose actions are controlled by the anomaly rather than by the details of the solution.

In eleven-dimensional supergravity on a Sasaki--Einstein seven-manifold the supersymmetric product cycles are more varied. 
First, M2-branes on a two-cycle of the four-dimensional spacetime times a Reeb orbit behave as strings coupled to the dual of the graviphoton. Their action localizes onto the nuts of the Killing vector: in AdS$_4$ it reproduces the circular Wilson loop of ABJM theory \cite{Farquet:2013cwa, Farquet:2014bda}, and in black hole and further toric backgrounds it provides new results for various holographic probes.
Second, M2-branes on Sasakian three-cycles are supersymmetric at the nuts \cite{Gautason:2025per}, where they are the membrane instantons of \cite{Kurlyand:2026yke, BenettiGenolini:2026gjn, Wang:2026ziv}.
Third, M5-branes with vanishing worldvolume flux are supersymmetric only where the Killing vector is null. On a closed orbit of the Killing vector times a five-cycle their action is again given by \eqref{eq:Intro_S_R}: on the Kerr--Newman-AdS$_4$ black hole it reproduces the M5-brane of \cite{Suh:2026ikt} and extends it to any toric SE$_7$, and in thermal AdS$_4$ it gives the Boltzmann weight of an M5-brane giant graviton \cite{McGreevy:2000cw, Beccaria:2023cuo, Chen:2026fpe}.
Finally, M5-branes on a three-cycle in each factor are interfaces, which on the Kerr--Newman-AdS$_4$ saddle wrap the equatorial hypersurface and have a renormalized action quadratic in the chemical potential. 

A recent development close to our approach is \cite{Hristov:2026avm}, which expresses the actions of M2-branes in BPS backgrounds and of D3-branes in the five-form sector as instances of relative equivariant pairings, following \cite{BenettiGenolini:2026cdw, BenettiGenolini:2026gjn}, evaluated by equivariant volumes \cite{Martelli:2023oqk} under extension and boundary assumptions, and conjectures a formula for M5-branes. 
The two approaches are complementary. Here the calibration and its splitting into lower-dimensional bilinears determine both which product cycles are supersymmetric and their action on the uplift of an arbitrary solution. For M5-branes, the calibration form turns out to be a Chern--Simons-type partner of the square of the M2-brane one, which {may underlie} the proposal of \cite{Hristov:2026avm, Hristov:2026uxs}.

\medskip

Taken together, the results of this paper show that the action of a supersymmetric probe brane depends on the same equivariant data that fix the on-shell action of the underlying background: the weights of the supersymmetric Killing vector and the values of the spinor bilinears at its fixed sets, which are expressed in terms of the chemical potentials, together with the contact volume of the internal cycle.
The construction relies only on the splitting of the higher-dimensional Killing spinor bilinears into lower-dimensional and internal ones, so we expect it to extend to probes on other consistent truncations to AdS$_{d+1}$ spaces for various $d$, where the equivariant structure has been studied \cite{BenettiGenolini:2023ndb, Martelli:2023oqk, Colombo:2023fhu, BenettiGenolini:2023yfe, Suh:2024asy, Couzens:2024vbn, Couzens:2025ghx, BenettiGenolini:2025icr, Colombo:2025ihp, Park:2025fon, Colombo:2025yqy, Couzens:2025nxw, Couzens:2026qne, Galli:2026lsl, Couzens:2026xmi, BenettiGenolini:2026cdw, Gregory:2026qna, Gaar:2026gmo, Gregory:2026yiq, Chae:2026klj}, including the case of solutions of four-dimensional gauged supergravity with matter \cite{BenettiGenolini:2024kyy, BenettiGenolini:2024lbj, BenettiGenolini:2024hyd}, and ungauged supergravity, relevant for asymptotically flat solutions, where the on-shell action also localizes \cite{Cassani:2024kjn, Cassani:2025iix, Cassani:2026teb, Cassani:2026njv}.
We also remark that our analysis is classical, and even when the probe brane action is non-vanishing, the one-loop fluctuations can make the brane contribution vanish, as for the M5-brane instantons of \cite{Lin:2026uzp}.

\medskip

The paper is organized as follows.
In section \ref{sec:5d_Minimal}, we consider supersymmetric solutions of type IIB supergravity with a SE$_5$ internal factor. We review the uplift of five-dimensional minimal gauged supergravity, decompose the ten-dimensional Killing spinor and its bilinears into five-dimensional and Sasaki--Einstein ones, and derive the generalized calibration and supersymmetric product cycles from $\kappa$-symmetry. We then review the computations of the D3-brane actions considered in \cite{BenettiGenolini:2026hmz}, and extend them to giant gravitons.
In section \ref{sec:5d_STU}, we extend this analysis for the consistent truncation of type IIB supergravity on $S^5$ that reduces to the five-dimensional STU gauged supergravity model.
Finally, in section \ref{sec:4d_Minimal} we follow the same steps in eleven dimensions, for four-dimensional minimal gauged supergravity uplifted on a Sasaki--Einstein seven-manifold, with M2- and M5-branes.
The supergravity and spinor conventions, including the definitions of the bilinears, together with the ones for Sasaki--Einstein manifolds, are reviewed in appendix \ref{app:Spinors}.
Appendix \ref{sec:toric} contains details on how toric symmetry can be used to simplify the localization integrals in dimensions $4, 5$ and $7$. Finally, the technical details of the STU derivations are relegated to appendix \ref{app:STUprobes}.

\section{Probes in the uplift of \texorpdfstring{$5d$}{5d} minimal on \texorpdfstring{SE$_5$}{SE5}}
\label{sec:5d_Minimal}

We begin by considering D3-branes probing supersymmetric solutions of type IIB supergravity that uplift solutions of five-dimensional minimal gauged supergravity on a Sasaki--Einstein five-fold.
We present the $5+5$ ansatz, splitting the ten-dimensional spinor and hence the relevant bilinears to five-dimensional ones.
We then review the calibration condition for D3-branes probing these geometries, use it to express the brane action in terms of spinor bilinears, and finally compute it using equivariant localization for various geometries.

\subsection{Type IIB supergravity}
\label{subsec:IIB_Generalities}

We consider a subclass of supersymmetric solutions of ten-dimensional type IIB supergravity, whose only non-trivial fields are the metric and self-dual RR five-form flux $\cF = \rd \cC$. Our conventions are spelled out in appendix \ref{app:IIB}.

Supersymmetric solutions support two Majorana--Weyl spinors satisfying generalized Killing spinor equations, and the conditions for a solution to preserve supersymmetry can be efficiently packaged using polyforms \cite{Tomasiello:2011eb}. Let 
\begin{equation}
    \Phi=\sum_{k}\Phi_k\, ,
\end{equation}
with $k$ ranging over the odd numbers and 
\begin{equation}
\label{eq:IIB_Phik}
    \Phi_k =(-1)^{\big\lfloor \tfrac{k}{2} \big\rfloor}\frac{1}{k!} \bar{\varepsilon}_1 \Gamma_{M_1...M_k}\varepsilon_2 \, \dd x^{M_1}\wedge...\wedge \dd x^{M_k}\, .
\end{equation}
This is the bi-spinor $\slashed{\Phi}=32 \, \varepsilon_2\otimes \bar{\varepsilon}_1$ after using the Clifford map.
In addition to the above polyform, one introduces the vector field and one-form:
\begin{align}
    \label{eq:Kdefs}
    K &= \frac{1}{2}( \bar{\varepsilon}_1 \Gamma^M \varepsilon_1 + \bar{\varepsilon}_2\Gamma^M\varepsilon_2)\partial_{M} = \frac{1}{2} \overline{\varepsilon} \Gamma^M \varepsilon \, \partial_M \, , \\ \nn 
    \widetilde{K} &= \frac{1}{2}( \bar{\varepsilon}_1 \Gamma_M \varepsilon_1 - \bar{\varepsilon}_2\Gamma_M\varepsilon_2)\dd x^{M}  = \frac{1}{2} \Re \left[ \overline{\varepsilon^c}\Gamma_M \varepsilon \, \rd x^M \right] \, .
\end{align}
The vector field $K$ is a Killing vector and is a symmetry of the full solution. 
Supersymmetry implies that these forms satisfy various algebraic and differential relations.
With our assumptions for the non-vanishing fields, the relevant ones are
\begin{align}\label{eq:IIB_Forms_Relations}
	&g(K,K) = -g^{-1}(\widetilde{K},\widetilde{K})\leq0 \, , \qquad \rd \tilde{K} = 0 \, , \nn \\ 
	&K \hook \Phi_3 = 0 \, , \qquad \cL_K \Phi_3 = 0 \,  , \qquad \rd\Phi_3 = - K \hook \cF \, .
\end{align}
The additional conditions that a supersymmetric solution must satisfy can be found in \cite{Legramandi:2018qkr} for the timelike case and in \cite{Tomasiello:2011eb} for the null case. In the following we will only require the above conditions to compute the on-shell brane actions.
These are the same assumptions as in \cite{Couzens:2026xmi} which localized the ten-dimensional action.

\medskip

We further specialize to supersymmetric solutions that are fibrations of a Sasaki--Einstein five-manifold over an asymptotically locally AdS$_5$ space solving the equations of motion of $5d$ minimal gauged supergravity. That is, we consider the metric and five-form
\begin{align}
\label{eq:10d_Split_Metric}
    \rd s^2_{(10)} &= L^2 \left( \rd s^2(M_5) + \eta_A^2 + \rd s^2(B_4) \right) \, , \qquad \eta_A \equiv \eta - A \, , \nn \\
    \cF &= L^4 \left( - 4 \vol(M_5) + 2 J \wedge J \wedge \eta_A + F \wedge J \wedge \eta_A - J \wedge *_5 F \right) \, .
\end{align}
Here we have written the metric on SE$_5$ as a $U(1)$ foliation over the K\"ahler--Einstein base $B_4$, with contact form $\eta$ and $\rd\eta = 2J$, as in appendix \ref{app:SasakiEinstein}, normalized so that the Ricci-form potential $P$ satisfies $\rd P = 6J$, and $L$ is the AdS radius fixed by the flux quantization condition
\begin{equation}
\label{eq:IIB_Flux}
    N = \frac{1}{(2\pi \ell_s)^4} \int_{{\rm SE}_5} \cF = \frac{4 L^4 \Vol(\mathrm{SE}_5)}{(2\pi\ls)^4} \, .
\end{equation}
This ansatz solves the equations of motion of type IIB supergravity \eqref{eq:IIB_EOMs} if and only if the metric and the Abelian gauge field $A$ on $M_5$ solve the equations of motion of $5d$ minimal gauged supergravity that are reviewed in appendix \ref{subsec:5d_Minimal} (here we take $\g=1$ and $\rlambda = \sqrt{3}/2$) 
\cite{Buchel:2006gb, Gauntlett:2007ma}.
A four-form potential with $\cF = \rd\cC$ is
\begin{align}
    \label{eq:Csplit}
    &\cC = L^4 \left( \cC^{\rm bulk} + \cC^A \right) \, , \nn \\
    &\cC^{\rm bulk} = - 4 \, \Xi_4 - \frac{1}{3} \eta \wedge P \wedge J \, , \quad \rd\Xi_4 = \vol(M_5) \, , \nn \\ 
    &\cC^A = - \frac{1}{2} \eta \wedge \left( 2 A \wedge J + *_5 F + A \wedge F \right) \, .
\end{align}

\medskip

We construct a ten-dimensional Weyl spinor $\varepsilon$ compatible with the bosonic ansatz as
\begin{equation}
\label{eq:IIB_Spinor_Decomposition}
    \varepsilon = \epsilon \otimes \chi \otimes \Theta \, ,
\end{equation}
where $\epsilon$ and $\chi$ are five-dimensional spinors, respectively on $M_5$ and SE$_5$, and $\Theta$ is an auxiliary spinor necessary for the dimensions to match. 
Similarly, we decompose the $10d$ $\Gamma$ matrices as 
\begin{equation}
\label{eq:IIB_Clifford_Split}
    \Gamma_M = \begin{cases}
        \gamma_m \otimes \mb{1}_4 \otimes \sigma_1 \, , & M = m = 0, \dots, 4 \, , \\
        \mb{1}_4 \otimes \rho_a \otimes \sigma_2 \, , & M = a + 4 = 5, \dots, 9 \, ,
    \end{cases}
\end{equation}
where $\gamma_m$ generate Cliff$(1,4)$, $\rho_a$ generate Cliff$(5,0)$, and $\sigma_{1,2}$ are Pauli matrices. 
Correspondingly, we split the intertwiner $A_{10} = \gamma_0 \otimes \mb{1} \otimes \sigma_1$, and we choose the frame
\begin{equation}
\label{eq:IIB_Frame}
    \E^m = \e^m \, , \ m = 0, \dots, 4\, ,  \qquad \E^{a+4} = \e^a(B_4) \, , \ a=1, \dots 4 \, , \qquad \E^{9} = \eta_A \, ,
\end{equation}
where $\e^m$ is a frame for the metric on $M_5$ and $\e^a(B_4)$ is a frame for the metric on $B_4$. 
Then $\varepsilon$ solves the ten-dimensional supersymmetry equations if and only if $\epsilon$ solves the supersymmetry equations of five-dimensional minimal gauged supergravity \eqref{eq:app_5d_KSE}, $\chi$ is a Killing spinor on SE$_5$ \eqref{eq:app_KSE_SE}, and $\Theta = (1,0)$ \cite{Buchel:2006gb, Gauntlett:2007ma}.

With this spinor ansatz, the Majorana--Weyl projections are
\begin{equation}
\label{eq:10dspinors}
    \varepsilon_1 = \frac{1}{2} \left( \epsilon \otimes \chi \otimes \Theta + \epsilon^c \otimes \chi^c \otimes \Theta \right) \, , \qquad \varepsilon_2 = \frac{1}{2\ii} \left( \epsilon \otimes \chi \otimes \Theta - \epsilon^c \otimes \chi^c \otimes \Theta \right) \, ,
\end{equation}
and we can substitute these into the ten-dimensional bilinears \eqref{eq:Kdefs}. In terms of the bilinears on the two five-dimensional factors, we find 
\begin{equation}
\label{eq:Kin5}
    K = \frac{1}{2L} \left( V + \alpha \, \xi \right) \, , \qquad K^\flat = \frac{L f}{2} \left( \eta - \sigma \right) \, .
\end{equation}
Here $f \equiv \ii\bar\epsilon\epsilon$, $V^\flat \equiv \bar\epsilon\gamma_{(1)}\epsilon$ and $\cX \equiv -\bar\epsilon\gamma_{(2)}\epsilon$ are bilinears of the five-dimensional Killing spinor, with $\langle V, V\rangle = -f^2$. We focus on the timelike class, $f \neq 0$, and define
\begin{equation}
\label{eq:main_5d_sigma0}
    \sigma_0 \equiv - f^{-2}V^\flat \, , \qquad \sigma \equiv f\sigma_0 + A \, ,
\end{equation}
while $\xi$, $\eta$ and $J$ are the Reeb vector, the contact form and the transverse K\"ahler form of SE$_5$ (for more details, see the appendices \ref{app:Bilinears_5d} and \ref{app:SasakiEinstein}).
Note that the isomorphism $\flat$ on the left-hand side of the second equation uses the ten-dimensional metric \eqref{eq:10d_Split_Metric}.
The constant $\alpha$ enters through $V \hook A$, so the split of $K$ into $V$ and $\xi$ depends on the gauge, but $K$ is null for every $\alpha$. 
It is only in the five-dimensional \textit{supersymmetric} gauge (imposing $\alpha = 0$) that one finds $K \propto V$. Remarkably, the one-form $\sigma$, introduced in \cite{Colombo:2025ihp} to localize the five-dimensional on-shell action, emerges directly from the ten-dimensional bilinear. 

The second one-form $\widetilde{K}$ in \eqref{eq:Kdefs} vanishes identically for the spinor ansatz \eqref{eq:10dspinors}. Moreover, the ten-dimensional Killing spinor is uncharged under $K$, $\cL_K \varepsilon = 0$, which fixes the weights of $K$ and will give the constraint on the chemical potentials for the black hole. A discussion on this for type IIA, which can be adapted suitably to the present setup, can be found in appendix B of \cite{Couzens:2026xmi}. 

For the polyform \eqref{eq:IIB_Phik}, only the term $\epsilon \otimes \chi \otimes \Theta$ times its conjugate contributes to the three-form part, since the cross terms involve bilinears that vanish. Using the relations among the three-form bilinears {in appendices \ref{app:Bilinears_5d} and \ref{app:SasakiEinstein}}, the three-form becomes
\begin{equation}
\label{eq:Phi3in5}
    {\Phi_3} = \frac{L^3}{2} \left( \sigma - \eta \right) \wedge \left( f J - \cX \right) \, .
\end{equation}
Again, the gauge field originally appearing through $\eta_A$ has been absorbed in $\sigma$.

\subsection{D3-brane calibration and action}
\label{subsec:IIB_D3_Brane_Calibration_Action}

We now introduce supersymmetric D3-branes probing the backgrounds just described.
The formalism of \cite{Martucci:2011dn} provides a covariant way of evaluating the on-shell action of a supersymmetric D-brane directly from the Killing spinor bilinears.  
The general construction allows for electric and magnetic worldvolume fluxes, which we set to zero. This is consistent, since with vanishing NS-NS three-form and only self-dual five-form the worldvolume gauge field is not sourced, and furthermore in a real background it is required by supersymmetry because both one-form bilinears $\Phi_1$ and $\widetilde{K}$ vanish.\footnote{D3-branes with worldvolume flux, such as those dual to Wilson loops in symmetric representations \cite{Drukker:2005kx}, preserve different supercharges.}
This substantially simplifies the analysis.

The action of a probe D3-brane wrapping a four-dimensional submanifold $\Sigma_4$, with vanishing worldvolume field strength and $g_s = 1$, is 
\begin{equation}
\label{eq:action}
    S_{\rm D3} = - T_{\rm D3} \int_{\Sigma_4} \left( \vol_{\Sigma_4} - \cC \right) \, , \qquad T_{\rm D3}= \frac{1}{(2\pi)^3 \ls^4} \, ,
\end{equation}
where $\vol_{\Sigma_4}$ is the volume form of the induced metric.
A bosonic configuration preserves supersymmetry generated by $\varepsilon$ if and only if it satisfies the $\kappa$-symmetry condition \cite{Bergshoeff:1997kr}, which reads 
\begin{equation}
\label{eq:IIB_kappa_Symmetry}
    \Gamma_{\rm D3}\varepsilon_2 = \pm \varepsilon_1 \, , \qquad \Gamma_{\mathrm{D3}}=\frac{1}{4! \sqrt{-\det g}}\epsilon^{a_1...a_4}\partial_{a_1}X^{M_1}...\partial_{a_4}X^{M_4}\Gamma_{M_1...M_4}\, .
\end{equation}
One sign corresponds to the D3-brane with the action \eqref{eq:action}, the other to the anti-D3-brane. 
For the former, taking bilinears, $\kappa$-symmetry implies the generalized calibration conditions in equation (4.6) of \cite{Martucci:2011dn}, which for $\widetilde{K} = 0$ read
\begin{equation}
\label{eq:IIB_calib}
    (\vartheta \wedge \Phi_3)|_{\Sigma_4} = \vartheta(K) \, \vol_{\Sigma_4} \quad \text{$\forall$ one-form } \vartheta \, , \qquad (v \hook \Phi_5)|_{\Sigma_4} = 0 \quad \text{$\forall$ vector } v \, .
\end{equation}
The first condition, which in \cite{Martucci:2011dn} is written as $(\rd X^M \wedge \Psi)|_{\Sigma_4} = K^M \vol_{\Sigma_4}$, has three consequences. First, $K$ is tangent to ${\Sigma_4}$: taking $\vartheta$ to vanish on $T{\Sigma_4}$ gives $\vartheta(K) = 0$, and from now on we assume that $K$ doesn't vanish on ${\Sigma_4}$. 
Second, it fixes the orientation of ${\Sigma_4}$: with the opposite orientation, it is the anti-D3-brane that is supersymmetric. 
Third, it allows us to identify $\vol_{\Sigma_4}$ with the pullback of a differential form.
To treat the Wess--Zumino term in the same way, we write $\cC|_{\Sigma_4} = \vartheta \wedge (K \hook \cC)|_{\Sigma_4}$ for any one-form $\vartheta$ with $\vartheta(K) = 1$.
Overall
\begin{equation}
\label{eq:D3_Action_Lambda}
    S_{\rm D3} = - T_{\rm D3} \int_{\Sigma_4} \vartheta \wedge \Lambda_3 \, , \qquad \Lambda_3 \equiv \Phi_3 - K \hook \cC \, , \qquad \vartheta(K) = 1 \, .
\end{equation}
Here $\vartheta$ plays the role of a connection for the foliation of ${\Sigma_4}$ by the orbits of $K$, and only its normalization $\vartheta(K) = 1$ enters. 
In a gauge with $\cL_K \cC = 0$, $\Lambda_3$ is closed and basic, because of \eqref{eq:IIB_Forms_Relations}.
Thus, the generalized calibration condition makes the action computable by localization using the methods described in \cite{Goertsches:2015vga}.

Moreover, since $\Lambda_3$ is basic, the integrand restricted to ${\Sigma_4}$ does not depend on the choice of $\vartheta$, as long as $\vartheta(K) = 1$. In later sections, we focus on the timelike class of five-dimensional supergravity solutions and choose $\vartheta = 2 L\sigma_0$, where $\sigma_0$ is defined in \eqref{eq:main_5d_sigma0} (see also the discussion around \eqref{eq:5d_app_Def_sigma0}). {This is the class that we studied in \cite{BenettiGenolini:2026hmz}.}

Finally, for $\cL_K \vartheta = 0$, the action is invariant under deformations of ${\Sigma_4}$ through $K$-invariant submanifolds, since on a $K$-invariant five-chain $\rd(\vartheta \wedge \Lambda_3) = \rd\vartheta \wedge \Lambda_3$ has vanishing contraction with $K$. The action thus pairs the basic class of $\Lambda_3$ with the quotient ${\Sigma_4}/K$, rather than with the homology class of ${\Sigma_4}$. For example, for SE$_5 = S^5$, a D3-brane on $\gamma \times S^3$, with $\gamma$ a closed orbit of $V$, and $S^3$ a Reeb-invariant submanifold of $S^5$, has non-zero action although $H_3(S^5) = 0$, because the quotient of $S^3$ by the Reeb vector, $\CP^1$, is non-trivial in $H_2(\CP^2)$.

\medskip

We can now describe the classes of submanifolds that the D3-brane can wrap while preserving supersymmetry.
With $K$ tangent, since $V$ is not vanishing, the tangent planes of a product cycle are of type $(1+3)$, $(2+2)$, $(3+1)$ or $(4+0)$. As we show presently, only the first and third are supersymmetric, namely the planes
\begin{equation}
\label{eq:D3_TangentPlanes}
    \mathrm{span}\{V\} \oplus \mathrm{span}\{\xi, u, J u\} \, , \qquad \mathrm{span}\{V, w, \cX w\} \oplus \mathrm{span}\{\xi\} \, ,
\end{equation}
where $u \perp \xi$, $w \perp V$, and $J$ and $\cX$ act as the complex structures of the K\"ahler bases of SE$_5$ and $M_5$. 
{For toric $M_5$ and SE$_5$, these are tangent to a closed orbit of $V$ times a torus-invariant three-cycle in SE$_5$, or to a torus-invariant three-cycle in $M_5$ times a closed Reeb orbit.}

To show the claim, we consider the Clifford products on the decomposed Clifford algebra.
We write $\psi \equiv \epsilon \otimes \chi \otimes \Theta$, to write $\varepsilon_1$ and $\varepsilon_2$ in \eqref{eq:10dspinors} as combinations of $\psi$ and $\psi^c = \epsilon^c \otimes \chi^c \otimes \Theta$. On a plane of type $(p+q)$, \eqref{eq:IIB_Clifford_Split} gives
\begin{equation}
\label{eq:IIB_GammaD3_Split}
    \Gamma_{\rm D3} = \gamma_{(p)} \otimes \rho_{(q)} \otimes \sigma_1^p\sigma_2^q \, ,
\end{equation}
where $\gamma_{(p)}$ and $\rho_{(q)}$ are the Clifford products on the two factors (along oriented orthonormal frames), and $\Theta = (1,0)$ is an eigenvector of $\sigma_1^p\sigma_2^q$ for $p + q = 4$. So $\Gamma_{\rm D3}\psi$ is again a product, and it lies in the span of $\psi$ and $\psi^c$, as required by \eqref{eq:IIB_kappa_Symmetry}, only if either $\gamma_{(p)}\epsilon \propto \epsilon$ and $\rho_{(q)}\chi \propto \chi$, or $\gamma_{(p)}\epsilon \propto \epsilon^c$ and $\rho_{(q)}\chi \propto \chi^c$.

The Fierz identities give
\begin{equation}
\label{eq:IIB_EigenRelations}
    V^m \gamma_m \epsilon \propto \epsilon \, , \qquad  w^m (\cX w)^n\gamma_m\gamma_n\epsilon \propto \epsilon \, , \qquad \xi^a\rho_a\chi = \chi \, , \qquad u^a(Ju)^b \rho_a \rho_b \chi \propto \chi
\end{equation}
for any $\epsilon$ and $\chi$.
Also, for $w \perp V$ and $u \perp \xi$, the spinors $w^m\gamma_m\epsilon$ and $u^a\rho_a\chi$ are orthogonal to $\epsilon, \epsilon^c$ and to $\chi, \chi^c$, and $\rho_{(3)}\chi \propto \chi$ and $w_1^m w_2^n \gamma_m \gamma_n\epsilon \propto \epsilon$ hold exactly on the planes calibrated by the bilinears $\eta \wedge J$ and $\cX$, namely $\mathrm{span}\{\xi, u, Ju\}$ and complex lines.

Since $K$ is tangent to the brane worldvolume, the first factor necessarily contains $V$. For $(1+3)$ planes, $\gamma_{(1)} \propto V^m\gamma_m$, so we need $\rho_{(3)}\chi \propto \chi$, which singles out $\mathrm{span}\{\xi, u, Ju\}$. For $(3+1)$ planes, by the above $\rho_{(1)}\chi$ is never along $\chi^c$, and is along $\chi$ only for the Reeb direction, so we need $\gamma_{(3)}\epsilon \propto \epsilon$, that is $w_1^m w_2^n \gamma_m \gamma_n\epsilon \propto \epsilon$ for the two directions orthogonal to $V$, which singles out $\mathrm{span}\{V, w, \cX w\}$. For $(2+2)$ planes, $\gamma_{(2)}\epsilon \propto w^m \gamma_m \epsilon$ is orthogonal to $\epsilon$ and $\epsilon^c$, and for $(4+0)$ planes $\gamma_{(4)} \propto n^m\gamma_m$, with $n \perp V$ the normal to the plane in $M_5$, so neither type is supersymmetric.

On the two planes \eqref{eq:D3_TangentPlanes}, the relations \eqref{eq:IIB_EigenRelations} give $\Gamma_{\rm D3}\psi = \zeta\psi$ with $\zeta = \pm\ii$ (each normalized factor except $\xi^a\rho_a$ squares to $-1$).
Since $\Gamma_{\rm D3}$ is a real combination of the $\Gamma_M$, it commutes with charge conjugation, so $\Gamma_{\rm D3}\psi^c = \zeta^*\psi^c = -\zeta\psi^c$. With \eqref{eq:10dspinors}, $\Gamma_{\rm D3}\varepsilon_2 = \frac{\zeta}{2\ii}(\psi + \psi^c) = -\ii\zeta\,\varepsilon_1 = \pm\varepsilon_1$, which is \eqref{eq:IIB_kappa_Symmetry}, with the sign fixed by the orientation. Both planes are therefore supersymmetric for any $\epsilon$ and $\chi$, and both conditions in \eqref{eq:IIB_calib} hold. 

Finally, the supersymmetry of these planes, \eqref{eq:IIB_kappa_Symmetry} and its implication of \eqref{eq:IIB_calib}, are pointwise polynomial equations in the spinor components, so they continue to hold on the complexified saddles we are interested in,\footnote{Only this implication is used in what follows. The converse, from \eqref{eq:IIB_calib} to \eqref{eq:IIB_kappa_Symmetry}, again relies on the positivity of a spinors inner product, which requires a real background and a timelike direction along ${\Sigma_4}$ \cite{Martucci:2011dn}, so it is lost on complexified saddles, where we impose \eqref{eq:IIB_kappa_Symmetry} directly.} whereas the exclusion of other supersymmetric product planes uses the positivity of a Hermitian inner product on spinors, which is established for real backgrounds.

\medskip

We now have everything we need to evaluate the probe brane action \eqref{eq:D3_Action_Lambda} on supersymmetric cycles \eqref{eq:D3_TangentPlanes}.
As already mentioned, we take $\vartheta = 2{L}\sigma_0$. The Lagrangian is then $(2{L}\sigma_0 \wedge \Phi_3 - \cC)|_{\Sigma_4}$, which we evaluate using \eqref{eq:Phi3in5} and \eqref{eq:Csplit} and restrict to the supersymmetric wrappings i.e.\ $(1+3)$ and $(3+1)$.
\begin{itemize}
    \item For ${\Sigma_4} = \gamma \times \Sigma_3$, with $\gamma \subset M_5$ a closed orbit of $V$ and $\Sigma_3 \subset$ SE$_5$ a torus-invariant three-cycle,
    \begin{equation}
        \left( 2{L}\sigma_0 \wedge \Phi_3 - \cC \right)\big|_{1+3} 
        = - \frac{{L^4}}{2} \sigma \wedge \eta \wedge \rd\eta \, .
    \end{equation}
    
    \item For ${\Sigma_4} = \Sigma_3 \times L_I$, with $\Sigma_3 \subset M_5$ a torus-invariant three-cycle and $L_I \subset$ SE$_5$ a closed Reeb orbit, the $(3+1)$ component is $L^4(\sigma_0 \wedge \cX - \frac{1}{2}*_5 F - \frac{1}{2} A \wedge F) \wedge \eta$. Eliminating $\cX$ and $V^\flat = - f^2 \sigma_0$, and using $\sigma_0 \wedge (V \hook *_5 F) = *_5 F - V \hook (\sigma_0 \wedge *_5 F)$, one finds
    \begin{equation}
    \label{eq:Lagrangian_3plus1}
        \left( 2{L}\sigma_0 \wedge \Phi_3 - \cC \right)\big|_{3+1} = {L^4}\left[ - \frac{1}{2} \sigma \wedge \rd\sigma + \frac{1}{2} \rd \left( f \sigma_0 \wedge A \right) - \frac{1}{2} V \hook \left( \sigma_0 \wedge *_5 F \right) \right] \wedge \eta \, .
    \end{equation}
    The last term vanishes on $\Sigma_3$, since its contraction with $V$, which is tangent to $\Sigma_3$, vanishes. The exact term contributes $\frac{1}{2}\int_{\partial\Sigma_3} f\sigma_0 \wedge A \int_{L_I} \eta$, which vanishes for compact $\Sigma_3$ on which $f\sigma_0 \wedge A$ is globally defined. When $A$ is not globally defined one must carefully study gauge transformations between different patches. We explain this in more detail in section \ref{sec:5d_STU} and appendix \ref{app:STUprobes}. 
\end{itemize}
Altogether, the action of a supersymmetric D3-brane on these cycles is
\begin{equation}
\label{eq:Sd3final}
    S_{\rm D3} = \frac{T_{\rm D3} L^4}{2} \int_{\Sigma_4} \left( \sigma \wedge \eta \wedge \rd\eta + \sigma \wedge \rd\sigma \wedge \eta \right) \, ,
\end{equation}
where only one of the two terms has support on a given cycle:
\begin{equation}
\label{eq:D3final_cases}
    S_{\rm D3} = \begin{cases}
        \displaystyle \frac{T_{\rm D3} L^4}{2} \int_{\gamma} \sigma \int_{\Sigma_3} \eta \wedge \rd\eta \, , & \Sigma = \gamma \times \Sigma_3 \, , \ \gamma \subset M_5 \, , \ \Sigma_3 \subset \mathrm{SE}_5 \, , \\[10pt]
        \displaystyle \frac{T_{\rm D3} L^4}{2} \int_{\Sigma_3} \sigma \wedge \rd\sigma \int_{L_I} \eta \, , & \Sigma = \Sigma_3 \times L_I \, , \ \Sigma_3 \subset M_5 \, , \ L_I \subset \mathrm{SE}_5 \, .
    \end{cases}
\end{equation}
The integral factorizes even though SE$_5$ is fibred over $M_5$ in \eqref{eq:10d_Split_Metric}, because the gauge field has been absorbed from $\eta_A$ into $\sigma$. 
Each factor is the integral of a one-form or a three-form of the type to which the localization formula of \cite{Goertsches:2015vga} {reviewed in appendix \ref{sec:5d}} applies, with $(V, \sigma)$ on $M_5$ and $(\xi, \eta)$ on SE$_5$.
This is the formula of \cite{BenettiGenolini:2026hmz}, where it was obtained by assuming that D3-branes on $(1+3)$ and $(3+1)$ cycles are supersymmetric. Here we have shown that they are, that they are the only supersymmetric product cycles, and we have identified the boundary term in \eqref{eq:Lagrangian_3plus1}.
Finally, using the flux quantization \eqref{eq:IIB_Flux} in the definition of $T_{\rm D3}$ the prefactor of the probe action becomes
\begin{equation}
\label{eq:TD3toN}
    T_{\rm D3} L^4 = \frac{\pi}{2}\frac{N}{ \Vol(\mathrm{SE}_5)}\,.
\end{equation}

\subsection{D3-branes on the index saddles}
\label{subsec:D3_IndexSaddles}

As a concrete example, we evaluate \eqref{eq:D3final_cases} on two saddles contributing to the gravitational path integral with the boundary conditions of the superconformal index, the Kerr--Newman-AdS$_5$ black hole and thermal AdS$_5$. 
Both are complex continuations of Lorentzian solutions and we evaluate \eqref{eq:Sd3final} on them without further analytic continuation. Each brane contributes $\me^{-I + \ii S_{\rm D3}}$ to the partition function, with $I$ the on-shell action of the saddle \cite{Aharony:2021zkr}. 
The black hole families were computed in \cite{BenettiGenolini:2026hmz}, and we collect them in table \ref{tab:D3_Families}. We extend the results there by studying the giant gravitons in thermal AdS$_5$. The interpretation of each family is fixed by whether the brane wraps the thermal circle or not.

\begin{table}[t]
\centering
\small
\renewcommand{\arraystretch}{1.6}
\begin{tabular}{lllll}
\toprule
Cycle & Saddle & Thermal circle & $S_{\rm D3}$ & Interpretation \\
\midrule
$\gamma_a \times \Sigma_I$ & black hole & no & $3\pi NR_I\,\dfrac{\Delta}{\omega_a}$ & $\me^{-N}$ corrections \cite{Aharony:2021zkr} \\[2pt]
$\gamma_0 \times \Sigma_I$ & thermal AdS$_5$ & yes & $-\dfrac{3\ii}{2}NR_I\,\Delta$ & Giant graviton, baryon \\[2pt]
$\cD_\tau \times L_I$ & black hole & no & $\dfrac{8\pi a_{\rm CFT}}{N(\xi, v_{I-1}, v_I)}\dfrac{\Delta^2}{\omega_1\omega_2}\quad$ & Horizon instanton \\[7pt]
$\cD_a \times L_I$ & both (subtracted) & yes & $-\dfrac{4\ii a_{\rm CFT}}{N(\xi, v_{I-1}, v_I)}\dfrac{\Delta^2}{\omega_a}$ & Surface defect \cite{Chen:2023lzq} \\[4pt]
\bottomrule
\end{tabular}
\caption{Supersymmetric D3-branes on leaves and torus-invariant three-cycles of the Kerr--Newman-AdS$_5$ black hole and thermal AdS$_5$, uplifted on a toric SE$_5$. Each brane contributes $\me^{\ii S_{\rm D3}}$. The third column records whether the brane wraps the thermal circle, that is whether it is the continuation of a Lorentzian brane that extends in time rather than an instanton. The central charge $a_{\rm CFT}$ is defined in \eqref{RchargesSE5}.}
\label{tab:D3_Families}
\end{table}

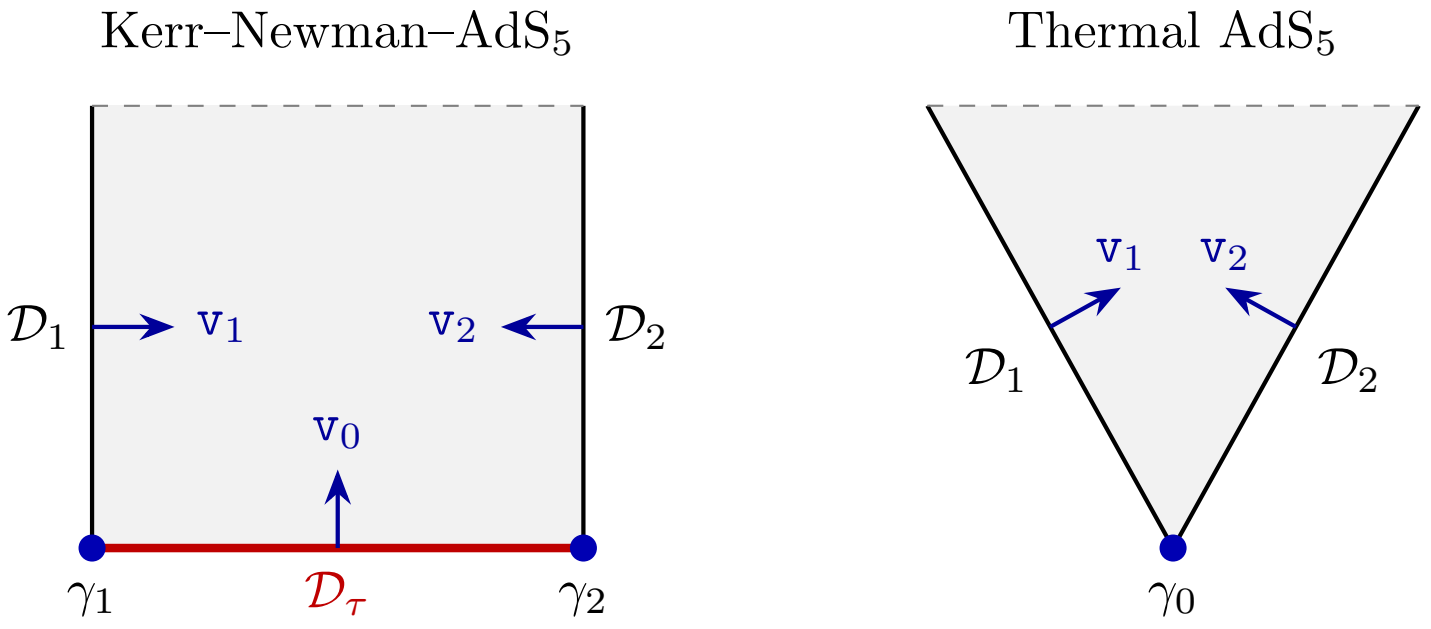
\begin{figure}[t]
\centering
\begin{tikzpicture}[
  scale=1.3, >=Stealth,
  every node/.style={font=\small},
  edge/.style={black,thick},
  infinity/.style={gray,dashed},
  horizon/.style={red!75!black,line width=1.6pt},
  leaf/.style={circle,fill=blue!70!black,inner sep=1.8pt},
  nrm/.style={->,blue!60!black,thick},
]
\fill[gray!10] (0,0) rectangle (2.5,2.25);
\draw[edge] (0,2.25) -- node[left] {$\cD_1$} (0,0);
\draw[edge] (2.5,2.25) -- node[right] {$\cD_2$} (2.5,0);
\draw[infinity] (0,2.25) -- (2.5,2.25);
\draw[horizon] (0,0) -- node[below,red!75!black] {$\cD_\tau$} (2.5,0);
\draw[nrm] (0,1.125) -- ++(.42,0) node[right] {$\mathtt{v}_1$};
\draw[nrm] (2.5,1.125) -- ++(-.42,0) node[left] {$\mathtt{v}_2$};
\draw[nrm] (1.25,0) -- ++(0,.40) node[above] {$\mathtt{v}_0$};
\node[leaf,label=below:$\gamma_1$] at (0,0) {};
\node[leaf,label=below:$\gamma_2$] at (2.5,0) {};
\node at (1.25,2.62) {Kerr--Newman--AdS$_5$};

\begin{scope}[xshift=4.25cm]
  \coordinate (AdSLeft)  at (0,2.25);
  \coordinate (AdSTip)   at (1.25,0);
  \coordinate (AdSRight) at (2.5,2.25);

  \fill[gray!10] (AdSLeft) -- (AdSTip) -- (AdSRight) -- cycle;
  \draw[edge] (AdSLeft) -- node[below left] {$\cD_1$} (AdSTip);
  \draw[edge] (AdSTip) -- node[below right] {$\cD_2$} (AdSRight);
  \draw[infinity] (AdSLeft) -- (AdSRight);

  \draw[nrm] ($(AdSLeft)!0.5!(AdSTip)$)
    -- ++(.36,.20) node[above,inner sep=3pt] {$\mathtt{v}_1$};
  \draw[nrm] ($(AdSTip)!0.5!(AdSRight)$)
    -- ++(-.36,.20) node[above,inner sep=3pt] {$\mathtt{v}_2$};

  \node[leaf,label=below:$\gamma_0$] at (AdSTip) {};
  \node at (1.25,2.62) {Thermal AdS$_5$};
\end{scope}
\end{tikzpicture}
\caption{Toric orbit spaces of Kerr--Newman--AdS$_5$ and thermal AdS$_5$.
The blue arrows label the generators of the shrinking circles, and the
dashed lines indicate the conformal boundary. On the black hole horizon
$\cD_\tau$ in red, the thermal circle shrinks, and the two endpoints
represent the closed leaves $\gamma_a=\cD_a\cap\cD_\tau$. In thermal AdS$_5$, the thermal circle itself is the closed leaf $\gamma_0=\cD_1\cap\cD_2$.}

\label{fig:D3-index-toric}
\end{figure}

Both saddles are toric, with toric vectors 
\begin{equation}
    \mathtt{v}_0 = (1,0,0)\,,\qquad \mathtt{v}_1 = (0,0,1)\,,\qquad\mathtt{v}_2 = (0,1,0)\,,
\end{equation}
which degenerate on the faces $\cD_\tau$, $\cD_1$ and $\cD_2$ respectively {as depicted in figure \ref{fig:D3-index-toric}}. The thermal circle, generated by $\mathtt{v}_0$, shrinks on the horizon $\cD_\tau$ of the black hole, while thermal AdS$_5$ only has the faces $\cD_1$ and $\cD_2$. In both cases\footnote{Note that in \cite{BenettiGenolini:2026hmz} $\Delta$ was denoted by $\varphi$.} 
\begin{equation}
\label{eq:BHV}
    V = \frac{1}{\beta} \left( 2\pi\ii\,\mathtt{v}_0 - \omega_1 \mathtt{v}_2 - \omega_2 \mathtt{v}_1 \right) , \qquad V \hook \sigma = \frac{\Delta}{\beta}\equiv \alpha \, , \qquad 2\pi\ii = \omega_1 + \omega_2 - 3\Delta\, ,
\end{equation}
with $\beta$ the inverse temperature and $\omega_{1,2}$ and $\Delta$ the chemical potentials conjugate to the angular momenta and to the R-charge;
the constraint selects the ``first branch'' of \cite{Aharony:2021zkr}.
The quantity $V \hook \sigma$ is fixed by regularity at the horizon for the black hole \cite{Cabo-Bizet:2018ehj, Colombo:2025yqy}, and by $\cL_K\varepsilon = 0$ for thermal AdS$_5$. 
The closed orbits of $V$ are the leaves $\gamma_a = \cD_a \cap \cD_\tau$ ($a = 1, 2$) of the black hole and $\gamma_0 = \cD_1 \cap \cD_2$ of thermal AdS$_5$. Direct integration along the orbit {with $L_a$ oriented by the calibration} gives  
\begin{equation}
    \int_{\gamma_a} \sigma = \frac{2\pi\Delta}{\omega_a} \, , \qquad \int_{\gamma_0} \sigma = \frac{2\pi\Delta}{2\pi\ii} \, .
\end{equation}

\medskip

Next, combining \eqref{eq:TD3toN} and \eqref{RchargesSE5} one obtains
\begin{equation}
    \frac{1}{2}T_{\rm D3} L^4\int_{\Sigma_I}\eta \wedge \rd\eta = \frac{3}{2}NR_I\, ,
\end{equation}
such that the first case of \eqref{eq:D3final_cases} (the $(1+3)$ wrapping) gives
\begin{equation}
\label{eq:D3_Giant}
    { S_{\rm D3}(\gamma_a \times \Sigma_I) =  {3\pi} NR_I \frac{\Delta}{\omega_a} \, ,\qquad } S_{\rm D3}(\gamma_0 \times \Sigma_I) = - \frac{3\ii}{2} NR_I \Delta \, .
\end{equation}
While the two branes are related by $\omega_a \to 2\pi\ii$, physically they play a very different role. On one hand, the former is the black hole instanton on $\gamma_a \times \Sigma_I$ studied in \cite{BenettiGenolini:2026hmz}. On the other hand, at the centre of AdS$_5$, $V = \ii\,\partial_{t_{\rm E}}$, which becomes $\partial_t$ after $t_{\rm E} = \ii t$, so the brane on $\gamma_0 \times \Sigma_I$ is the continuation of a Lorentzian D3-brane on $\R_t \times \Sigma_I$, supersymmetric since its tangent planes are of type $(1+3)$.\footnote{Away from the centre, the same planes give Lorentzian D3-branes on an orbit of $V$ times $\Sigma_I$, whose action per unit time is independent of the position. Around the Gutowski--Reall black hole \cite{Gutowski:2004ez} they are the BPS bound states of \cite{Amariti:2026lfc}. In $\mathrm{AdS}_5\times S^5$, dual giant gravitons have also been
proposed to dress a black hole core \cite{Choi:2024xnv}. For the $\mathcal{N}=4$ SYM index, the relation between the D-brane
instanton data on the thermal AdS$_5$ and black hole saddles was
studied in \cite{Lee:2026zew}.} For $S^5$ it is a maximal giant graviton \cite{McGreevy:2000cw}, and for a general toric SE$_5$ it is the D3-brane dual to a baryonic operator of R-charge $r = NR_I$ \cite{Berenstein:2002ke}. Since $\Delta$ is conjugate to $\frac{3}{2}r$, its weight 
\begin{equation}
    \me^{\ii S_{\rm D3}(L_0 \times \Sigma_I)} = \me^{\frac{3}{2}NR_I\Delta}
\end{equation}
is the Boltzmann weight of this state in the index. It is the classical fugacity factor $\mathrm{v}_I^N$ of a D3-brane wrapped on $\Sigma_I$ in the giant graviton expansion \cite{Arai:2019aou, Imamura:2021ytr}, and for $S^5$ the weight $\me^{N\Delta}$ of a maximal giant graviton \cite{Aharony:2021zkr}. For a general toric SE$_5$, the contributions of D3-branes with large wrapping numbers on the $\Sigma_I$ are governed by the master volume of a deformation of SE$_5$ \cite{Chen:2024erz}.
For the $\frac{1}{2}$-BPS index of $\cN = 4$ SYM, this expansion follows from localization onto maximal giant gravitons \cite{Eleftheriou:2023jxr, Eleftheriou:2025lac}, whereas that of \cite{Murthy:2022ien} arises from D5-branes extended along the radial direction of AdS$_5$, with vanishing classical action \cite{Dowd:2026pkl}.

\medskip

All four families in table \ref{tab:D3_Families} are computed in the same way, and more details on the $(3+1)$ wrappings can be found in \cite{BenettiGenolini:2026hmz}. Their interpretation is fixed by whether the brane wraps the thermal circle. On the leaves $\gamma_a$ and on the horizon $\cD_\tau$ the thermal circle has shrunk, so these branes sit at fixed time in the Lorentzian black hole and are instantons: those on $\gamma_a \times \Sigma_I$ give the $\me^{-N}$ corrections to the index \cite{Aharony:2021zkr}, while the interpretation of those on $\cD_\tau \times L_I$ is not known. Branes that wrap the thermal circle are continuations of Lorentzian branes that extend in time. They are states, such as the giant gravitons, when their cycle is compact, and defects when it reaches the conformal boundary, such as the branes on $\cD_a \times L_I$, dual to $\frac{1}{2}$-BPS surface defects \cite{Chen:2023lzq, Cabo-Bizet:2023ejm}, whose action gives the defect central charge at large $N$. 
{More precisely, the action is divergent because of the non-compactness, and it is regularized using background subtraction of the thermal AdS result. The result for the probe on the black hole is the $S_{{\rm D}3}$ value in the last line of table \ref{tab:D3_Families}.}

\section{Probes in the uplift of \texorpdfstring{$5d$}{5d} STU on \texorpdfstring{$S^5$}{S5}}
\label{sec:5d_STU}

In this section we consider supersymmetric solutions of the U$(1)^3$ STU gauged supergravity in five dimensions uplifted to type IIB on $S^5$. 
The bosonic fields of the theory are the metric, three Abelian gauge fields $A^I$, $I=1,2,3$, and scalar fields $X^I$ satisfying the constraint $X^1X^2X^3 = 1$ (more details and conventions are in appendix \ref{subsec:5d_STU}).
In the uplift, the gauge fields become twisting parameters on the five sphere, one for each U$(1)$ in the Cartan of SO$(6)$, and we have an $S^5$ bundle over the five-dimensional external spacetime.
The schematic analysis is analogous to that in the previous section:
we first present the uplift formula to type IIB on a five sphere before computing the on-shell brane action using equivariant localization.
The presence of additional vector multiplets in the $5d$ STU model allows one to conjecture the existence of a zoo of solutions with horizons with non-spherical topology \cite{Colombo:2025yqy}, which are instead ruled out in the minimal case considered in the previous section.
Despite the absence of an analytic solution, the method of equivariant localization allows us to compute the action of probe D3-branes on those backgrounds as well.

\subsection{Uplifting the STU model}

In order to describe the ten-dimensional solutions of type IIB supergravity, it is useful to introduce constrained embedding coordinates $\mu_I$ and a scalar function $\hat\Delta$ satisfying
\begin{equation}
    \sum_{I=1}^{3}\mu_I^2=1\, , \qquad \hat\Delta=\sum_{I=1}^{3}X^I \mu_I^2\,.
\end{equation}
We may cover the $S^5$ with three patches $U_{(I)}$ which are closed patches meeting on null sets such that $U_{(I)}$ does not meet $\{\mu_I=0\}$ (see figure \ref{fig:S5patches} in appendix \ref{app:STUprobes}).
Our ten-dimensional solutions then have the following line element and five-form flux \cite{Cvetic:1999xp}\footnote{We set the length scale $L=1$ in the following. It can be reinstated simply by dimensional analysis. }
\begin{align}
    \dd s^2_{(10)} &= \hat\Delta^{1/2}\dd s^2(M_5)+\hat\Delta^{-1/2}\sum_{I=1}^{3}\frac{1}{X^I}\big(\dd \mu_I^2+\mu_I^2 \mathcal{D}\varphi_I^2\big) \,, \qquad \mathcal{D}\varphi_I \equiv \dd \varphi_I-A^I\,, \nn \\
    \cF &= \mathcal{F}_5-\star_{10} \cF_5 \, , 
\end{align}
where the five-dimensional $M_5$ (together with the metric, gauge fields $A^I$ and scalars $X^I$) is a solution of the $5d$ gauged STU model, and
\begin{align}
     \cF_{5} =\sum_{I=1}^3\bigg[2X^I\big(X^I\mu_I^2-\hat\Delta\big)\vol_5 +\frac{1}{2(X^I)^2}\dd(\mu_I^2)\wedge\Big(-\cD\varphi_I\wedge*_5 F^I+X^I*_5\dd X^I\Big)
\bigg]\, .
\end{align}
All other RR fluxes vanish and the dilaton is constant, so we fix it to be $\me^{\phi}=1$.
In the following we will use the potential for the above five-form given in \eqref{eq:C4STU}, which is only defined patchwise. 

The construction of the ten-dimensional spinor in terms of the STU spinor depends on the choice of frame on the background.
There is a convenient frame to pick such that the Killing spinor decomposes as the tensor product of the Killing spinor on the round $S^5$ with the Killing spinor of the five-dimensional STU model and a constant auxiliary spinor, see appendix \ref{app:STU10dspinors}. Concretely the ten-dimensional Weyl spinor can be written as 
\begin{equation}
    \varepsilon= \hat{\Delta}^{1/8} \, \epsilon\otimes \chi \otimes \Theta\, ,
\end{equation}
where $\epsilon$ is the STU Killing spinor, $\chi$ is the Killing spinor on $S^5$, and $\Theta=(1,0)$, which generalizes \eqref{eq:IIB_Spinor_Decomposition}.

Using this decomposition, we can now compute the various spinor bilinears necessary to compute the brane probe actions (more details are provided in appendix \ref{app:STUcalib}).
We obtain that the Killing vector is given by
\begin{equation}
    K=\frac{1}{2}\bigg(V+ \sum_{I=1}^{3} \alpha^{I} \partial_{\varphi_I}\bigg)\, ,
\end{equation}
where $\alpha^I$ are the patchwise constants $\alpha^I \equiv V \hook A^I + f X^I$.
Using the expression for the Killing vector and the constituent Killing spinors, we confirm that the ten-dimensional spinor is uncharged under $K$, as it should be.
In general this provides us with a constraint on the sum of the weights of the Killing vector, see for instance appendix B of \cite{Couzens:2026xmi}.
We also compute the three-form $\Phi_3$ {in \eqref{eq:IIB_Phik}}, finding
\begin{equation}
    \Phi_3=\frac{\hat\Delta^{1/4}}{2}\bigg(\frac{\hat\Delta^{1/4}}{f} V^{\flat}+\eta_A \bigg)\wedge \Big(\hat\Delta^{1/2} \cX -f J\Big)\, .
\end{equation}
As required, this decomposition reduces to the minimal case discussed in section \ref{sec:5d_Minimal} upon setting all gauge fields equal and $X^I = 1$.


\subsection{D3-brane action in STU}\label{sec:STUprobes}

Despite the similar structure for the bilinear $\Phi_3$ to that in the minimal case of section \ref{sec:5d_Minimal} the structure of the potential $\cC$ is not as simple. In fact, it is only on the brane worldvolumes that it takes a nice canonical form reminiscent of the minimal case. Here the potential cannot be written in terms of well-defined forms on the $S^5$, unlike in the minimal case, and thus has gauge dependence on both the $S^5$ and the five-dimensional worldvolume. Rather than descending into a complicated technical discussion on patches here, we present this analysis in appendix \ref{app:STUprobes}. The final result is that there are two distinct classes of cycle to construct which split as $(1+3)$ and $(3+1)$.

The first calibrated cycle splits as $(1+3)$ in the ten-dimensional spacetime. Let $\gamma_a$ denote a leaf in the five-dimensional spacetime and $\Sigma_{I}$ be the three-cycle in the five-sphere defined by $\mu_I=0$. We find
\begin{equation}\label{eq:STU1+3}
    S_\mathrm{D3}^{(1+3;\{a,I\})}=\frac{T_{\mathrm{D3}}}{2}\int_{[\gamma_{a}\times \Sigma_{I}]} \sigma^{I}\wedge {\eta}\wedge \dd {\eta}\, .
\end{equation}
where $\eta$ is the one-form dual to the Reeb vector in the round $S^5$ and we define the one-forms 
\begin{equation}\label{eq:defsigmaI}
    \sigma^{I}\equiv A^I +f X^I \sigma_0\,,
\end{equation}
such that $V\hook\sigma^I=\alpha^I$.

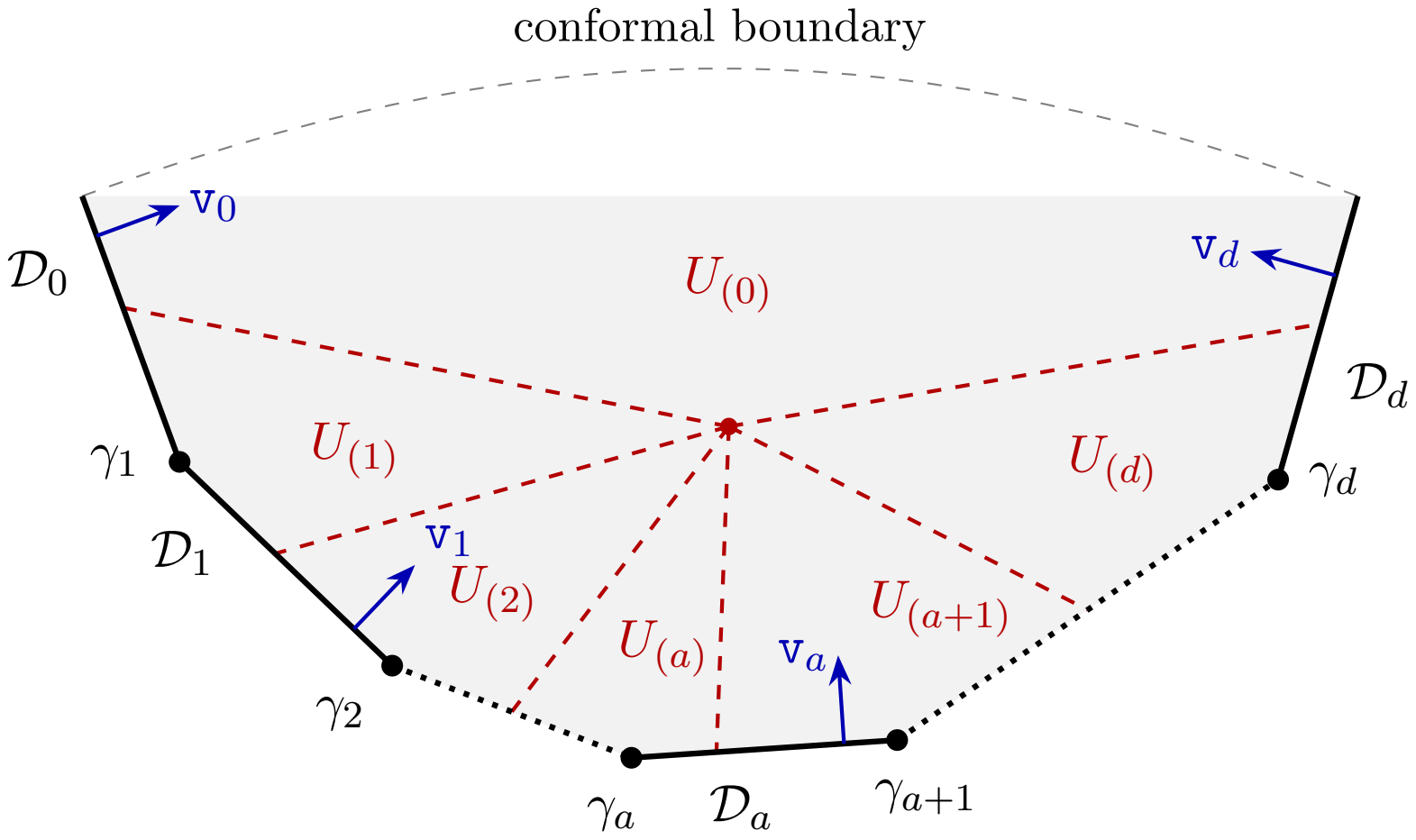
\begin{figure}[t]
\centering
\begin{tikzpicture}[scale=1.3,
  edge/.style={very thick},
  nrm/.style={-{Stealth[length=2.2mm]},thick,blue!70!black},
  iface/.style={thick,dashed,red!70!black},
  leaf/.style={circle,fill=black,inner sep=1.6pt}]
 \coordinate (T0) at (-3.75,2.45);
 \coordinate (g1) at (-3.2,0.95);
 \coordinate (g2) at (-2.0,-0.2);
 \coordinate (ga) at (-0.65,-0.72);
 \coordinate (gb) at (0.85,-0.62);
 \coordinate (gd) at (3.0,0.85);
 \coordinate (Td) at (3.45,2.45);
 \coordinate (O) at (-0.1,1.15);
 \fill[gray!10] (T0)--(g1)--(g2)--(ga)--(gb)--(gd)--(Td)--cycle;
 \draw[dashed,gray] (T0) to[out=20,in=160] node[above,black]{\small conformal boundary} (Td);
 \foreach \A/\B/\t in {T0/g1/0.42,g1/g2/0.45,g2/ga/0.5,ga/gb/0.32,gb/gd/0.5,gd/Td/0.55}{
   \draw[iface] (O) -- ($(\A)!\t!(\B)$);
 }
 \fill[red!70!black] (O) circle (1.4pt);
 \draw[edge] (T0)--(g1);
 \draw[edge] (g1)--(g2);
 \draw[edge,dotted] (g2)--(ga);
 \draw[edge] (ga)--(gb);
 \draw[edge,dotted] (gb)--(gd);
 \draw[edge] (gd)--(Td);
 \foreach \A/\B/\lab/\f/\an in {T0/g1/{\vv_0}/0.15/west,g1/g2/{\vv_1}/0.82/south west,ga/gb/{\vv_a}/0.8/east,gd/Td/{\vv_d}/0.72/east}{
   \coordinate (M) at ($(\A)!\f!(\B)$);
   \draw[nrm] (M) -- ($(M)!0.5cm!90:(\B)$) node[anchor=\an,inner sep=1.5pt]{$\lab$};
 }
 \node at ($($(T0)!0.2!(g1)$)!0.38cm!-90:(g1)$) {$\cD_0$};
 \node at ($($(g1)!0.22!(g2)$)!0.36cm!-90:(g2)$) {$\cD_1$};
 \node at ($($(ga)!0.4!(gb)$)!0.32cm!-90:(gb)$) {$\cD_a$};
 \node at ($($(gd)!0.4!(Td)$)!0.4cm!-90:(Td)$) {$\cD_d$};
 \node[red!70!black] at ($(g1)!0.32!(O)$) {$U_{(1)}$};
 \node[red!70!black] at ($(g2)!0.3!(O)$) {$U_{(2)}$};
 \node[red!70!black] at ($(ga)!0.33!(O)$) {$U_{(a)}$};
 \node[red!70!black] at (1.1,0.12) {$U_{(a+1)}$};
 \node[red!70!black] at ($(gd)!0.3!(O)$) {$U_{(d)}$};
 \node[red!70!black] at (-0.1,1.95) {$U_{(0)}$};
 \node[leaf,label={[xshift=-2pt]left:$\gamma_1$}] at (g1) {};
 \node[leaf,label={[yshift=-1pt]below left:$\gamma_2$}] at (g2) {};
 \node[leaf,label={[xshift=-4pt,yshift=-2pt]below:$\gamma_a$}] at (ga) {};
 \node[leaf,label={[xshift=6pt,yshift=-2pt]below:$\gamma_{a+1}$}] at (gb) {};
 \node[leaf,label={right:$\gamma_d$}] at (gd) {};
\end{tikzpicture}

\caption{A general toric diagram. Each edge is a divisor $\cD_a$, on which the circle generated by the fan vector $\vv_a$ degenerates; the arrows show the inward-pointing normals $\vv_a$. The vertices are the closed leaves $\gamma_a=\cD_{a-1}\cap\cD_a$, where the two circles $\vv_{a-1}$ and $\vv_a$ degenerate. The divisors $\cD_1,\dots,\cD_{d-1}$ are compact, and $\cD_a$ runs from $\gamma_a$ to $\gamma_{a+1}$. The divisors $\cD_0$ and $\cD_d$ are non-compact and reach the conformal boundary represented by the dashed black line. The red dashed lines are the interfaces $U_{(a-1,a)}$ between gauge patches, these are the same ones as used in \cite{Colombo:2025yqy}. The patch $U_{(a)}$ contains $\gamma_{a}$ and meets only $\cD_{a-1}$ and $\cD_{a}$. All interfaces meet at a common intersection point given by a red dot.  }
\label{fig:toricfan}
\end{figure}

We consider toric five dimensional spacetime $M_5$ and associate a patch $U_{(a)}$ to each of the facets $\cD_a$ defined by the toric vectors $\vv_a$ see figure \ref{fig:toricfan}. 
The one-form $\sigma^{I}$ is only defined patchwise and one must impose regularity constraints in order for it to be well defined.
One can perform large gauge transformations between patches, the latter contain {one and only one} leaf. Let $\vec{\psi}$ denote the three toric coordinates on the five-dimensional spacetime. Then between patches one performs the large gauge transformation $n^{I}_a\cdot\dd \vec{\psi}=\sigma^{I}_{(a)}-\sigma^{I}_{(a+1)}$, so that one obtains a smooth representative $\sigma_{(a)}^{I}$ in each patch. 
Smoothness of the large gauge transformation on the facet defined by the vector $\vv_a$ imposes $n^{I}_a(\vv_a)=0$. 
The constants $\alpha^{I}_{(a)}{\equiv V\hook\sigma^I_{(a)}}$ at each leaf are then the ones computed using the smooth representative of $\sigma^{I}$ in each {spacetime} patch. Note that this imposes a relation between the gauge transformation vector and the constants $\alpha^{I}_{(a)}$: 
\begin{equation}
    n^{I}_{a}(V)=\alpha^{I}_{(a)}-\alpha^{I}_{(a+1)}\, .
\end{equation}
This reduces to the result in the minimal section \ref{sec:5d_Minimal} where it was assumed that one patch covers the full spacetime. 

For the $(3+1)$ split we have the combination of a three-cycle in the five-dimensional worldvolume with a leaf on the five-sphere. Let $L_I$ denote the leaf defined by $\mu_I=1$, and let $\cD_{a}$ denote a toric divisor in the five-dimensional spacetime. More generally one could have a general three-cycle, however for our purposes all the interesting three cycles are divisors. Then the on-shell action of the probe brane reads
\begin{equation}\label{eq:STU3+1}
   S_{\mathrm{D3}}^{(3+1;\{a,I\})}
 =\frac{T_{\mathrm{D3}}}{4}
 \int_{[\cD_a\times L_I]}
 C_{IJK} ~
 \sigma^J\wedge\dd\sigma^K\wedge {\eta}\, .
\end{equation}
The topology of a toric divisor $\cD_a$ is determined by the determinant:
\begin{equation}
    p_a=\det(\vv_{a-1},\vv_a, \vv_{a+1})\, .
\end{equation}
For $p_a=0$ one has $\cD_a\cong S^1\times S^2$, while for $|p_a|=1$ one has $\cD_a\cong S^3$, finally for $|p_a|>1$ the divisor is a lens space $\cD_a\cong L(|p_a|,q_a)$.
These are our two on-shell probe actions and have been derived in appendix \ref{app:STUcalib}. They generalize the minimal case of the previous section.

The integrals can be further evaluated using the localization tools given in appendix \ref{sec:STUintegrals}. We report the final results here for convenience. 
For splits of the form $(1+3)$, \eqref{eq:STU1+3} evaluates to 
\begin{equation}
 S_{\mathrm{D3}}^{(1+3;\{\gamma_a,I\})}
 =\frac{2\pi N\,\alpha^I_{(a)}}{V^-_a}
 \, ,
\end{equation}
where $V^{-}_{a}$ is the weight of $V$ at the leaf. In terms of the toric vectors one has
\begin{equation}
    V_{a}^{\pm}=\det(\vv_a, \vv_{a\pm 1},V)\, .
\end{equation}
For compact splits of the form $(3+1)$ one finds (see appendix \ref{sec:STUintegrals}) that \eqref{eq:STU3+1} gives
\begin{equation}
\begin{split}\label{eq:STU3+1final}
 S_{\mathrm{D3}}^{(3+1;\{\cD_a,I\})}
 &=-\pi N\,C_{IJK}\bigg[\frac{p_a \alpha^{J}_{(a)}\alpha_{(a)}^{K}}{V_a^+V_a^{-}}+\frac{2 \alpha_{(a)}^{J}n_a^{K}(\vv_{a+1})}{V_a^{+}}- \frac{l_+\,w \,n_a^{J}(\vv_{a+1})n_a^{K}(\vv_{a+1})}{V_a^+} \bigg]\,,
\end{split}
\end{equation}
which is defined modulo $2\pi N$ due to the exponentiation of this term. 
The constant $w$ is a weight given by 
\begin{equation}
    w=\det(V, \ell, \vv_{a})\, ,
\end{equation}
with $\ell$ an auxiliary vector field used to define a filling of the divisor.

Finally, for a non-compact brane with a $(3+1)$ splitting one finds that the background subtraction renormalized  on-shell action is
\begin{align}
    S_{\text{D3, ren}}^{(3+1; \{\cD_0,I\})}=\pi N C_{IJK}\bigg[\frac{p_0 \alpha_{(0)}^{J}\alpha_{(0)}^{K}}{V_0^+V_0^{-}}+\frac{2 \alpha_{(0)}^{J}n_0^{K}(\vv_{1})}{V_0^{+}}- \frac{ l_+\, w\, n_0^{J}(\vv_{1})n_0^{K}(\vv_{1})}{V_0^+}\bigg]\, ,\nonumber\\
    S_{\text{D3, ren}}^{(3+1; \{\cD_d,I\})}=\pi N C_{IJK}\bigg[\frac{p_d \alpha_{(d)}^{J}\alpha_{(d)}^{K}}{V_d^+V_d^{-}}+\frac{2 \alpha_{(d)}^{J}n_d^{K}(\vv_{0})}{V_d^{+}}- \frac{l_+\, w\, n_d^{J}(\vv_{0})n_d^{K}(\vv_{0})}{V_d^+}\bigg]\, ,\label{eq:STUnoncomp}
\end{align}
where 
\begin{align}
 V_0^{-}&=\det(\vv_0, \vv_d, V)\, ,\quad V_0^{+}=\det(\vv_0, \vv_1, V)\, ,\quad p_0=\det(\vv_{d}, \vv_0,\vv_1)\, ,\quad\nonumber\\
 w&=\det(\vv_0, V, \ell)\, ,\qquad \,l_+=\det(\vv_0, \vv_1, \ell)\, ,
\end{align}
and similarly for the quantities evaluated at the other non-compact cycle, see appendix \ref{sec:STUintegrals}.


In the remainder of this section we look at a variety of different backgrounds and compute each of the three different classes of probe brane actions: $(1+3)$ on leaves, compact $(3+1)$ cycles and non-compact  $(3+1)$ probe brane defects.  

\subsection{D3-branes on toric STU saddles}

\subsubsection{Kerr--Newman black hole}

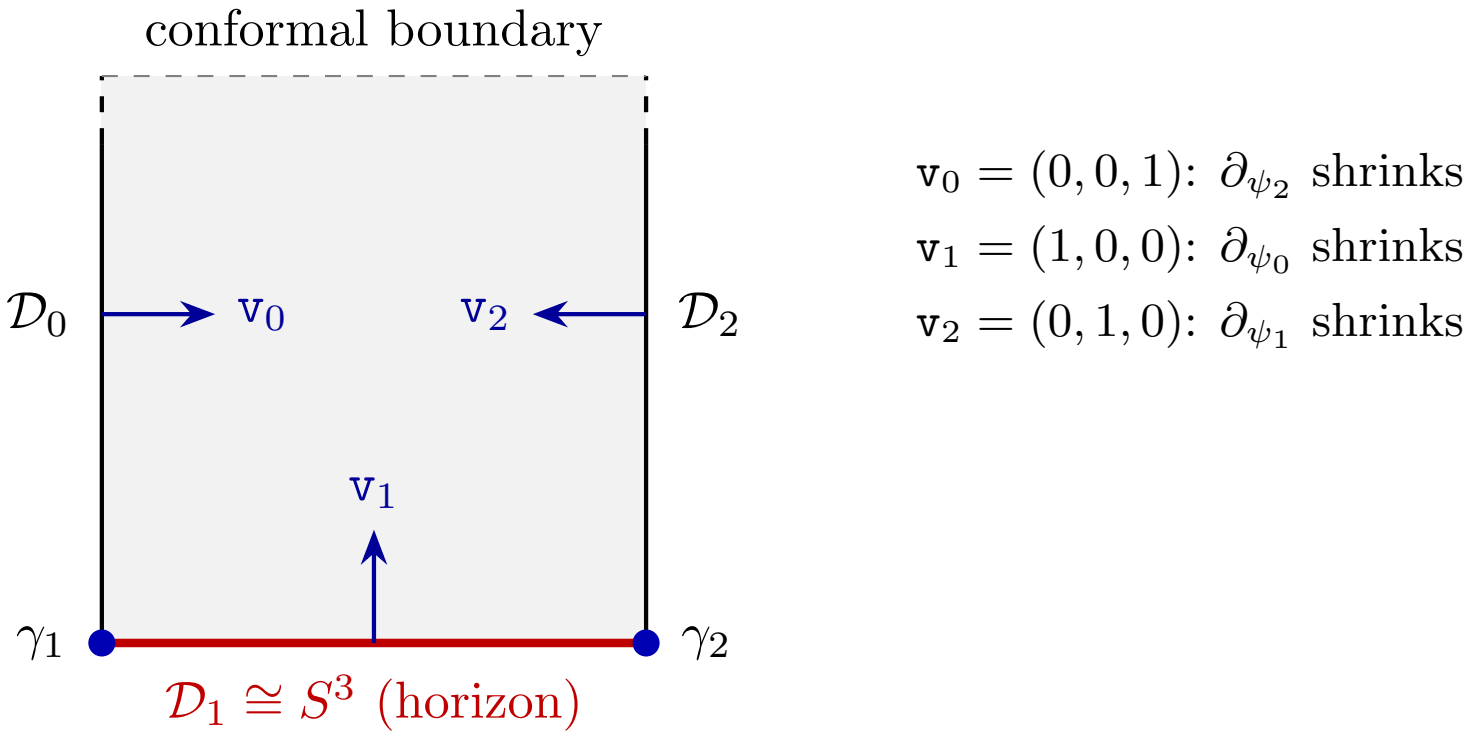
\begin{figure}[t]
\centering
\begin{tikzpicture}[scale=1.5,>=Stealth,
  every node/.style={font=\small},
  hor/.style={red!75!black,line width=1.6pt},
  edge/.style={black,thick},
  leaf/.style={circle,fill=blue!70!black,inner sep=1.8pt},
  nrm/.style={->,blue!60!black,thick}]
 \fill[gray!10] (0,0)--(2.4,0)--(2.4,2.5)--(0,2.5)--cycle;
 \draw[edge] (0,0)--(0,2.2);
 \draw[edge] (2.4,0)--(2.4,2.2);
 \draw[edge,dashed] (0,2.2)--(0,2.5);
 \draw[edge,dashed] (2.4,2.2)--(2.4,2.5);
 \draw[dashed,gray] (0,2.5)--node[above,black]{conformal boundary}(2.4,2.5);
 \draw[hor] (0,0)--(2.4,0);
 \draw[nrm] (0,1.45)--++(0.5,0) node[right]{$\vv_0$};
 \draw[nrm] (1.2,0)--++(0,0.5) node[above]{$\vv_1$};
 \draw[nrm] (2.4,1.45)--++(-0.5,0) node[left]{$\vv_2$};
 \node[left] at (-0.05,1.45) {$\cD_0$};
 \node[right] at (2.45,1.45) {$\cD_2$};
 \node[below,red!75!black] at (1.2,-0.05) {$\cD_1\cong S^3$ (horizon)};
 \node[leaf,label={left:$\gamma_1$}] at (0,0) {};
 \node[leaf,label={right:$\gamma_2$}] at (2.4,0) {};
 \node[align=left,anchor=west,font=\footnotesize] at (3.5,1.55)
  {$\vv_0=(0,0,1)$: $\partial_{\psi_2}$ shrinks\\[2pt]
   $\vv_1=(1,0,0)$: $\partial_{\psi_0}$ shrinks\\[2pt]
   $\vv_2=(0,1,0)$: $\partial_{\psi_1}$ shrinks\\[6pt]
   };
\end{tikzpicture}
\caption{Toric diagram of the Euclidean supersymmetric Kerr--Newman black hole. The orbit space $M_5/T^3$ is a half-strip. The blue arrows are the inward-pointing fan vectors \eqref{eq:KN-fan}. The bottom edge in red is the horizon $\cD_1\cong S^3$, where the thermal circle shrinks and is the only compact divisor. The vertical edges $\cD_0$ and $\cD_2$ are non-compact and reach the dashed conformal boundary. The vertices are the closed leaves $\gamma_1=\cD_0\cap\cD_1$ and $\gamma_2=\cD_1\cap\cD_2$. A single gauge patch covers the whole diagram, so $n_1=0$. The $(1+3)$ probes wrap $\gamma_a\times\Sigma_I$, the compact $(3+1)$ probes wrap $\cD_1\times L_I$, and the non-compact $(3+1)$ probes wrap $\cD_{0,2}\times L_I$.}
\label{fig:KN-toric}
\end{figure}

Let us begin with the simplest non-trivial example; the supersymmetric Kerr--Newman black hole. This has toric fan with inward pointing normals\footnote{We use a slightly different naming convention for the toric vectors in this section compared to the previous. In particular, the first vector, working anti-clockwise is taken to be $\vv_0$.} 
\begin{equation}
 \vv_0=(0,0,1)\, ,\qquad \vv_1=(1,0,0)\, ,\qquad \vv_2=(0,1,0)\, ,
\label{eq:KN-fan}
\end{equation}
see figure \ref{fig:KN-toric}.
We take the Killing vector $V$ to be
\begin{equation}\label{eq:KN-V}
 V=\frac{1}{\beta}\Big(2\pi\ii\,\partial_{\psi_0}-\omega_1\partial_{\psi_1}-\omega_2\partial_{\psi_2}\Big)\, ,
\end{equation}
and since a single gauge is sufficient we have that $\alpha_{(1)}^{I}=\alpha_{(2)}^{I}\equiv \alpha^{I}$ for these geometries. 

Recall that the charge of the spinor under $V$ depends on the gauge choice of the gauge fields $A^I$, see equation \eqref{eq:STUspinorcharge}. In general when moving between patches one needs to perform large gauge transformations which keep the spinor well defined in that patch. We normalize the toric vectors such that the spinor has charge $\tfrac{1}{2}$ under each U$(1)$, and so on the boundary the charge vector is $q_{(0)}=\tfrac{1}{2}(1,1,1)$. The spinor condition \eqref{eq:STUspinorcharge} on the asymptotic boundary then reads
\begin{equation}\label{eq:STUsusyconstraint}
    2\pi \ii -\omega_1-\omega_2+\beta (\alpha_{(0)}^{1}+\alpha_{(0)}^2+\alpha_{(0)}^3)=0\, ,
\end{equation}
which is the same condition one would obtain directly from ten dimensions  \cite{Couzens:2026xmi}. It is convenient to define $\Delta^{I}=\beta \alpha^{I}_{(0)}$ so that the supersymmetry constraint for the black holes reads
\begin{equation}\label{eq:Deltaconstraint}
\Delta^1+\Delta^2+\Delta^3=\omega_1+\omega_2-2\pi \ii\, .
\end{equation}
 Setting $\Delta^I\equiv \Delta$ this recovers the minimal constraint \eqref{eq:BHV}. 
  
When moving between patches the charge vector for the spinors becomes
\begin{equation}\label{eq:qa+1def}
    q_{(a+1)}=q_{(a)}+\frac{1}{2} \sum_{I=1}^{3} n_{a}^{I}\, ,
\end{equation}
and the spinor charge constraint, \eqref{eq:STUspinorcharge} reads \begin{equation}
    q_{(a)}(V)+\tfrac{1}{2}\sum_{I}\alpha^{I}_{(a)}=0\, ,
\end{equation}
which is patch-independent because of the patching condition $n_a^{I}(V)=\alpha_{(a)}^{I}-\alpha_{(a+1)}^{I}$. In addition to imposing the ten-dimensional spinor charge to vanish one must impose that it is regular in each patch. Since in the patch $U_{(a)}$ both vectors defined by $\vv_{a-1}$ and $\vv_{a}$ degenerate one must require that the spinor charge vector satisfies
\begin{equation}\label{eq:q(v)=1/2}
q_{a}(\vv_{a-1})=q_{a}(\vv_{a})=\frac{1}{2}\, ,
\end{equation}
in order for the spinor to be regular. We will use this repeatedly in the following but for the present case it is automatically satisfied and does not impose any further restrictions.

Consider first the $(1+3)$ probes. It is simple to show that the coefficients of $V$ along the leaves are simply $V_{i}^{-}=\omega_i/\beta$ and therefore the brane action becomes
\begin{equation}
    S_{\text{D3}}^{(1+3;\{\gamma_{i},I\})}=2\pi N\frac{ \Delta^{I}}{\omega_i}\, ,
\end{equation}
which is the STU version of equation \eqref{eq:D3_Giant}, 
and the gravity dual of the Bethe-ansatz corrections of \cite{Aharony:2021zkr}.

For the compact $(3+1)$ probes there is a single compact three-cycle $\cD_1$ to consider. Since $n^I=0$ it is simple to use the master formula \eqref{eq:STU3+1final} to compute
\begin{equation}
    S_{\text{D3}}^{(3+1; \{\cD_1,I\})}=\pi N \frac{C_{IJK}\Delta^{J} \Delta^{K}}{\omega_1\omega_2}\, .
\end{equation}
For the non-compact cycles we find
\begin{equation}
    S_{\text{D3, ren}}^{(3+1;\{\cD_0,I\})}=-\ii N \frac{C_{IJK}\Delta^{J}\Delta^{K}}{2\omega_1}\, ,\qquad  S_{\text{D3, ren}}^{(3+1;\{\cD_2,I\})}=-\ii N \frac{C_{IJK}\Delta^{J}\Delta^{K}}{2\omega_2}\, ,
\end{equation}
in agreement with the results in \cite{BenettiGenolini:2026hmz} {for the minimal case}. The on-shell action is given by \cite{Colombo:2025yqy}
\begin{equation}
    I_\mathrm{BH}=\frac{N^2}{12} \frac{C_{IJK}\Delta^{I}\Delta^{J}\Delta^{K}}{\omega_1 \omega_2}\, ,
\end{equation}
and the actions of the probe brane on the compact cycle are the gradients of the action with respect to the electric potentials:
\begin{equation}
     S_{\text{D3}}^{(3+1; \{\cD_1,I\})}=\frac{4\pi}{N} \frac{\partial I_{\text{BH}}}{\partial \Delta^{I}}\, .
\end{equation}
In each case these results reduce correctly to the results for the minimal theory on $S^5$, and are in agreement with \cite{BenettiGenolini:2026hmz}. We will now study more general examples which each capture a different geometric feature. 


\subsubsection{Single bubble soliton}

\begin{figure}[t]
\centering
\begin{tikzpicture}[scale=1.5,>=Stealth,
  every node/.style={font=\small},
  bub/.style={red!75!black,line width=1.6pt},
  leaf/.style={circle,fill=blue!70!black,inner sep=1.8pt},
  nrm/.style={->,gray!70!black,thick}]
 \fill[gray!12] (0,1)--(1,0)--(2.6,0)--(2.6,2.6)--(0,2.6)--cycle;
 \draw[thick] (1,0)--(2.3,0);
 \draw[thick,dashed] (2.3,0)--(2.75,0);
 \draw[thick] (0,1)--(0,2.3);
 \draw[thick,dashed] (0,2.3)--(0,2.75);
 \draw[bub] (1,0)--(0,1);
 \node[leaf,label=below:{$\gamma_2$}] at (1,0) {};
 \node[leaf,label=left:{$\gamma_1$}] at (0,1) {};
 \draw[nrm] (1.9,0)--++(0,0.45) node[above]{$\vv_2$};
 \draw[nrm] (0,1.85)--++(0.45,0) node[right]{$\vv_0$};
 \draw[nrm] (0.5,0.5)--++(0.32,0.32) node[above right=-2pt]{$v_1$};
 \node[below] at (1.9,-0.05) {$\cD_2$};
 \node[left] at (-0.05,1.85) {$\cD_0$};
 \node[red!75!black,below left=-1pt] at (0.42,0.42) {$\cD_1$};
 \node[align=left,anchor=north west,font=\footnotesize] at (1.15,2.45)
   {$\vv_0=(0,0,1)$\\ $\vv_1=(0,1,1)$\\ $\vv_2=(0,1,0)$};

\end{tikzpicture}
\caption{Toric data of the single-bubble soliton. The time circle $\psi_0$ never degenerates and the geometry is horizonless.  Only $\cD_1\cong S^1\times S^2$, the bubble, is compact. Its endpoints are the closed leaves $\gamma_1=\cD_0\cap\cD_1$ and $\gamma_2=\cD_1\cap\cD_2$. }
\label{fig:solitontoric}
\end{figure}
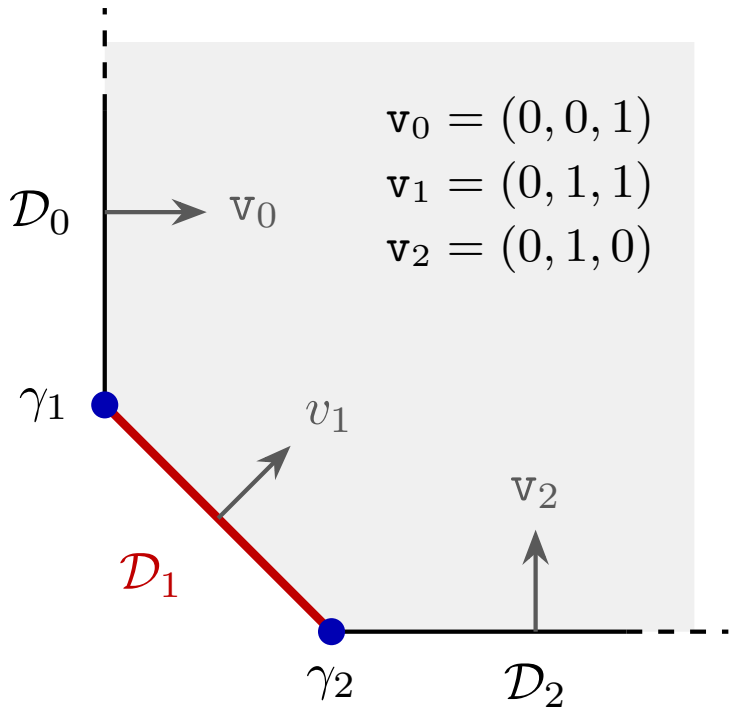

Consider now the supersymmetric single bubble soliton in the STU model \cite{Cvetic:2005zi,Durgut:2021bpk}. 
The soliton is topologically 
\begin{equation}
    M_5\cong S^1 \times (\mathcal{O}(-1)\rightarrow S^2)\, ,
\end{equation}
with a bubble rather than a horizon. The bubble, $\cD_1\cong S^1\times S^2$ is supported by magnetic flux through the two-sphere. 
The soliton is described by the fan 
\begin{equation}
\vv_0=(0,0,1)\, ,\qquad \vv_1=(0,1,1)\, ,\qquad \vv_2=(0,1,0)\, ,
\label{eq:solitonfan}
\end{equation}
with $\vv_1$ defining the bubble, see figure \ref{fig:solitontoric}.
As in the Kerr--Newman example we take the supersymmetric Killing vector to be
\begin{equation}\label{eq:soliton-V}
 V=\frac{1}{\beta}\Big(2\pi\ii\,\partial_{\psi_0}-\omega_1\partial_{\psi_1}-\omega_2\partial_{\psi_2}\Big)\, .
\end{equation}
 We take the flux of each gauge field through the $S^2$ of the bubble to be $\mathfrak{p}^I$, then we have 
\begin{equation}
    \mathfrak{p}^I=\frac{1}{2\pi}\int_{S^2} F^{I}=\frac{\alpha_{(1)}^I-\alpha_{(2)}^{I}}{w}=-n_1^{I}(\vv_2)\,,\qquad  w=\frac{\omega_1-\omega_2}{\beta}\, ,
\end{equation}
where we used $\ell=\partial_{\psi_0}$ to define the filling. 

We may fix the patching data by solving the regularity condition $n_1^{I}(\vv_1)=0$, the boundary data $\beta \alpha_{(0)}^{I}\equiv \beta \alpha_{(3)}^{I}=\Delta^I$ and the condition for the magnetic charge. We find 
\begin{equation}\label{eq:nsol}
    n_0^{I}=\mathfrak{p}^{I}(0,1,0)\, ,\quad n_1^{I}=\mathfrak{p}^{I}(0,-1,1)\, ,\quad n_2^{I}=\mathfrak{p}^{I}(0,0,-1)\, .
\end{equation}
It follows that, consistent with the conditions of the patching data, we have
\begin{equation}
    \beta \alpha_{(a)}^{I}=\Delta^{I}+\omega_{a} \mathfrak{p}^{I}\, ,
\end{equation}
where $\Delta^I$ are the boundary data. The data is further constrained by supersymmetry, such that 
\begin{equation}\label{eq:soliton-susyconstr}
    \sum_{I=1}^{3} \Delta^{I}=\omega_1+\omega_2-2\pi \ii\, ,\qquad  \sum_{I=1}^{3}\mathfrak{p}^I=-1\, .
\end{equation}
The former is the no-charge condition for the ten-dimensional spinor whilst the latter is a constraint on magnetic charges required for the spinor to be well-defined. 

A way to see this is to track the charge of the spinor around the fan using the argument between equations \eqref{eq:qa+1def} and \eqref{eq:q(v)=1/2}.  
The charge vector of the spinor in the patch containing the leaf $\gamma_1$ is 
\begin{equation}
    q_{(1)}=q_{(0)}+\frac{1}{2}\sum_I n_0^{I}=\frac{1}{2}\Big(1,1+\sum_{I=1}^{3} \mathfrak{p}^I,1\Big)\, .
\end{equation}
Imposing \eqref{eq:q(v)=1/2} for $\vv_{1}$ then gives the second condition in \eqref{eq:soliton-susyconstr}.\footnote{For an alternative way to see this note that \eqref{eq:STUtorsion} implies 
\begin{equation}
    \dd \omega=-\ii \sum_{I=1}^{3}\sigma^{I} \wedge\omega\, .
\end{equation}
For $f\neq0$, $\omega$ is a nowhere vanishing $(2,0)$-form for the transverse complex structure which trivializes $K_{\perp}\otimes \mathcal{L}_R$ with $K_{\perp}$ the transverse canonical bundle and $\mathcal{L}_R$ the line bundle with connection $\sum_I \sigma^{I}$. Then for any curve $C$, which is holomorphic with respect to the complex structure, the adjunction formula gives
\begin{equation}\label{eq:magfixing}
    \frac{1}{2\pi} \int_{C} \sum_{I=1}^{3}\dd \sigma^{I}= \langle c_1(K_{\perp}), [C]\rangle = -(2-2g+C\cdot C)\, . 
\end{equation}
The two-sphere has self-intersection $C\cdot C=-1$ in $\mathcal{O}(-1)\rightarrow S^2$ and therefore we find the first of \eqref{eq:soliton-susyconstr}.\label{foot:omegaarg}}

 For the $(1+3)$ branes, using \eqref{eq:STU1+3}, we find
 \begin{equation}
     S_{\text{D3}}^{(1+3; \{\gamma_a,I\})}=-\ii  N  (\Delta^{I}+\omega_a \mathfrak{p}^{I})\, ,
 \end{equation}
which takes the form of a maximal giant sitting at the pole of the bubble carrying flux leading to a shift. The brane wraps the thermal circle and should therefore correspond to a state in the dual field theory.

Moving on to the $(3+1)$ cycles we take the filling to be of the time-circle, $\ell=\partial_{\psi_0}$. From the master formula, \eqref{eq:STU3+1final} we find
\begin{equation}
    \begin{split}
        S_{\text{D3}}^{(3+1;\{\cD_1,I\})}=\frac{\ii N}{2}C_{IJK}\mathfrak{p}^J(2\Delta^{K}+(\omega_1+\omega_2)\mathfrak{p}^K)\, ,
    \end{split}
\end{equation}
where we have used that the $n$ is given in \eqref{eq:nsol}.

The defect branes require a little more care than in the previous example since the gauge fields are not defined globally and one cannot construct an $\ell$ which satisfies $l_-=-l_+=1$. 
We take the reference background to have toric fan given by the two vectors $\vv_0$ and $\vv_2$. We must fix the asymptotic values of the constants $\alpha^I$ in the reference geometry, taking $\beta \alpha^{ I}_0= \Delta^{I}$, i.e.\ the $\mathfrak{p}^I=0$ values. 
The master formula \eqref{eq:STUnoncomp} gives
\begin{equation}
    S_{\mathrm{D3, ren}}^{(3+1;\{\cD_{0,2},I\})}=\frac{\ii N}{2}\,C_{IJK}\mathfrak {p}^J\big(2\Delta^K+\omega_a\mathfrak{p}^K\big)\, ,\qquad \omega_a=\begin{cases}
        \omega_1 &\text{for }\cD_0\, ,\\
        \omega_2 &\text{for }\cD_2\, ,
    \end{cases}
\end{equation}
where we used $\ell=\partial_{\psi_0}$. 

The renormalized on-shell action, using background subtraction of thermal AdS$_5$ is given by
\begin{equation}
    I_{\text{Soliton}}=\frac{N^2}{12}C_{IJK}(3\Delta^{I}\mathfrak{p}^J \mathfrak{p}^{K}+(\omega_1+\omega_2)\mathfrak{p}^I\mathfrak{p}^J \mathfrak{p}^{K})\, ,
\end{equation}
and as in the previous example one has 
\begin{equation}
     S_{\text{D3}}^{(3+1;\{\cD_1,I\})}=\frac{2\ii}{N}\frac{\partial I_{\text{Soliton}}}{\partial \mathfrak{p}^I}\, .
\end{equation}
The D3-brane is the order $N$ object conjugate to the magnetic flux $\mathfrak{p}^I$.

\subsubsection{Multi-bubble soliton}

Having studied the single bubble soliton we may extend to the multi-bubble version. Their fans are given by\footnote{Since many of the vector quantities here can be reduced to two-dimensional vectors we will employ the hat notation for two-dimensional vectors.}
\begin{equation}\label{eq:multibubfan}
    \vv_a=(0,\hat{\vv}_a)\, ,\quad a=0,...,d\, ,\qquad \hat{\vv}_0=(0,1)\, ,\quad \hat{\vv}_d=(1,0)\, ,\quad \det(\hat{\vv}_{a-1},\hat{\vv}_a)=-1\, .
\end{equation}
As in the single-bubble example the time circle never shrinks and so $M_5\cong S^1\times B$ with $B$ a smooth toric surface with fan $\hat{v}_a$ which is an iterated blow-up of $\mathbb{C}^2$, see figure \ref{fig:multibubble}. 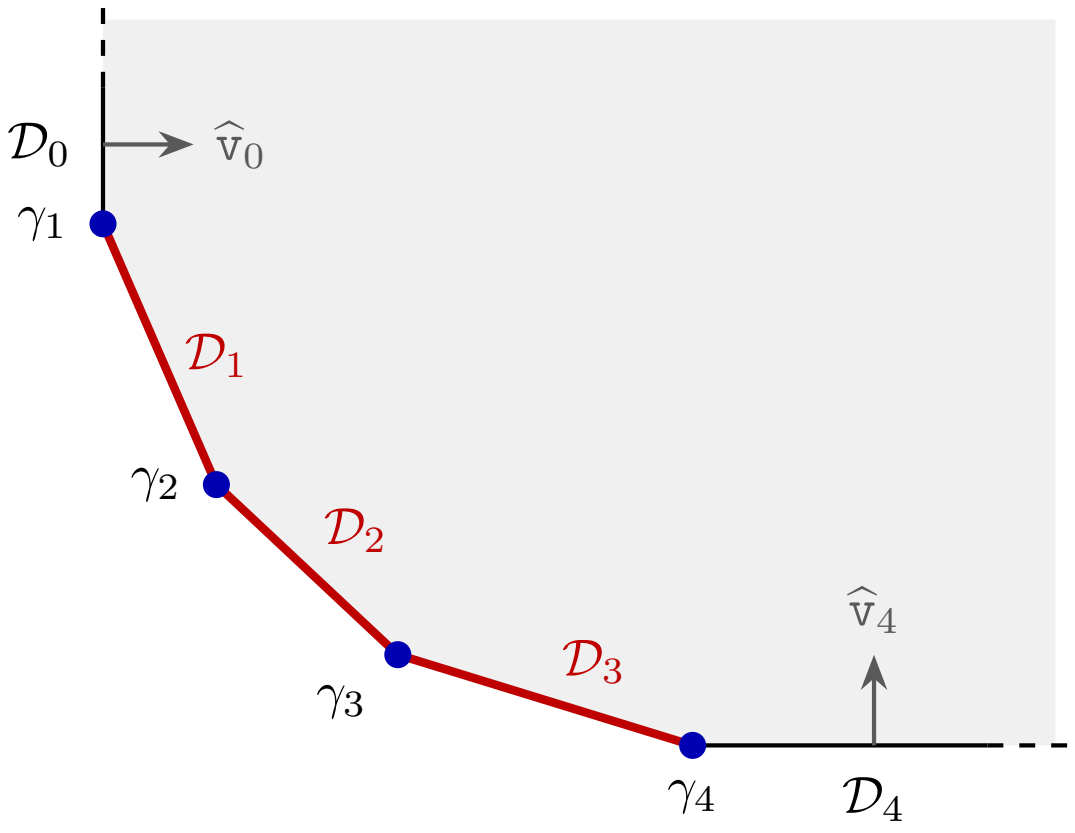
\begin{figure}[t]
\centering
\begin{tikzpicture}[scale=1.5,>=Stealth,
  every node/.style={font=\small},
  bub/.style={red!75!black,line width=1.6pt},
  leaf/.style={circle,fill=blue!70!black,inner sep=1.8pt},
  nrm/.style={->,gray!70!black,thick}]
 \fill[gray!12] (2.6,0)--(4.2,0)--(4.2,3.2)--(0,3.2)--(0,2.3)--(0.5,1.15)--(1.3,0.4)--cycle;
 \draw[thick] (2.6,0)--(3.9,0); \draw[thick,dashed] (3.9,0)--(4.3,0);
 \draw[thick] (0,2.3)--(0,2.9); \draw[thick,dashed] (0,2.9)--(0,3.3);
 \draw[bub] (2.6,0)--(1.3,0.4);
 \draw[bub] (1.3,0.4)--(0.5,1.15);
 \draw[bub] (0.5,1.15)--(0,2.3);
 \node[leaf,label={left:$\gamma_1$}] at (0,2.3) {};
 \node[leaf,label={left:$\gamma_2$}] at (0.5,1.15) {};
 \node[leaf,label={below left:$\gamma_3$}] at (1.3,0.4) {};
 \node[leaf,label={below:$\gamma_4$}] at (2.6,0) {};
 \draw[nrm] (0,2.65)--++(0.4,0) node[right]{$\hat{\vv}_0$};
 \draw[nrm] (3.4,0)--++(0,0.4) node[above]{$\hat{\vv}_4$};
 \node[left] at (-0.05,2.65) {$\cD_0$};
 \node[below] at (3.4,-0.05) {$\cD_4$};
 \node[red!75!black,right] at (0.27,1.72) {$\cD_1$};
 \node[red!75!black,above right=-1pt] at (0.9,0.78) {$\cD_2$};
 \node[red!75!black,above right=-1pt] at (1.95,0.2) {$\cD_3$};
 
\end{tikzpicture}
\caption{Toric diagram of a multi-bubble soliton \eqref{eq:multibubfan}. The non-compact divisors $\cD_0$ and $\cD_d$ reach the conformal boundary. They are joined by a chain of $d-1$ bubbles $\cD_a\cong S^1\times S^2$, each with its own flux $\mathfrak{p}^I_a$.  }
\label{fig:multibubble}
\end{figure}
The compact divisors $\cD_{a}$, $a=1,...,d-1$ all have the topology $\cD_a\cong S^1\times S^2$. The self-intersection, within $B$, of the two-sphere inside the divisor $\cD_a$ is given by $-e_a$ where
\begin{equation}
    \hat{\vv}_{a-1}+\hat{\vv}_{a+1}= e_a \hat{\vv}_a\, .
\end{equation}
As before we introduce the leaf constants $\beta\alpha_{(a)}^{I}=\Delta_{a}^{I}$ along with an integer transition $n_{a}^{I}$ for each bubble. We take the flux through each of the $S^2$'s of the bubbles to be
\begin{equation}
    \frac{1}{2\pi}\int_{S^2_a}F^{I}=\mathfrak{p}^{I}_{a}=-n_a^{I}(\vv_{a+1})\, .
\end{equation}
The condition $n^{I}_{a}(V)=\alpha_{(a)}^{I}-\alpha_{(a+1)}^{I}$ then reads 
\begin{equation}\label{eq:msDeltarel} 
    \Delta_{a}^{I}-\Delta_{a+1}^{I}= \beta \mathfrak{p}_{a}^{I} \det(\hat{\vv}_{a},\hat{V})\,.
\end{equation} 
We may solve for the integer transitions as
\begin{equation}
    \hat{n}^{I}_{a}= \mathfrak{p}^I_a~(-\hat{\vv}^2_a,\hat{\vv}_a^{1})\, .
\end{equation}
Finally the smoothness of the boundary gauge transformation fixes 
\begin{equation}
    n_0^{I}=(0,a_0^{I},0)\, ,\qquad n_d^{I}=(0,0,a_{d}^{I})\, . 
\end{equation}
Requiring that the gauge transformation between the two ends is the same as the chain of gauge transformations going along the chain of bubbles gives
\begin{equation}
    -n_0^{I}-n_{d}^{I}=\sum_{a=1}^{d-1}n_{a}= \sum_{a=1}^{d-1}\mathfrak{p}_a^{I}~(0,-\hat{\vv}_a^{2},~\hat{\vv}_a^1)\, ,
\end{equation}
and therefore
\begin{equation}
    a_0^I= \sum_{a=1}^{d-1} \mathfrak{p}_a^{I} \hat{\vv}_a^{2}\, ,\qquad a_d^I= -\sum_{a=1}^{d-1} \mathfrak{p}_a^{I} \hat{\vv}_a^{1}\, .
\end{equation}
Fixing the boundary value $\Delta_0=\Delta_{d+1}=\Delta$ we find, upon solving the iterative relation, \eqref{eq:msDeltarel}
\begin{equation}
\Delta_b^{I}=\Delta +\sum_{a=b}^{d-1}\mathfrak{p}_{a}^{I} \omega_1 \hat{\vv}_a^{2}+\sum_{a=1}^{b-1}\mathfrak{p}_{a}^{I} \omega_2 \hat{\vv}_a^{1}\, ,
\end{equation}
which for $d=2$ agrees with the bubble data in the previous section.
Finally, from \eqref{eq:magfixing}, supersymmetry imposes that the magnetic charges satisfy 
\begin{equation}\label{eq:multibubpconstraint}
    \sum_{I=1}^{3}\mathfrak{p}_a^I = e_a-2\, ,\qquad \sum_{I=1}^{3} \Delta^{I}=\omega_1+\omega_2-2\pi \ii\, .
\end{equation}

Consider now the $(1+3)$ probes for the soliton, we find 
\begin{equation}
     S_{\mathrm{D3}}^{(1+3;\{\gamma_b,I\})}=-\ii N\Delta^I_b\, ,\qquad b=1,\dots,d\, .
\end{equation}
For the compact divisors the on-shell action of the wrapped branes is 
\begin{equation}
    S_{\mathrm{D3}}^{(3+1;\{\cD_a,I\})} =\frac{\ii N}{2}\,C_{IJK}\,\mathfrak{p}^J_a\big(\Delta^K_a+\Delta^K_{a+1}\big)\, .
\end{equation} 
For the non-compact divisors define
\begin{equation}
    {P}_0^{I}=\sum_{a=1}^{d-1}\mathfrak{p}_a^{I}\hat{\vv}_{a}^{2}\, ,\qquad {P}_d^{I}=\sum_{a=1}^{d-1}\mathfrak{p}_a^{I}\hat{\vv}_{a}^{1}\, ,
\end{equation}
then one finds ($b\in \{0,d\}$), 
\begin{align}
    S_{\mathrm{D3, ~ren}}^{(3+1;\{\cD_b,I\})}
 &=\frac{\ii N}{2}\,C_{IJK}\, P^J_b\big(2\Delta^K+\omega_{(b)} P^K_{b}\big)\, ,\qquad \omega_{(b)}=\begin{cases}
     \omega_1 & \text{for } b=0\, ,\\
     \omega_2 & \text{for } b=d\, .\\
 \end{cases}
\end{align}

Finally, it is interesting to note that the on-shell action of the compact bubble probes is once again given by the gradient of the localized bulk on-shell action. For the multi-bubble soliton, with the thermal AdS background subtraction prescription employed, the on-shell action is 
\begin{equation}
    I_{\text{multi-bubble}}=\frac{N^2}{12}C_{IJK} \bigg[\frac{\Delta^{I}\Delta^{J}\Delta^{K}}{\omega_1 \omega_2}-\sum_{b=1}^{d} \frac{\Delta_b^{I}\Delta_{b}^{J}\Delta_{b}^{K}}{\epsilon^{-}_b\epsilon^+_{b}}\bigg]\, ,
\end{equation}
where 
\begin{equation}
\epsilon_{b}^{-}= \beta \det(\vv_b  , V, \ell)\, ,\quad \epsilon_{b}^{+}= -\beta \det(\vv_{b-1}  , V, \ell)\, ,\quad \ell =\partial_{\psi_0}\, .
\end{equation}
Consider the derivative
\begin{equation}\label{eq:Dderiv}
    D^{I}_a=\frac{\partial \ \ \ }{\partial\mathfrak p^I_{a-1}}+\frac{\partial \ \ \ }{\partial\mathfrak p^I_{a+1}}-e_a\frac{\partial \ \ }{\partial\mathfrak p^I_a}\,,
\end{equation}
which satisfies
\begin{align}
    D_a^{I} \Delta_a^{J} &= -
    \delta^{IJ}\det(\hat{\vv}_{a-1},\hat{V})\, ,\quad D_{a}^{I}\Delta_{a+1}^{J}=\delta^{IJ}\det(\hat{\vv}_{a+1},\hat{V})\, ,  \quad
    D_a^{I} \Delta_b^{J}=0\text{ otherwise}\, .
\end{align}
It follows that the compact brane probes are given by 
\begin{equation}
   S_{\mathrm{D3}}^{(3+1;\{\cD_a,I\})}=-\frac{2\ii}{N}\,D^I_a I_{\text{multi-bubble}}\,,
\end{equation}
where one should treat the $\mathfrak{p}^I_a$ as independent before imposing the constraint \eqref{eq:multibubpconstraint}.

\subsubsection{Black ring}

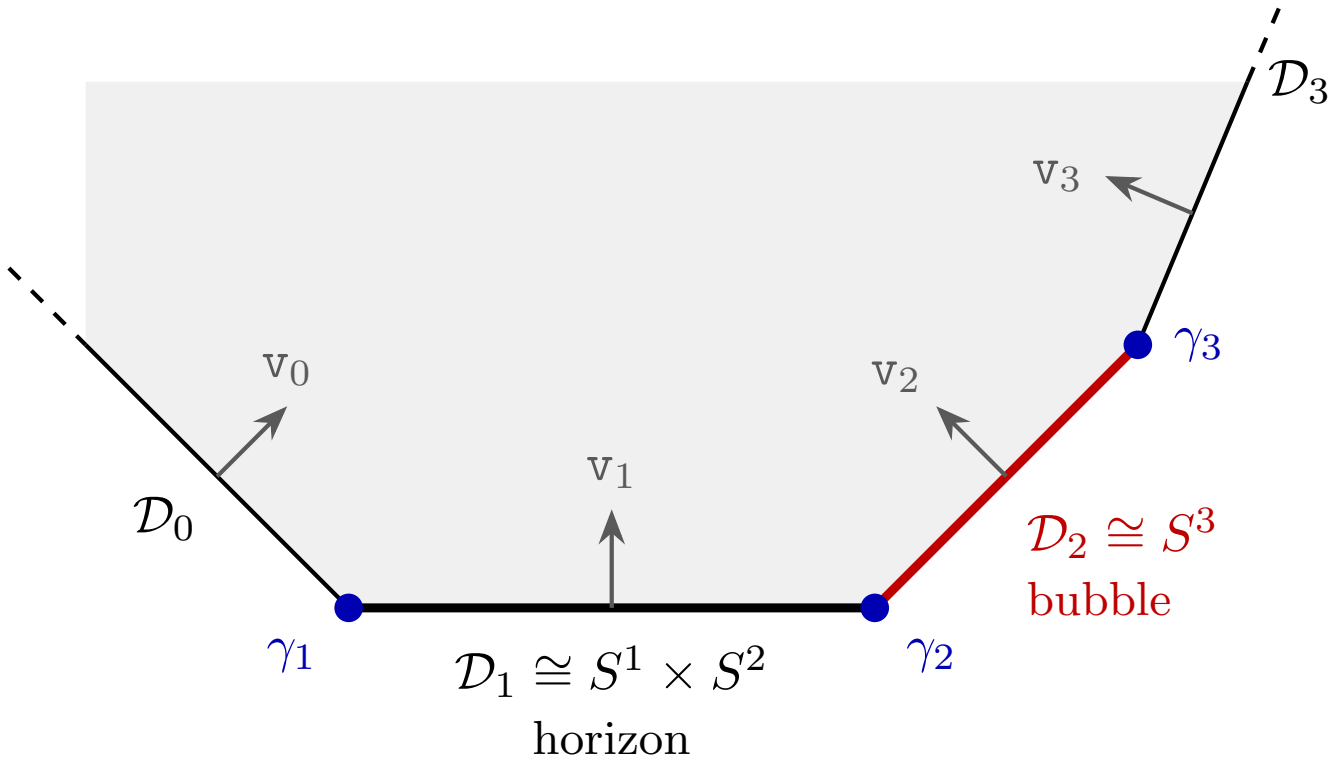
\begin{figure}[t]
\centering
\begin{tikzpicture}[scale=1.45,>=Stealth,
  every node/.style={font=\small},
  hor/.style={line width=1.7pt,black},
  bub/.style={red!75!black,line width=1.7pt},
  lf/.style={circle,fill=blue!70!black,inner sep=1.9pt},
  nrm/.style={->,gray!70!black,thick}]
 \fill[gray!12] (-1.2,1.2)--(0,0)--(2.4,0)--(3.6,1.2)--(4.1,2.4)--(-1.2,2.4)--cycle;
 \draw[thick,dashed] (-1.55,1.55)--(-1.2,1.2); \draw[thick] (-1.2,1.2)--(0,0);
 \draw[hor] (0,0)--(2.4,0);
 \draw[bub] (2.4,0)--(3.6,1.2);
 \draw[thick] (3.6,1.2)--(4.1,2.4); \draw[thick,dashed] (4.1,2.4)--(4.25,2.75);
 \node[lf,label={[blue!70!black]below left:{$\gamma_1$}}] at (0,0) {};
 \node[lf,label={[blue!70!black]below right:{$\gamma_2$}}] at (2.4,0) {};
 \node[lf,label={[blue!70!black]right:{$\gamma_3$}}] at (3.6,1.2) {};
 \draw[nrm] (-0.6,0.6)--++(0.32,0.32) node[above]{$\vv_0$};
 \draw[nrm] (1.2,0)--++(0,0.45) node[above]{$\vv_1$};
 \draw[nrm] (3.0,0.6)--++(-0.32,0.32) node[above left=-2pt]{$\vv_2$};
 \draw[nrm] (3.85,1.8)--++(-0.4,0.17) node[left]{$\vv_3$};
 \node[below left] at (-0.6,0.6) {$\cD_0$};
 \node[right] at (4.1,2.4) {$\cD_3$};
 \node[below,align=center] at (1.2,-0.08) {$\cD_1\cong S^1\times S^2$\\[-1pt]\footnotesize horizon};
 \node[below right,red!75!black,align=left] at (3.0,0.55) {$\cD_2\cong S^3$\\[-1pt]\footnotesize bubble};
\end{tikzpicture}
\caption{Toric diagram of the black ring fan \eqref{eq:ringfan}. The edges are the divisors $\cD_a$, with inward normals $v_a$; dashed ends are non-compact. The two compact divisors are the horizon $\cD_1\cong S^1\times S^2$, on which the thermal circle shrinks, and the exterior bubble $\cD_2\cong S^3$. Since $\vv_2=\pm \vv_0$, the same circle $\psi_2$ shrinks at both ends of the horizon, which makes its topology $S^1\times S^2$ rather than $S^3$. The leaves $\gamma_1$ and $\gamma_2$ are copies of the $\psi_1$-circle, and $\gamma_3$ is the thermal circle. }
\label{fig:ring}
\end{figure}

We may also consider the black ring with toric fan conjectured in \cite{Colombo:2025yqy}:
\begin{equation}\label{eq:ringfan}
    \vv_0=(0,0,1)\, ,\quad \vv_1=(1,0,0)\, ,\quad \vv_2=(0,0,- 1)\, ,\quad \vv_3=(0,1,0)\, ,
\end{equation}
see figure \ref{fig:ring}.\footnote{
Taking $+1$ instead of $-1$ in $\vv_2$ gives the fan of the asymptotically flat ring; the $-1$ is the one conjectured in \cite{Colombo:2025yqy} for the asymptotically AdS ring. The two fans differ for the probes. 
In the timelike class $V\hook \cX=0$ and $V\hook \omega=0$ and so $\cX$ and $\omega$ live on $V^{\perp}$ where $\cX$ is a Hermitian form with complex structure $\cJ$. A real two-plane $P\subset V^{\perp}$ is a complex line if $\cJ P=P$. It follows that $P$ is a complex line if and only if $\omega|_P=0\Leftrightarrow \cX|_P=\pm \vol_P$. The $\kappa$-symmetry condition then imposes that the three-cycle is calibrated by $-\sigma_0\wedge \cX$ which defines a complex orientation on $P$. 
Therefore a $(3+1)$ brane on $\cD_a\times L_I$ with $\cD_a\cong S^1\times S^2$ is supersymmetric only if the $S^2$ is $\cX$-holomorphic. Since the spinor has charge $+\tfrac{1}{2}$ at every leaf, this requires $\vv_{a+1}\equiv-\vv_{a-1}$ mod $\vv_a$, or equivalently that the weights at the two poles are opposite. For $\vv_2=-\vv_0$ the horizon satisfies this, however for $\vv_2=+\vv_0$ the worldvolume is calibrated as a brane near one pole and as an anti-brane near the other, so no supersymmetric D3-brane wraps the horizon. For the soliton bubbles one has $\vv_{a-1}+\vv_{a+1}=e_a \vv_{a}$ and so the soliton bubbles are supersymmetric.
}
No explicit solution is known which is asymptotically AdS, though asymptotically flat examples are known, \cite{Elvang:2004rt,Gauntlett:2004qy}.
We assume that a smooth solution exists. The fan forces $f$ to take an opposite sign at the leaf $\gamma_3$, since the sign of $\det(\partial_{\psi_0},\vv_{a-1},\vv_{a})$ changes with respect to the leaf for thermal AdS, whilst the charges of the spinor remain the same. This implies that for a real section $f$ would vanish on an evanescent ergosurface \cite{Niehoff:2016gbi} separating $\gamma_3$ from the boundary, as happens for the asymptotically flat rings of \cite{Kunduri:2014kja}. On the complex saddle we assume $f\neq0$ on the brane worldvolumes. The same assumption holds for the Lens below. 
We take the same supersymmetric Killing vector as in the previous examples. 

The ring carries dipole fluxes $\mathfrak{p}^I$ through the $S^2$ of the horizon. Using {\eqref{eq:fluxB}}, with $\ell=-\vv_3$ (note that we require $l_-=+1$ to apply \eqref{eq:fluxB}), we have
\begin{equation}
    \mathfrak{p}^I=-\frac{\beta(\alpha^I_1-\alpha^I_2)}{\omega_2}\, .
\end{equation}
We may solve this as
\begin{equation}
    \beta \alpha_{(1)}^{I}=\Delta^I\, ,\qquad \beta \alpha_{(2)}^{I}=\beta \alpha_{(3)}^{I}=\Delta^I +\omega_2 \mathfrak{p}^I\equiv \chi^I\, .
\end{equation}
The regularity conditions fix the $n$'s uniquely as
\begin{equation}
   n_0^{I}=0\, ,\qquad  n_1^{I}=\mathfrak{p}^I (0,0,1)\, ,\qquad n_2^{I}=0\, ,\qquad n_3^{I}  = - \mf{p}^I(0,0,1) \, .
\end{equation}
A similar argument as in footnote \ref{foot:omegaarg} allows us to find a constraint on the $\mathfrak{p}^I$. Here the self intersection of the sphere is 0 and therefore we find
\begin{equation}
    \sum_{I=1}^{3} \mathfrak{p}^I=-2\, , \qquad \sum_{I =1}^{3}\Delta^{I}=\omega_1+\omega_2-2\pi\ii\, .
\end{equation}

For the $(1+3)$ brane probes we find that the brane probe action is
\begin{equation}
    S_{\mathrm{D3}}^{(1+3;\{\gamma_1,I\})}=\frac{2\pi N\Delta^I}{\omega_1}\, ,\qquad S_{\mathrm{D3}}^{(1+3;\{\gamma_2,I\})}=\frac{2\pi N\chi^I}{\omega_1}\, , \qquad S_{\mathrm{D3}}^{(1+3;\{\gamma_3,I\})}=\ii N\chi^I\, .
\end{equation}
Moving onto the $(3+1)$ branes we have two different classes of compact three-cycle to wrap, either the horizon $\cD_1$ or the bubble $\cD_2$. For the horizon, the master formula \eqref{eq:STU3+1final}, with $\ell=-\partial_{\psi_1}$, gives
\begin{equation}
    S_{\mathrm{D3}}^{(3+1;\{\cD_1,I\})}=-\frac{\pi N}{\omega_1}C_{IJK}\mathfrak{p}^J(2 \Delta^{K}+\omega_2 \mathfrak{p}^{K})\, .
\end{equation}
On the other hand, for the bubble one needs to take $\ell=-\partial_{\psi_0}-\partial_{\psi_1}$, and the on-shell action is
\begin{equation}
    S_{\mathrm{D3}}^{(3+1;\{\cD_2,I\})}=\frac{\ii N}{2\omega_1} C_{IJK} \chi^{J}\chi^{K}\, .
\end{equation}
The action of the defect branes follows by substituting the above into \eqref{eq:STUnoncomp} giving
\begin{align}
    S_{\mathrm{D3, ren}}^{(3+1;\{\cD_0,I\})}&=-\frac{\ii N}{2\omega_1}\,C_{IJK}\Delta^J\Delta^K\, ,\\
    S_{\mathrm{D3, ren}}^{(3+1;\{\cD_3,I\})}&=\frac{\ii N}{2}\,C_{IJK}\mathfrak{p}^{J}(2\Delta^K+\omega_2 \mathfrak{p}^K)\, .
\end{align}

As in previous sections the horizon and bubble actions are the gradients 
\begin{equation}
    S^{(3+1;\{\cD_1,I\})}_{\mathrm{D3}}=\frac{4\pi}{N}\frac{\partial I_{\mathrm{ring}}}{\partial\Delta^I}\Big|_{\mathfrak p}\, ,\qquad S^{(3+1;\{\cD_2,I\})}_{\mathrm{D3}}=-\frac{2\ii}{N}\frac{\partial I_{\rm ring}}{\partial\mathfrak p^I}\Big|_{\Delta}\, ,
\end{equation} 
where the on-shell action is 
\begin{equation}
    I_{\rm ring}=\frac{N^2}{12}C_{IJK}\frac{\Delta^I\Delta^J\Delta^K-\chi^I\chi^J\chi^K}{\omega_1\omega_2}\,.
\end{equation}
These are the same relations as for the black hole and below, the lens. 


\subsubsection{Black lens}

\begin{figure}[t]
\centering
\begin{tikzpicture}[scale=1.45,>=Stealth,
  every node/.style={font=\small},
  hor/.style={line width=1.7pt,black},
  bub/.style={red!75!black,line width=1.7pt},
  lf/.style={circle,fill=blue!70!black,inner sep=1.9pt},
  nrm/.style={->,gray!70!black,thick},
  cyc/.style={blue!60!black,thick,dash pattern=on 3pt off 2pt}]
 \fill[gray!12] (-1.2,1.2)--(0,0)--(2.4,0)--(3.6,1.2)--(4.1,2.4)--(-1.2,2.4)--cycle;
 \draw[thick,dashed] (-1.55,1.55)--(-1.2,1.2); \draw[thick] (-1.2,1.2)--(0,0);
 \draw[hor] (0,0)--(2.4,0);
 \draw[bub] (2.4,0)--(3.6,1.2);
 \draw[thick] (3.6,1.2)--(4.1,2.4); \draw[thick,dashed] (4.1,2.4)--(4.25,2.75);
 \draw[cyc] (0,0) .. controls (0.9,1.0) and (2.6,1.4) .. (3.6,1.2);
 \node[blue!60!black,font=\footnotesize] at (1.55,1.42) {$S^2$ swept by $\partial_{\psi_2}$};
 \node[lf,label={[blue!70!black]below left:{$\gamma_1$}}] at (0,0) {};
 \node[lf,label={[blue!70!black]below right:{$\gamma_2$}}] at (2.4,0) {};
 \node[lf,label={[blue!70!black]right:{$\gamma_3$}}] at (3.6,1.2) {};
 \draw[nrm] (-0.6,0.6)--++(0.32,0.32) node[above]{$\vv_0$};
 \draw[nrm] (1.2,0)--++(0,0.45) node[above]{$\vv_1$};
 \draw[nrm] (3.0,0.6)--++(-0.32,0.32) node[above left=-2pt]{$\vv_2$};
 \draw[nrm] (3.85,1.8)--++(-0.4,0.17) node[left]{$\vv_3$};
 \node[below left] at (-0.6,0.6) {$\cD_0$};
 \node[right] at (4.1,2.4) {$\cD_3$};
 \node[below,align=center] at (1.2,-0.08) {$\cD_1\cong L(2,1)$\\[-1pt]\footnotesize horizon};
 \node[below right,red!75!black,align=left] at (3.0,0.55) {$\cD_2\cong S^3$\\[-1pt]\footnotesize bubble};
\end{tikzpicture}
\caption{Toric diagram of the black lens fan \eqref{eq:lensfan}. Observe that one can construct a two-sphere arising from the shrinking $\partial_{\psi_2}$ cycle at the $\gamma_1$ and $\gamma_3$ leaves. On the horizon we have different circles shrinking giving $p_1=2$ and therefore a lens space. }
\label{fig:lenstoric}
\end{figure}
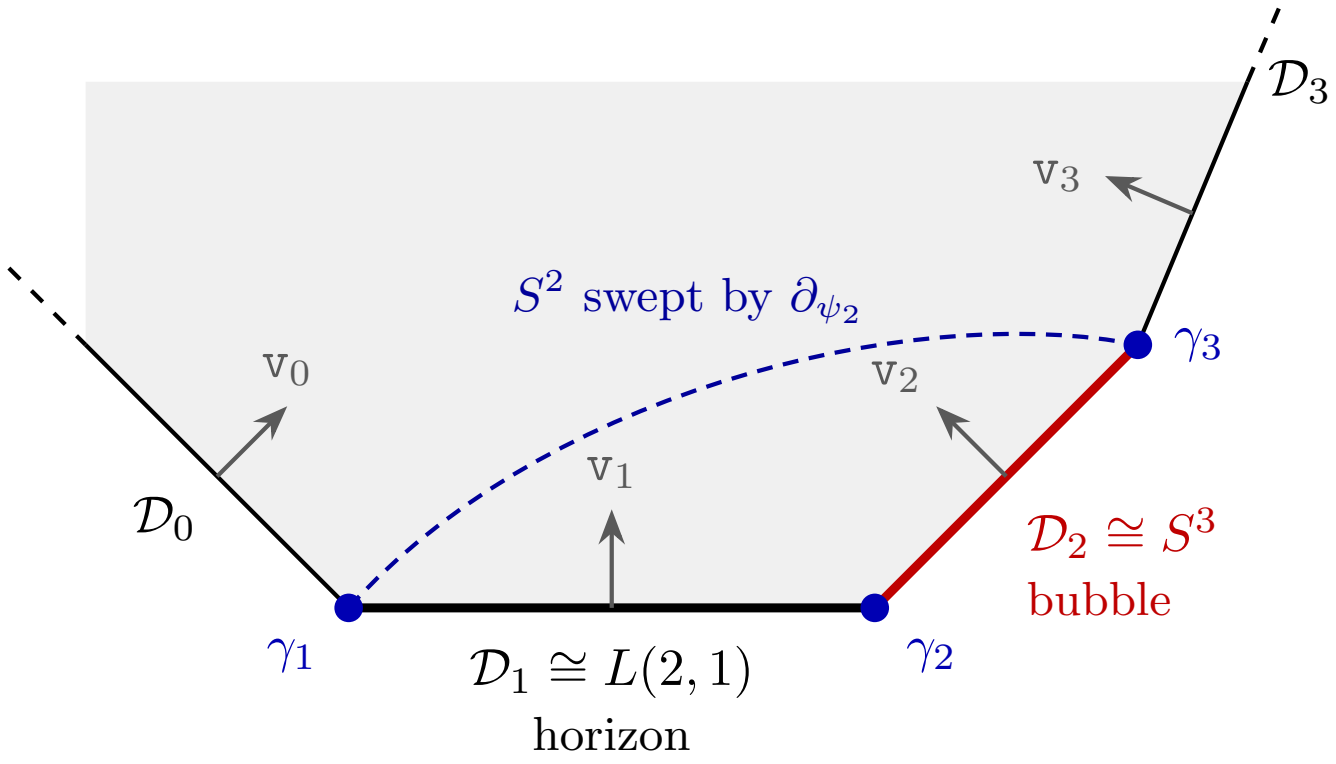

For the black lens, the fan is given by the following four vectors
\begin{equation}\label{eq:lensfan}
 \vv_0=(0,0,1)\, ,\qquad \vv_1=(1,0,0)\, ,\qquad \vv_2=(0,2,-1)\, ,\qquad \vv_3=(0,1,0)\, ,
\end{equation}
see figure \ref{fig:lenstoric}.
No explicit asymptotically AdS solution is known in this case. Only the supersymmetric black lens with $L(2,1)$ horizon in ungauged supergravity found in \cite{Kunduri:2014kja} is known. We will assume that such a solution exists and gives predictions for the brane on-shell actions.
As in all the previous examples the supersymmetric Killing vector $V$ is given by \eqref{eq:KN-V}.

We take the magnetic fluxes through the two-sphere to be $\mathfrak{p}^I$. Let $\Delta^I$ be the boundary chemical potential, then by a large gauge transformation one can pick $n_0=0$. Similarly, for $n_2^{I}$ one may use large gauge transformations so that $n_2^{I}=0$. Using that going around the fan the transitions $n$ compose to vanish one has $n_1^{I}=-n_3^{I}$. Finally, using that the magnetic charge is given by $\mathfrak{p}^{I}=n_1^{I}(\vv_0)=-n_1^{I}(\vv_2)$ we find that
\begin{equation}
    n_1^{I}=\mathfrak{p}^{I}(0,0,1)=-n_3^{I}\, .
\end{equation}
It then follows that 
\begin{equation}
    \beta \alpha_{(1)}^{I}=\Delta^{I}\, ,\quad \beta \alpha_{(2)}^{I}=\beta \alpha_{(3)}^{I} =\Delta^{I} +\omega_2 \mathfrak{p}^{I}\equiv\chi^{I}\, .
\end{equation}
To fix the constraint amongst the $\mathfrak{p}^{I}$ it is useful to study the charge of the spinor under the three U$(1)$'s. On the boundary $\epsilon$ has charges $q=\tfrac{1}{2}(1,1,1)$. The charge along both shrinking circles at the leaf $\gamma_1$ is $\tfrac{1}{2}$. The gauge regular at both $\gamma_2$ and $\gamma_3$ differs from it by $-n_1$ and therefore the charges there are
\begin{equation}
    q^{(2)}=\frac{1}{2}\Big(1,1,1+\sum_{I=1}^{3} \mathfrak{p}^I\Big)\, .
\end{equation}
Along both $\vv_1$ and $\vv_3$ these give $\tfrac{1}{2}$ however along $\vv_2$ enforcing that the charge is $\tfrac{1}{2}$ fixes 
\begin{equation}
    \sum_{I=1}^{3}\mathfrak{p}^{I}=0\, ,
\end{equation}
and the boundary constraint gives:
\begin{equation}
\Delta^1+\Delta^2+\Delta^3=\omega_1+\omega_2-2\pi \ii\, .
\end{equation}

For the $(1+3)$ probe branes we find
\begin{equation}
    S_{\mathrm{D3}}^{(1+3;\{\gamma_1,I\})}=\frac{2\pi N\Delta^I}{\omega_1}\, ,\qquad
 S_{\mathrm{D3}}^{(1+3;\{\gamma_2,I\})}=\frac{2\pi N\chi^I}{\omega_1+2\omega_2}\, , \qquad S_{\mathrm{D3}}^{(1+3;\{\gamma_3,I\})}=\ii N\chi^I\, .
\end{equation}
Moving along to the compact $(3+1)$ branes we find that in the horizon the on-shell probe brane action is 
\begin{equation}
    S_{\mathrm{D3}}^{(3+1;\{\cD_1,I\})}=\pi N\,C_{IJK}\bigg[\frac{\Delta^J\Delta^K}{\omega_1\omega_2}-\frac{\chi^J\chi^K}{\omega_2(\omega_1+2\omega_2)}\bigg]\, ,
\end{equation}
whilst for the bubble 
\begin{equation}
    S_{\mathrm{D3}}^{(3+1;\{\cD_2,I\})}=\frac{\ii N}{2(\omega_1+2\omega_2)}\,C_{IJK}\chi^J\chi^K\,.
\end{equation}
Finally for the non-compact probe branes we obtain
\begin{equation}
 S_{\mathrm{D3,ren}}^{(3+1;\{\cD_0,I\})}=-\frac{\ii N}{2\omega_1}\,C_{IJK}\Delta^J\Delta^K\, ,
 \qquad
   S_{\mathrm{D3, ren}}^{(3+1;\{\cD_3,I\})}=\frac{\ii N}{2}\,C_{IJK}\mathfrak{p}^{J}(2\Delta^K+\omega_2 \mathfrak{p}^K)\, ,
 \end{equation}
 which are the same as for the black ring as expected since the asymptotic data going into the integral are the same in the two geometries.  
 
 The localized on-shell action of the lens fan \cite{Colombo:2025yqy} is,
\begin{equation}
 I_{\rm lens}=\frac{N^2}{12}C_{IJK}\bigg[\frac{\Delta^I\Delta^J\Delta^K}{\omega_1\omega_2}-\frac{\chi^I\chi^J\chi^K}{\omega_2(\omega_1+2\omega_2)}\bigg]\, .
\end{equation}
The $(3+1)$ probes are again its gradients, with the same coefficients as for the ring:
\begin{equation}
 S_{\mathrm{D3}}^{(3+1;\{\cD_1,I\})}=\frac{4\pi}{N}\,\frac{\partial I_{\rm lens}}{\partial\Delta^I}\bigg|_{\mathfrak p}\, ,
 \qquad
 S_{\mathrm{D3}}^{(3+1;\{\cD_2,I\})}=-\frac{2\ii}{N}\,\frac{\partial I_{\rm lens}}{\partial\mathfrak p^I}\bigg|_{\Delta}\, .
\label{eq:lens-gradients}
\end{equation}
The observant reader will notice that the bubble gradient here differs by a sign from the one in the soliton. The sign arises because of the self-intersection of the $S^2$ and one should really replace the derivative with respect to $\mathfrak{p}^I$ above with the derivative in equation \eqref{eq:Dderiv}. The self-intersection is $-1$ for the soliton.


\subsubsection{Black saddle}

For our final example we will study the black saddle with toric fan
\begin{equation}
 \vv_0=(0,0,1)\, ,\qquad \vv_1=(r,x,y)\, ,\qquad \vv_2=(0,1,0)\, ,
\label{eq:saddlefan}
\end{equation}
with $r\geq 1$ and $\text{gcd}(r,x)=1=\text{gcd}(r,y)$, which ensures that $M_5$ is smooth. For $r=1$ the fan is an SL$(3,\mathbb{Z})$ transformation of the spherical black hole with the $\omega_{1,2}$ shifted by integer multiples of $2\pi \ii$. For $r>1$ the saddles are $\mathbb{Z}_r$ quotients of these with $\pi_1(M_5)=\mathbb{Z}^3/\langle v_a\rangle=\mathbb{Z}_r$. As in the spherical black hole the only compact divisor is the horizon which is a lens space in this case. 
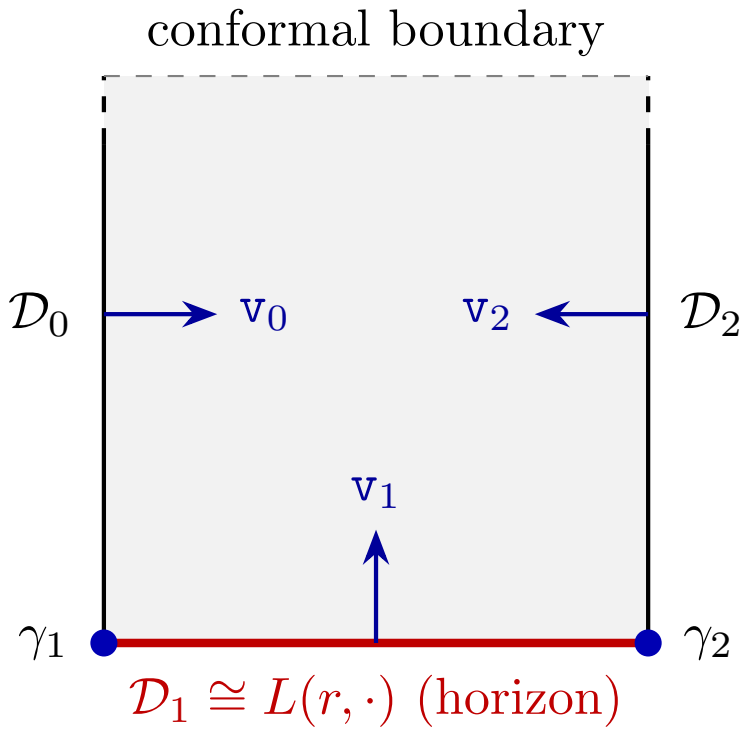
\begin{figure}[t]
\centering
\begin{tikzpicture}[scale=1.5,>=Stealth,
  every node/.style={font=\small},
  hor/.style={red!75!black,line width=1.6pt},
  edge/.style={black,thick},
  leaf/.style={circle,fill=blue!70!black,inner sep=1.8pt},
  nrm/.style={->,blue!60!black,thick}]
 \fill[gray!10] (0,0)--(2.4,0)--(2.4,2.5)--(0,2.5)--cycle;
 \draw[edge] (0,0)--(0,2.2);
 \draw[edge] (2.4,0)--(2.4,2.2);
 \draw[edge,dashed] (0,2.2)--(0,2.5);
 \draw[edge,dashed] (2.4,2.2)--(2.4,2.5);
 \draw[dashed,gray] (0,2.5)--node[above,black]{conformal boundary}(2.4,2.5);
 \draw[hor] (0,0)--(2.4,0);
 \draw[nrm] (0,1.45)--++(0.5,0) node[right]{$\vv_0$};
 \draw[nrm] (1.2,0)--++(0,0.5) node[above]{$\vv_1$};
 \draw[nrm] (2.4,1.45)--++(-0.5,0) node[left]{$\vv_2$};
 \node[left] at (-0.05,1.45) {$\cD_0$};
 \node[right] at (2.45,1.45) {$\cD_2$};
 \node[below,red!75!black] at (1.2,-0.05) {$\cD_1\cong L(r,\cdot)$ (horizon)};
 \node[leaf,label={left:$\gamma_1$}] at (0,0) {};
 \node[leaf,label={right:$\gamma_2$}] at (2.4,0) {};
 
\end{tikzpicture}
\caption{Toric diagram of the black saddles \eqref{eq:saddlefan}. As for the black hole, figure \ref{fig:KN-toric}, the orbit space is a half-strip with a single compact divisor, the horizon $\cD_1$, and two non-compact divisors reaching the conformal boundary. The shrinking vector $\vv_1=(r,x,y)$ makes $\cD_1$ a lens space $L(r,q)$ and $M_5$ a $\mathbb Z_r$ quotient of the black hole for $r>1$. A flat connection $M$ is turned on in the geometry.}
\label{fig:saddletoric}
\end{figure}
We fix the chemical potential at infinity by $\beta\alpha_{(0)}^{I}=\Delta^{I}$ and the spinor charge vector to be $q_{(0)}=\tfrac{1}{2}(1,1,1)$. For the transition to the first leaf we have that in general a well defined gauge transformation is given by
\begin{equation}
    n_0^{I}=(c_0^{I},m_1^{I},0)\, .
\end{equation}
The charge of the spinor after the gauge transformation is then
\begin{equation}
    q_{(1)}=\frac{1}{2}\bigg(1+\sum_{I=1}^{3} c_0^I, 1+\sum_{I=1}^{3} m_1^{I},1\bigg)\, .
\end{equation}
Requiring charge $\tfrac{1}{2}$ along $\vv_1$ gives
\begin{equation}
    r \sum_{I=1}^{3} c_0^{I}+x \sum_{I=1}^{3} m_1^{I}+r +x +y=1\, ,
\end{equation}
which is the same condition at $\gamma_2$ for the transition functions 
\begin{equation}
    n_1^{I}=\Big(c_0^{I}-c_2^{I},-m_1^{I},-m_2^{I}\Big)\, ,\quad n_2^{I}=\Big(c_2^{I},0,m_2^{I}\Big)\, .
\end{equation}
Requiring $n_1(\vv_1)=0$ then gives
\begin{equation}\label{eq:bsaddlerelation}
    r(c_0^{I}+c_2^{I})+ y m_2^{I}+x m_1^{I}=0\, ,
\end{equation}
which must be an integer equation. 

Large gauge transformations at $U_{(1)}$ shift $(c_0^{I},m_1^{I})$ by $k^{I}(-x, r)$, 
at $U_{(2)}$ shifts $(c_2^{I}, m_2^I)$ by $k_2^{I} (-y, r)$ and finally the one at $U_{(0)}$ shifts $(c_0^I,c_2^I)$ by $k_0^{I}$ simultaneously whilst also shifting $\Delta^{I}$. In each case we take $k_{0,1,2}^{I}$ to be an integral vector. 
The combination 
\begin{equation}
    \mu^{I}\equiv \frac{x m_1^{I}}{r}+ c_0^{I}=\frac{y m_2^I}{r}+c_2^{I}\,, 
\end{equation}
is invariant under $k_1, k_2$ shifts whilst it changes by an integer under $k_0$. The gauge invariant part is therefore the fractional part
\begin{equation}
    M^{I}\equiv \mu^{I} \mod 1\,, \qquad r M^{I}\in \{0,...,r-1\}\, .
\end{equation}
This is the holonomy of a flat connection around the generator of $\pi_1(M_5)=\mathbb{Z}_r$, see \cite{Colombo:2025yqy}. 

For the black saddle we take the Killing vector to be
\begin{equation}
    V=\frac{1}{\beta}\bigg(\frac{2\pi \ii}{r} \vv_1 -\hat{\omega}_1 \vv_2 -\hat{\omega}_2 \vv_0\bigg)\, ,\qquad \hat{\omega}_1\equiv \omega_1+\frac{2\pi \ii x}{r}\, ,\quad \hat{\omega}_2 \equiv \omega_2 +\frac{2\pi\ii y}{r}\, .
\end{equation} 
On the horizon the circle generated by $\vv_1$ shrinks  and the thermal part of $V$ acts as a rotation with angular velocities $\hat{\omega}_a$. Then from the definition of the transition functions we find
\begin{equation}
    \beta\alpha_{(a)}^{I}=\Delta^{I}_a\, ,\qquad \Delta_1^{I}=\overline{\varphi}^{I}-\hat{\omega}_1 m_1^{I}\, ,\qquad \Delta^{I}_{2}=\overline{\varphi}^{I}-\hat{\omega}_2 m_2^{I}\, ,\qquad \overline{\varphi}^{I}\equiv \Delta^{I}+2\pi \ii \mu^{I}\, .
\end{equation}
The potential $\overline{\varphi}$ is invariant under all the large gauge transformations and the asymptotic holonomy is $\Delta^{I}=\overline{\varphi}^{I} -2\pi \ii M \mod(2\pi \ii)$. With the new variables the supersymmetry constraints become
\begin{equation}\label{eq:saddlesusy}
\overline{\varphi}^1+\overline{\varphi}^2+\overline{\varphi}^3=\hat{\omega}_1+\hat{\omega}_2-\frac{2\pi\ii}{r}\, ,
 \qquad
 r\sum_IM^I\equiv x+y-1\mod r\,
\end{equation}
The second implies that supersymmetry fixes the sum of flat connections. 

Consider now probes wrapping cycles of the form $(1+3)$. It is simple to find that on the leaves we have 
\begin{equation}\label{eq:saddle1+3}
    S_{\mathrm{D3}}^{(1+3;\{\gamma_a,I\})}=\frac{2\pi N\Delta^I_a}{r\,\hat{\omega}_a}\, .
\end{equation}
This depends on the flat connection through the $m_a^{I}$ and a shift $m_a\rightarrow m_a+ r$ changes the action by $-2\pi N$ which is invisible in $\me^{\ii S}$.

For the probe brane wrapping the compact divisor we have\footnote{One should reinstate the $l_{\pm}$ here as in general it is not possible to find such an $\ell$. We have performed the computation keeping them general but specialized in the presented general formulae which strictly do not apply here. }
\begin{equation}\label{eq:saddle3+1}
    S_{\mathrm{D3}}^{(3+1;\{\cD_1,I\})}
 =\pi N\,C_{IJK}\bigg[\frac{\overline{\varphi}^J\overline{\varphi}^K}{r\,\hat{\omega}_1\hat{\omega}_2}-r\bar{x}\bar{y}\,M^J M^K\bigg]\, ,
\end{equation}
where $\bar{y} y\equiv \bar{x} x \equiv 1 \mod r$. The first term is $1/r$ times the black hole result as expected for a $\mathbb{Z}_r$ quotient. The second term is independent of the weights and chemical potential and is quadratic in the flat connection. The flat-connection term is a discrete phase in $\me^{\ii S}$ and is the probe analogue of the root-of-unity phase in the on-shell action of \cite{Colombo:2025yqy}, but here at order $N$ rather than $N^2$. 

Finally the non-compact defect branes have on-shell action
\begin{align}
     S_{\mathrm{D3,ren}}^{(3+1;\{\cD_0,I\})}&=- N C_{IJK}\Big[\frac{\ii }{2\hat{\omega}_1}\,\overline{\varphi}^J\overline{\varphi}^K+\pi\,  r \, \bar{x}\,  M^J M^K\Big]\, ,\nonumber\\
 S_{\mathrm{D3,ren}}^{(3+1;\{\cD_2,I\})}&= - N C_{IJK}\Big[\frac{\ii}{2\hat{\omega}_2}\,\overline{\varphi}^J\overline{\varphi}^K+\pi \,r\, \bar{y}\,M^JM^K\Big]\, .
\end{align}
The first term is the same as the black hole defect up to $\Delta \rightarrow \overline{\varphi}$ and $\omega_a\rightarrow \hat{\omega}_a$. The second terms are discrete, flat connection phases.

The leading term of the on-shell action \cite{Colombo:2025yqy} is
\begin{equation}
 I_{\rm saddle}=\frac{N^2}{2}\,\frac{\overline{\varphi}^1\overline{\varphi}^2\overline{\varphi}^3}{\hat{\omega}_1\hat{\omega}_2}+\big(\text{phase}\big)\, .
\end{equation}
This is $1/r$ times the black hole action of the covering space, with potentials $r\overline{\varphi}$ and angular velocities $r\hat{\omega}_a$. The $M$-independent part of \eqref{eq:saddle3+1} is its gradient with respect to the covering potential, with the same coefficient as for the black hole and the ring:
\begin{equation}
 S_{\mathrm{D3}}^{(3+1;\{\cD_1,I\})}\Big|_{M\text{-indep.}}=\frac{4\pi}{N}\,\frac{\partial I_{\rm{saddle}}}{\partial(r\overline{\varphi}^I)}\, .
\label{eq:saddle-gradient}
\end{equation}

\paragraph{Comparison to the Bethe-ansatz expansion in \cite{Aharony:2021zkr}.} For equal angular momenta, the black saddles are the gravity duals of the orbifold solutions $\{m,n,r_{\text{BA}}\}$ of the Bethe-ansatz expansion of the SU$(N)$ index with $N=mn$ \cite{Aharony:2021zkr}. To compare with \cite{Aharony:2021zkr} we use the dictionary 
\begin{equation}
     \Delta^I=2\pi\ii\,\Delta^I_{\rm{BA}}\, ,\qquad \omega_1=2\pi\ii\,\sigma\, ,\qquad \omega_2=2\pi\ii\,\tau\, .
\end{equation}
Take the equal angular momentum limit, $\sigma=\tau$ and $x=y$, and identify
\begin{equation}
 r=m\, ,\qquad x=r_{\rm{BA}}\, ,\qquad \hat{\omega}_1=\hat{\omega}_2=\frac{2\pi\ii\,\check{\tau}}{m}\, ,\qquad \overline{\varphi}^I=\frac{2\pi\ii}{m}\,[m\Delta^I_{\rm{BA}}]_{\check{\tau}}\, ,
\label{eq:BA-dictionary}
\end{equation}
where $\check{\tau}=m\tau+r_{\rm{BA}}$ and $[\cdot]_{\check{\tau}}$ is the representative modulo $1$ defined in \cite{Aharony:2021zkr}. Then 
\begin{itemize}
 \item The leading action becomes $I_{\rm saddle}=\frac{\pi\ii N^2}{m}\prod_I[m\Delta^I_{\rm BA}]_{\check\tau}/\check\tau^2$. Since $\log Z=-I$, this is the large-$N$ contribution of the $\{m,n,r_{\rm BA}\}$ solution.
 \item The supersymmetry constraint \eqref{eq:saddlesusy} on $\overline{\varphi}$ becomes $\sum_I[m\Delta^I_{\rm{BA}}]_{\check{\tau}}=2\check{\tau}-1$, which is the condition of \cite{Aharony:2021zkr} on the first branch.
 \item The asymptotic holonomy $\Delta=\overline{\varphi}-2\pi\ii M$ must equal $2\pi\ii\Delta_{\rm{BA}}$ modulo $2\pi\ii$. This fixes the flat connection in terms of the brackets, $M^I\equiv\big([m\Delta^I_{\rm{ BA}}]_{\check{\tau}}-m\Delta^I_{\rm{BA}}\big)/m$ mod $1$. With the first-branch constraint it implies $r\sum_IM^I\equiv2x-1$ mod $r$, which is the regularity condition in \eqref{eq:saddlesusy} at $x=y$. The saddles that match the Bethe-ansatz solutions therefore carry a definite $\mathbb Z_r$ flat connection, consistent with the Killing spinor.
 \item By \eqref{eq:saddle1+3}, $S^{(1+3;\{\gamma_a,I\})}_{\rm D3}=2\pi N[m\Delta^I_{\rm BA}]_{\check\tau}/(m\check\tau)-2\pi Nm^I_a/m$ for $a=1,2$. The second term is invisible in $\me^{\ii S}$ because $N/m=n$ is an integer. Hence
 \begin{equation}
  \me^{\ii S^{(1+3;\{\gamma_a,I\})}_{\rm D3}}=\exp\bigg(\frac{2\pi\ii N\,[m\Delta^I_{\rm BA}]_{\check\tau}}{m\check\tau}\bigg)\, ,
 \end{equation}
 which are exactly the non-perturbative corrections to the $\{m,n,r_{\rm BA}\}$ contribution found in \cite{Aharony:2021zkr}. Their product over $I$ is $\exp(-2\pi\ii N/(m\check\tau))$, by the first-branch condition, which is the remaining type of correction listed there.
 \item For the same reason, the flat-connection phase of the $(3+1)$ horizon brane in \eqref{eq:saddle3+1} is trivial: $\pi N r~\bar{x}\bar{y} \,C_{IJK}M^JM^K\in2\pi\mathbb Z$.
\end{itemize}
For general $(x,y)$ and unequal angular momenta these give predictions and it would be interesting to derive this from the Bethe-ansatz formula.


\section{Probes in the uplift of \texorpdfstring{$4d$}{4d} minimal on \texorpdfstring{SE$_7$}{SE7}}
\label{sec:4d_Minimal}

We now turn to M2- and M5-branes probing supersymmetric solutions of eleven-dimensional supergravity that uplift solutions of four-dimensional minimal gauged supergravity on a Sasaki--Einstein seven-fold.
The logic is the same as in previous sections, and we focus on the differences.

\subsection{Eleven-dimensional supergravity}
\label{subsec:11d_Generalities}

We consider supersymmetric solutions of eleven-dimensional supergravity, which are described by a configuration of metric and three-form field $\cC$ with curvature $\cG=\rd\cC$, and a Majorana spinor $\varepsilon$ satisfying a generalized Killing spinor equation reviewed in appendix \ref{app:11d}.

Supersymmetric solutions can be equivalently described by the algebraic and differential conditions satisfied by the spinor bilinears \cite{Gauntlett:2002fz}. In particular, we will need 
\begin{equation}
\label{eq:11d_Bilinears}
    K \equiv \ii\bar\varepsilon\Gamma^M\varepsilon\,\partial_M \, , \qquad \Omega \equiv \ii\bar\varepsilon\Gamma_{(2)}\varepsilon \, , \qquad \Sigma \equiv \ii\bar\varepsilon\Gamma_{(5)}\varepsilon \, {.}
\end{equation}
$K$ is a Killing vector that preserves $\cG$ and \cite{Gauntlett:2002fz}
\begin{equation}
\label{eq:11d_Forms_Relations}
    K \hook \Omega = 0 \, , \qquad K \hook \Sigma = \frac{1}{2}\Omega \wedge \Omega \, , \qquad \rd \Omega = K \hook \cG \, , \qquad \rd \Sigma = K \hook *_{11} \cG - \Omega \wedge \cG \, .
\end{equation}
In particular, $\Phi^{\cG} \equiv \cG + \Omega$ is equivariantly closed under $\rd - K \hook$ \cite{BenettiGenolini:2026cdw}. Unlike in type IIB, where $K$ is always null, here $K$ can be timelike, and this will distinguish M2- from M5-branes.

\medskip

We consider supersymmetric solutions that are fibrations of a Sasaki--Einstein seven-manifold over an asymptotically locally AdS$_4$ space solving the equations of motion of $4d$ minimal gauged supergravity.
Writing SE$_7$ as a $U(1)$ foliation over the K\"ahler--Einstein base $B_6$, with contact form $\eta$ and $\rd\eta = 2J$, the uplift is
\begin{align}
\label{eq:11d_CT_Y4xSE7}
    \rd s^2_{(11)} &= L^2 \left( \frac{1}{4} \rd s^2(M_4) + \eta_A^2 + \rd s^2(B_6) \right) \, , \qquad \eta_A \equiv \eta + \frac{1}{2}A \,,\nn \\
    \cG &= L^3 \left( \frac{3}{8} \vol(M_4) - \frac{1}{2} *_4 F \wedge J \right) \, .
\end{align}
With the SE$_7$ metric normalized so that $\Ric = 6g$, the AdS radius $L/2$ is fixed by the number of M2-branes, 
\begin{align}
\label{eq:11d_Flux}
    N =- \frac{1}{(2\pi\lp)^6}\int_{\mathrm{SE}_7} \widetilde{\cG} = \frac{6 L^6 \Vol(\mathrm{SE}_7)}{(2\pi\lp)^6} \, ,
\end{align}
with
\begin{equation}
    \tilde \cG= *_{11}\cG + \frac{1}{2}\cC \wedge \cG =\dd\tilde\cC\,.
\end{equation}

This ansatz is a solution of the equations of motion of eleven-dimensional supergravity if and only if the metric and gauge field on $M_4$ solve the equations of motion of four-dimensional minimal gauged supergravity, reviewed in appendix \ref{app:Bilinears_4d} (here taking $\g=1$) \cite{Gauntlett:2007ma, Larios:2019lxq}.
In a gauge with $\cL_V A = 0$ we can take the potentials
\begin{align}
\label{eq:11d_Potentials}
    \cC &= L^3 \left( \frac{1}{8}\, c - \frac{1}{4} *_4 F \wedge \eta_A \right) \, , \nn \\
    \widetilde \cC &= L^6 \left[-6 \, \tilde\Xi_6 + \frac{1}{4} A \wedge \eta \wedge J^2 - \frac{1}{16} A \wedge F \wedge \eta \wedge J \right] \, .
\end{align}
Here $c$ is a three-form on $M_4$ and $\widetilde{\Xi}_6$ is a six-form on SE$_7$ such that
\begin{align}
    \rd c &= 3\vol(M_4) + *_4 F \wedge F \, ,  \qquad \cL_V c = 0 \, , \nn \\
    \rd \widetilde{\Xi}_6 &= \vol({{\rm SE}_7}) \, ,  \qquad \qquad\quad\quad\,\,\,\,\cL_\xi \widetilde{\Xi}_6 = 0 \, .
\end{align}
{With these choices, $\cL_K\cC = \cL_K\widetilde{\cC} = 0$.}

\medskip 

We construct the eleven-dimensional Majorana spinor from a Dirac spinor $\epsilon$ on $M_4$ and a Killing spinor $\chi$ on SE$_7$. In parallel, we can decompose the $\Gamma$ matrices as
\begin{equation}
\label{eq:11d_Clifford_Split}
    \Gamma_M = \begin{cases}
        - \ii \gamma_m \gamma_5 \otimes \mb{1}_8 \, , & M = m = 0, \dots, 3 \,, \\
        \gamma_5 \otimes \rho_A \,, & M = A+3 = 4, \dots, 10 \, ,
    \end{cases}
\end{equation}
with $\gamma_m$ generating Cliff$(1,3)$, $\gamma_5 \equiv - \ii\gamma_{0123}$, and $\rho_A$ purely imaginary generators of Cliff$(7,0)$ \cite{Ferrero:2020twa}, the spinor
\begin{equation}
\label{eq:11d_Spinor_Lor}
    \varepsilon = \epsilon \otimes \chi + \epsilon^c \otimes \chi^* \, ,
\end{equation}
obtained with $B_{11}^{-1} = B_4^{-1} \otimes \mb{1}_8$, solves \eqref{eq:11_SUGRA_KSE} if and only if $\epsilon$ solves the Killing spinor equation of four-dimensional minimal gauged supergravity \eqref{eq:4d_App_KSE} and $\chi$ is a Killing spinor on SE$_7$ \eqref{eq:app_KSE_SE}.
Unlike in type IIB, $\varepsilon$ is not a product. 
The four-dimensional bilinears are
\begin{equation}
\label{eq:4d_Bilinears_Main}
    S \equiv \bar\epsilon\epsilon \, , \qquad P \equiv \ii \bar\epsilon\gamma_5\epsilon \, , \qquad V^\flat \equiv \bar\epsilon\gamma_{(1)}\gamma_5\epsilon \, , \qquad Z^\flat \equiv \bar\epsilon\gamma_{(1)}\epsilon \, , \qquad U \equiv \ii \bar\epsilon\gamma_{(2)}\epsilon \, ,
\end{equation}
$V$ is a Killing vector with $\langle V, V \rangle = - (S^2 + P^2)$, and the Killing spinor equation gives, among the relations in appendix \ref{app:Bilinears_4d},
\begin{equation}
\label{eq:4d_Bilinears_Main_Diff}
    \rd S = V \hook *_4 F - Z^\flat \, , \qquad \rd P = - V \hook F \, .
\end{equation}
In terms of these, the eleven-dimensional bilinears are
\begin{align}
\label{eq:11d_Bilinears_Split}
    K &= \frac{4}{L} \left[ V + \frac{1}{2} \left( P - V \hook A \right) \xi \right] \, , \qquad K^\flat = L \left( V^\flat + 2 P \, \eta_A \right) \, , \nn \\
    \Omega &= \frac{L^2}{2} \left( U + 2 Z^\flat \wedge \eta_A - 4 S J \right) \, , \nn \\
    \Sigma &= - \frac{L^5}{8} \left( S \vol(M_4) \wedge \eta_A + 2 *_4 Z^\flat \wedge J \right) + \frac{L^5}{2} \left( *_4 U \wedge \eta_A - V^\flat \wedge J - 2 P \, \eta_A \wedge J \right) \wedge J \nn \\
    & \ \ \ + \frac{L^5}{2} \, \mathrm{Im} \left[ \left( W_2 - 2 \ii \, W_1 \wedge \eta_A \right) \wedge \Upsilon \right] \, .
\end{align}
Unlike $K$ and $\Omega$, the five-form $\Sigma$ also receives contributions from the cross terms between $\epsilon \otimes \chi$ and its conjugate in \eqref{eq:11d_Spinor_Lor}. These involve the charged bilinears
\begin{equation}
\label{eq:11d_Charged_Bilinears}
    W_1 \equiv \epsilon^T C_4 \gamma_{(1)} \epsilon \, , \qquad W_2 \equiv \epsilon^T C_4 \gamma_{(2)} \epsilon \, , \qquad \Upsilon \equiv \chi^T C_7 \rho_{(3)} \chi \, ,
\end{equation}
whose contribution vanishes on all the cycles considered below. 
Here $*_4$ and $\flat$ on the right-hand side refer to $\rd s^2(M_4)$, and $V$ is lifted using the local product structure of \eqref{eq:11d_CT_Y4xSE7}. It follows that
\begin{equation}
    \langle K, K \rangle = - 4 S^2 \, ,
\end{equation}
so $K$ is timelike where $S \neq 0$ and null where $S = 0$.\footnote{Note that this is quite different from the Euclidean settings: in Lorentzian, $S=\bar\epsilon\epsilon$ can be zero, $K$ can be null, and $V$ is nowhere vanishing, while in Euclidean $S$ is a positive definite norm of the Killing spinor so it is non-vanishing, such that $K$ is everywhere non-vanishing too, while the four-dimensional Killing vector $V$ admits fixed points where $P=\pm S$ \cite{BenettiGenolini:2019jdz,BenettiGenolini:2023kxp}. \label{footnote:LvsE}} 
In a gauge with $\cL_V A = 0$, $P - V \hook A$ is constant, by \eqref{eq:4d_Bilinears_Main_Diff}, and it plays the role of $\alpha$ in \eqref{eq:Kin5}. 

\subsection{M-brane calibrations and actions}
\label{subsec:M_Calibration}

We now introduce supersymmetric M2- and M5-branes on the backgrounds just described.
The bosonic actions of a probe M2-brane wrapping a three-dimensional hypersurface ${\Sigma_3}$, and of a probe M5-brane wrapping a six-dimensional ${\Sigma_6}$ with vanishing worldvolume three-form, are \cite{Bergshoeff:1987cm, Bandos:1997ui}
\begin{align}
\label{eq:11d_Brane_Actions}
    S_{\rm M2} &= - T_{\rm M2} \int_{\Sigma_3} \Big( \vol_{\Sigma_3} - \cC \Big) \, , \qquad T_{\rm M2} = \frac{1}{(2\pi)^2 \lp^3} \,, \nn \\
    S_{\rm M5} &= - T_{\rm M5}\int_{\Sigma_6} \Big( \vol_{\Sigma_6} - \widetilde{\cC} \Big)\,, \qquad T_{\rm M5} = \frac{1}{(2\pi)^5 \lp^6} \, .
\end{align}
The $\kappa$-symmetry condition is 
\begin{equation}
\label{eq:11d_kappa_Symmetry}
    \hat\Gamma_{\Sigma_d} \varepsilon = \pm \varepsilon \, ,
\end{equation}
with $\hat\Gamma_{\Sigma_d}$ the Clifford product of the $\Gamma_M$ along an oriented orthonormal frame of $\Sigma_d$, for either $d=3, 6$, and one sign corresponds to the brane with the action \eqref{eq:11d_Brane_Actions}, the other to the anti-brane.\footnote{{We will also consider Riemannian $(0+3)$-branes, where the $\kappa$-symmetry reads $\hat\Gamma_{\Sigma_3}\varepsilon = \pm\ii\,\varepsilon$.}}

Taking bilinears works as for D3-branes, though in a simpler way: since $\ii\bar\varepsilon\Gamma_{(4)}\varepsilon = \ii\bar\varepsilon\Gamma_{(7)}\varepsilon = 0$, the bilinear of $\Gamma_M{\vartheta}^M\,\hat\Gamma_{\Sigma_d}$ contains no analogue of the second condition in \eqref{eq:IIB_calib}, and \eqref{eq:11d_kappa_Symmetry} implies that for all one-forms $\vartheta$
\begin{equation}
\label{eq:11d_Calib}
    (\vartheta \wedge \Omega)|_{\Sigma_3} = - \vartheta(K) \, \vol_{\Sigma_3} \quad \text{(M2)} \, , \qquad (\vartheta \wedge \Sigma)|_{\Sigma_6} = - \vartheta(K) \, \vol_{\Sigma_6} \quad \text{(M5)} \, .
\end{equation}
These are the generalized calibrations of \cite{Gutowski:1999tu, Hackett-Jones:2003hho}, in the covariant form of \cite{Martucci:2011dn}.\footnote{The sign in \eqref{eq:11d_Calib}, relative to that of the Wess--Zumino term in \eqref{eq:11d_Brane_Actions}, is fixed by requiring that the energy bound of a static brane implied by \eqref{eq:11d_Calib} be topological \cite{Gutowski:1999tu}{, and simply fixes the orientation of the brane worldvolume}.} For convenience, we choose $\vartheta$ such that $\vartheta(K) = 1$.
As for D3-branes, $K$ is tangent to $\Sigma_d$, the orientation is fixed, and the implication is a pointwise polynomial identity in the spinor, so it holds on the complexified saddles.

For M2-branes, writing $\vol_{\Sigma_3} = - \vartheta \wedge \Omega|_{\Sigma_3}$ and $\cC|_{\Sigma_3} = \vartheta \wedge (K \hook \cC)|_{\Sigma_3}$, implies that we can write the action as \cite{Hackett-Jones:2003hho}
\begin{equation}
\label{eq:11d_M2_Action_Lambda}
    S_{\rm M2} = T_{\rm M2} \int_{\Sigma_3} \vartheta \wedge \Lambda_2 \, , \qquad \Lambda_2 \equiv \Omega + K \hook \cC = \Phi^{\cG} - (\rd - K \hook) \cC \, .
\end{equation}
In a gauge with $\cL_K \cC = 0$, $\Lambda_2$ is closed and basic by \eqref{eq:11d_Forms_Relations}, so everything said about $\Lambda_3$ in section \ref{subsec:IIB_D3_Brane_Calibration_Action} applies: the action does not depend on $\vartheta$, it is invariant under deformations through $K$-invariant submanifolds, and it can be computed by localization. 
The second expression for $\Lambda_2$ shows that it represents the same equivariant class as the flux polyform $\Phi^{\cG}$. 
The example of section \ref{subsec:IIB_D3_Brane_Calibration_Action} has an M-theory counterpart: $S^3/\Z_k \subset S^7/\Z_k$, the preimage of $\CP^1 \subset \CP^3$, generates the torsion subgroup $H_3(S^7/\Z_k;\Z) = \Z_k$ and vanishes in real homology.
Yet, the M2-brane instanton wrapping it has non-zero action, because the quotient by the Reeb vector $\CP^1$ is non-trivial in $H_2(\CP^3)$.

For M5-branes on the cycles considered below, in the same way, the action $S_{\rm M5}$ in \eqref{eq:11d_Brane_Actions} can be written as \cite{Hackett-Jones:2003hho}
\begin{equation}
\label{eq:11d_Lambda5}
    S_{\rm M5} = T_{\rm M5} \int_{\Sigma_6} \vartheta \wedge \Lambda_5 \, , \qquad \Lambda_5 \equiv \Sigma + K \hook \widetilde{\cC} + \cC \wedge \Omega + \frac{1}{2} \cC \wedge (K \hook \cC) \, .
\end{equation}
The last two terms restrict to zero on the cycles we consider below, but they make $\Lambda_5$ closed in a gauge with $\cL_K \cC = \cL_K \widetilde{\cC} = 0$. Unlike $\Lambda_2$, $\Lambda_5$ is not basic, since $K \hook \Sigma \neq 0$. This is made manifest by writing it, using \eqref{eq:11d_M2_Action_Lambda}, as
\begin{align}
    \label{eq:11d_Lambda5_Class}
        \Lambda_5 &= \Phi^{\widetilde{\cG}} - (\rd - K \hook)\widetilde{\cC} \, , \qquad (\rd - K \hook)\Phi^{\widetilde{\cG}} = - \frac{1}{2}\Lambda_2 \wedge \Lambda_2 \, , \nn \\
        \Phi^{\widetilde{\cG}} &\equiv \widetilde{\cG} + \Sigma + \cC \wedge \Omega + \frac{1}{2} \cC \wedge (K \hook \cC) \, .
\end{align}
Thus $(\rd - K \hook)\Lambda_5 = - \frac{1}{2}\Lambda_2 \wedge \Lambda_2$, the M5-brane calibration form is a transgression form for $\frac{1}{2}\Lambda_2 \wedge \Lambda_2$, and the properties of $\Lambda_3$ and $\Lambda_2$ hold for $\Lambda_5$ only on cycles on which $\Lambda_2 \wedge \Lambda_2$ restricts to zero. This is indeed the case for the supersymmetric cycles below. When $\cC|_\Sigma = 0$ it is automatic: contracting \eqref{eq:11d_Calib} with $K$, which is tangent to $\Sigma$, gives $(\Omega \wedge \Omega)|_\Sigma = 0$.\footnote{In the gauge $K \hook \cC = - \Omega$, in which $\Lambda_2 = 0$, $\Phi^{\widetilde{\cG}}$ reduces to the equivariantly closed polyform $\widetilde{\cG} + \Sigma - \frac{1}{2}(K \hook \cC) \wedge \cC$. This gauge exists globally only if the basic class of $\Lambda_2$ vanishes, up to large gauge transformations of $\cC$, which is what fails when M2-brane instantons have non-zero action.}

\medskip

The supersymmetric product cycles of interest follow from \eqref{eq:11d_kappa_Symmetry} and \eqref{eq:11d_Clifford_Split}, using Fierz identities as in type IIB. Their tangent planes are
\begin{align}
\label{eq:11d_TangentPlanes}
    &\text{M2:} &\quad &\mathrm{span}\{V, Z\} \oplus \mathrm{span}\{\xi\} \, , &\qquad &\{p\} \oplus \mathrm{span}\{\xi, u, Ju\} \, , \\ \nn
    &\text{M5:} &\quad &\mathrm{span}\{V\} \oplus \mathrm{span}\{\xi, u_1, Ju_1, u_2, Ju_2\} \, , &\qquad &\mathrm{span}\{V, w_1, w_2\} \oplus \mathrm{span}\{\xi, u, Ju\} \, ,
\end{align}
where $u, u_i \perp \xi$, $w_i \perp V, Z$, and $J$ acts as the complex structure of $B_6$. 

The M2-brane planes of type $(2+1)$ are supersymmetric for any $\epsilon$ so that they can sit anywhere in $M_4$ {provided $S^2 + P^2 \neq 0$}, but need to wrap a closed Reeb orbit in the internal space. On the other hand, those of type $(0+3)$  have a Riemannian worldvolume, so they are relevant on Euclidean or complexified saddles, where they are supersymmetric if $\epsilon$ is chiral \cite{Gautason:2025per}, which happens exactly at the nuts $p$ of $V$ \cite{BenettiGenolini:2019jdz}, where $K \propto \xi$.  {The further $(3+0)$} M2-brane planes $\mathrm{span}\{V, w_1, w_2\}$ are supersymmetric only where $P = 0$, and we do not consider them further; other product planes, such as $\mathrm{span}\{V\} \oplus \mathrm{span}\{\xi, u\}$ $(1+2)$ for M2-branes, are not supersymmetric following similar arguments as for the D3-branes. 
{Similarly, }both M5-brane planes are supersymmetric exactly where $S = 0$, that is where $K$ is null.
A cycle $(0+6)$ requires worldvolume flux to preserve supersymmetry, as in the case of $(S^3\times S^3)/\Z_k\subset S^7/\Z_k$ discussed in \cite{Lin:2026uzp}. We leave the discussion of the $(2+4)$ cycle open for further work.

Note that, unlike in type IIB, the factor in $M_4$ can be even-dimensional, or a point. Localization on such factors is reviewed in appendix \ref{sec:4d}.\footnote{Together with footnote \ref{footnote:LvsE}, this means that the two types of branes live in different regimes. For instance, the $(0+3)$ M2-branes need a chiral spinor, $P = \pm S$, which happens only at the nuts of $V$, which exist on Euclidean or complexified saddles, but not in Lorentzian signature, where $V$ is nowhere vanishing. Conversely, the M5-branes need $S = 0$, which can happen on a hypersurface in Lorentzian signature and on complexified saddles, but not on real Euclidean saddles, where $S$ is the norm of the Killing spinor.}

\medskip

To evaluate the actions, we use \eqref{eq:11d_Bilinears_Split}, \eqref{eq:11d_Potentials} and \eqref{eq:4d_Bilinears_Main_Diff} to write
\begin{equation}
\label{eq:11d_Lambda2_Split}
    \Lambda_2 = \frac{L^2}{2} \left( U + S F - P *_4 F + V \hook c \right) - L^2 \rd\left( S \eta_A \right) .
\end{equation}
Note that the first bracket is entirely in $M_4$. Moreover, it is the two-form component of $\Phi_{\rm os} - (\rd - V \hook) c$, with $\Phi_{\rm os}$ the equivariantly closed polyform \eqref{eq:4d_App_Equivariant_Forms} that localizes the four-dimensional on-shell action.
Regarding $\vartheta$, wherever $V\neq 0$, we can take $\vartheta = \frac{L}{4}\vartheta_Y$, with {$\vartheta_Y$} a one-form pulled back from $M_4$ satisfying $\vartheta_Y(V) = 1$.
This choice is regular also at $S=0$.
Near a fixed point of $V$ on the saddle, where $P\neq 0$, we can instead use $\vartheta = \frac{L}{2P} \eta_A$. On overlaps, the two choices give the same pulled-back integrand on the calibrated worldvolumes considered below.
Overall, we find the following
\begin{itemize}
    \item M2-branes on $\Sigma_2 \times \gamma$, with $\Sigma_2 \subset M_4$ tangent to $V$ and $Z$ and $\gamma$ a closed Reeb orbit. 
    With $\vartheta = \frac{L}{4}\vartheta_Y$, only the exact term in \eqref{eq:11d_Lambda2_Split} contributes {on this splitting. The contribution reads $-\frac{L^3}{4}\vartheta_Y\wedge\dd S\wedge\eta$}, and on the plane spanned by $V$ and $Z$, $- \vartheta_Y \wedge \rd S = \vol_{\Sigma_2} - *_4 F$, so
    \begin{equation}
    \label{eq:11d_M2_21_Action}
    \begin{split}
        S_{\rm M2}(\Sigma_2 \times \gamma) &= \frac{T_{\rm M2}L^3}{4} \int_\gamma \eta \int_{\Sigma_2} \left( \vol_{\Sigma_2} - 
        *_4 F \right) \\
        &= - \frac{\pi T_{\rm M2}L^3}{2} \int_\gamma \eta \, \sum_p \frac{S\rvert_p}{b_p} + \text{boundary terms} \, .
    \end{split}
    \end{equation}
    This is a string in $M_4$ coupled to the dual graviphoton. The second equality is the BVAB theorem applied to the equivariantly closed polyform $\cY = (\vol_{\Sigma_2} - *_4 F) - S$, with $p$ the nuts of $V$ on $\Sigma_2$ and $b_p$ the weight of $V$ on $T_p\Sigma_2${, see appendix \ref{sec:4d}}  
    
    \item M2-branes on $p \times \Sigma_3$, with $p$ a nut of $V$ and $\Sigma_3 \subset$ SE$_7$ a Sasakian three-cycle. At $p$, $\langle V, V \rangle = 0$, so $S = \pm \ii P$ on the complexified saddle, and we take $\vartheta = \frac{L}{2P} \eta_A$. Again, only the exact term in \eqref{eq:11d_Lambda2_Split} contributes, through $-\frac{L^3}{2}\frac{S}{P}\eta_A\wedge\rd\eta_A|_{\Sigma_3} = \mp \ii L^3 \eta\wedge J|_{\Sigma_3}$, and their action is 
    \begin{equation}
    \label{eq:11d_M2_Nut_Action}
        S_{\rm M2}(p \times \Sigma_3) = \ii T_{\rm M2}L^3 \Vol(\Sigma_3) \, , \qquad \Vol(\Sigma_3) = \int_{\Sigma_3} \eta \wedge J \, ,
    \end{equation}
    independently of the background and of the chirality at $p$, once the chirality has been included in the orientation of $\Sigma_3$. 
    \item M5-branes on $\gamma \times \Sigma_5$, with $\gamma \subset M_4$ a closed orbit of $V$ on which $S = 0$ and $\Sigma_5 \subset$ SE$_7$ a torus-invariant five-cycle. On $\Sigma_6$, {both} $\cC$ and $\Omega$ vanish, so a vanishing worldvolume three-form is consistent, and only $\Sigma$ and $\widetilde{\cC}$ contribute: 
     \begin{align}
    \label{eq:11d_M5_Action}
        S_{\rm M5}(\gamma \times \Sigma_5) &= \frac{T_{\rm M5}L^6}{4} \left( P - V \hook A \right) \int_\gamma \vartheta_Y \int_{\Sigma_5} \eta \wedge J^2 \nn \\
        &= R_{\Sigma_5} \left( P - V \hook A \right) \int_\gamma \vartheta_Y \, , \qquad \qquad R_{\Sigma_5} = \frac{\pi N}{6} \frac{\Vol(\Sigma_5)}{\Vol(\mathrm{SE}_7)} \, ,
    \end{align}
    with $\int_\gamma \vartheta_Y$ the period of $\gamma$ as an orbit of $V$ and $\Vol(\Sigma_5) = \frac{1}{2}\int_{\Sigma_5} \eta \wedge J^2$.
    $R_{\Sigma_5}$ is the R-charge of the M5-brane wrapped on $\Sigma_5$ as in \eqref{eq:RchargesSE7} \cite{Gabella:2012rc}, and the brane behaves as a charged particle of the four-dimensional theory, as shown for $S^7$ in \cite{Hackett-Jones:2002ytl}. This is the M-theory version of the first case of \eqref{eq:D3final_cases}.
    \item M5-branes on $\Sigma_3 \times \Sigma_3'$, with $\Sigma_3 \subset M_4$ tangent to $V$ and to two vectors orthogonal to $V$ and $Z$, and $\Sigma_3'$ a Sasakian three-cycle of SE$_7$. Supersymmetry requires $\Sigma_3 \subset \{S = 0\}$, and the Bianchi identity of the worldvolume three-form allows it to vanish only if $*_4 F|_{\Sigma_3} = 0$. Then $\Lambda_2|_\Sigma$ only has legs on $\Sigma_3$, so the action does not depend on $\vartheta$, and
    \begin{equation}
    \label{eq:11d_M5_33_Action}
        S_{\rm M5}(\Sigma_3 \times \Sigma_3') = - \frac{T_{\rm M5}L^6}{8} \Vol(\Sigma_3') \left( \Vol(\Sigma_3) - \frac{1}{2}\int_{\Sigma_3} A \wedge F \right) ,
    \end{equation}
    with $\Vol(\Sigma_3)$ the volume measured with the four-dimensional metric on $M_4$, and the relative sign fixed by the calibration.
\end{itemize}

In the remainder of this section we look at examples of these families of supersymmetric M-branes on gauged supergravity backgrounds. Note that the tension factors can be re-expressed using the flux quantization 
\begin{equation}\label{eq:Lquant}
    T_{\mathrm{M2}}L^3
      =2\pi\sqrt{\frac{N}{6\, \Vol(SE_7)}} \, ,
    \qquad
    T_{\mathrm{M5}}L^6
      =\frac{\pi}{3}\frac{N}{\Vol(SE_7)} \, .
\end{equation}

\subsection{M-branes on saddles}

We now evaluate these actions on explicit saddles, organizing the examples by the cycle that the brane wraps. 
Each family is computed using the integrals found in the previous section, that is \eqref{eq:11d_M2_21_Action}, \eqref{eq:11d_M2_Nut_Action}, \eqref{eq:11d_M5_Action} or \eqref{eq:11d_M5_33_Action}, and, as typical of equivariant localization, the detail on the structure of the saddle only enters through the action of $V$, the values of the bilinears at its fixed points, and the gauge field.
The results are collected in table \ref{tab:M_Families}. 

\begin{table}[t]
\centering
\small
\renewcommand{\arraystretch}{1.5}
\setlength{\tabcolsep}{4pt}
\begin{tabular}{lllll}
\toprule
Cycle & Saddle & Thermal circle & On-shell action & Interpretation \\
\midrule
$(2+1)$: disc $\times\,\gamma$ & EAdS$_4$ & -- & \eqref{eq:M2_WL_Generic} & Wilson loop \\
$(2+1)$: $D_{\rm S,N} \times \gamma$ & black hole & yes & \eqref{eq:M2_Polyakov} & Polyakov loop \\
$(2+1)$: $H \times \gamma$ & black hole & no & \eqref{eq:M2_Horizon} & Instanton \\
$(2+1)$: $\mathrm{EAdS}_2 \times \gamma$ & $\mathrm{EAdS}_2 \times \Sigma_g$ & yes & {\eqref{eq:Wnonrot}} & Wilson loop \\
$(2+1)$: $\Sigma_g \times \gamma$ & $\mathrm{EAdS}_2 \times \Sigma_g$ & no & \eqref{eq:M2_Bolt} & Instanton \\
$(0+3)$: $p \times \Sigma_3$ & saddles with nuts & no & {\eqref{eq:M2_Nut_Toric}} & Instanton \\
$(1+5)$: $L_0 \times \Sigma_5$ & thermal AdS$_4$ & yes & {\eqref{eq:M5_Giant}} & Giant graviton \\
$(1+5)$: $\gamma_H \times \Sigma_5$ & black hole & no & {\eqref{eq:M5_Horizon}} & Instanton \\
$(3+3)$: $E \times \Sigma_3'$ & both (subtracted) & yes & \eqref{eq:11d_M5_33_Reg} & Interface \\
\bottomrule
\end{tabular}
\caption{Supersymmetric M2- and M5-branes on the saddles of this section, by the cycle they wrap. Each brane contributes $\me^{\ii S} = \me^{-I}$ relative to its saddle. $\gamma$ is a closed Reeb orbit of length $\ell_\gamma$, $p$ is a nut, $\gamma_H$ the equatorial circle of the horizon, $L_0$ the thermal circle at the centre of thermal AdS$_4$, and $E$ the equatorial hypersurface.}
\label{tab:M_Families}
\end{table}

As in previous cases, the backgrounds are complex saddles of the gravitational path integral, on which we evaluate the actions without further analytic continuation.
Each brane contributes $\me^{\ii S}$ relative to its saddle, and whether it wraps the thermal circle only affects the interpretation of this weight: a brane that does not is an instanton, while a brane that does is the continuation of a Lorentzian brane that extends in time. 
We consider three classes of saddles:
\begin{itemize}
    \item Euclidean AdS$_4$ and its squashed versions, with conformal boundary $S^3$, which compute the $S^3$ partition function
    \item the supersymmetric Kerr--Newman-AdS$_4$ black hole and thermal AdS$_4$, with conformal boundary $S^1 \times S^2$, which contribute to the superconformal index \cite{Cassani:2019mms, Bobev:2019zmz, BenettiGenolini:2023rkq}, together with the generalizations of the former with a spindle horizon \cite{Ferrero:2020twa} and with other toric fillings \cite{BenettiGenolini:2024hyd}.
    \item the near-horizon region $\mathrm{EAdS}_2 \times \Sigma_g$ of the static magnetically charged black hole, with conformal boundary $S^1 \times \Sigma_g$ \cite{BenettiGenolini:2023ucp, Boido:2023ojv}.
\end{itemize}

For the index saddles, in terms of the $2\pi$-periodic generators $\partial_{\phi_0}$ of the thermal circle and $\partial_{\phi_1}$ of the rotation,
\begin{equation}
\label{eq:BHV_4d}
    V = \frac{1}{\beta}\left( 2\pi\ii\,\partial_{\phi_0} - \omega\,\partial_{\phi_1} \right) , \qquad \Delta \equiv \beta \left( P - V \hook A \right) , \qquad \omega - 2\Delta = \pm 2\pi\ii \, ,
\end{equation}
on the two branches. Here $\beta$ is the inverse temperature, $\omega$ and $\Delta$
are the chemical potentials conjugate to the angular momentum and to the R-charge, and the constant $P - V \hook A$ is evaluated in the gauge in which $A$ is regular at the horizon (in the notation of \cite{Suh:2026ikt}, $(\omega, \Delta) = 2\pi\ii(\tau_g, \varphi_g)$). 
The constraint guarantees that the supercharge, with $J = - \frac{1}{2}$ and $R = 1$, has weight $-1$ under $\me^{\omega J + \Delta R}$, so that the Killing spinor is antiperiodic around the thermal circle. In the black hole this latter circle shrinks on the horizon two-sphere $H$, and $V$ has two nuts, at the poles $\mathrm{S}$ and $\mathrm{N}$ of $H$, where the rotation also degenerates. The $T^2$-invariant surfaces through them are $H$ and the two halves $D_{\rm S}$ and $D_{\rm N}$ of the axis of rotation, which are discs that reach the conformal boundary on the thermal circle over the poles. In thermal AdS$_4$ the thermal circle never shrinks, and $V$ has no fixed points.

For the M2-branes it is convenient to use Euclidean conventions, as in \cite{BenettiGenolini:2019jdz, Gautason:2025per}. Each brane then contributes $\me^{-I}$, with $I = - \ii S$, and we write $V = \sum_i b_i\,\partial_{\phi_i}$, with $\partial_{\phi_i}$ generating $2\pi$-periodic rotations. At a nut $p$ the Killing spinor is chiral, with chirality $\kappa_p = \pm 1$, and $P = \kappa_p S$ there (footnote \ref{footnote:LvsE}). For the black hole we write $V = b\,\partial_{\phi_0} + \epsilon_0\,\partial_{\phi_1}$; comparing with \eqref{eq:BHV_4d}, $\epsilon_0/b = - \omega/(2\pi\ii) = - \tau_g$.

\subsubsection{M2-branes on \texorpdfstring{$(2+1)$}{(2+1)} cycles}
\label{subsubsec:M2_21_Examples}

An M2-brane on $\Sigma_2 \times \gamma$ wraps a $V$-invariant surface $\Sigma_2 \subset M_4$ and a closed Reeb orbit $\gamma$. The internal factor $\gamma$ must be a closed orbit of the Reeb vector, of length $\ell_\gamma \equiv |\int_\gamma \eta|$. For a quasi-regular Reeb vector, as is the case of $S^7/\Z_k$, all orbits are closed; for a generic irregular one, the brane can only sit on the closed ones. 
If $\Sigma_2$ is non-compact, it reaches the conformal boundary on a closed orbit of $V$. So, the brane represents the holographic dual of a supersymmetric Wilson loop supported on this last orbit.
For ABJM theory, the fundamental Wilson loop corresponds to $\gamma$ the M-theory circle \cite{Farquet:2013cwa, Boido:2023ojv}, which is a Reeb orbit only over the two copies of $\CP^1 \subset \CP^3$ fixed by the Reeb vector, where $\ell_\gamma = 2\pi/k$ (see appendix \ref{sec:SE7}). 
If $\Sigma_2$ is compact, the brane is an instanton.

In Euclidean conventions, \eqref{eq:11d_M2_21_Action} becomes  
\begin{align}
\label{eq:M2_21_Eucl}
    - I_{\rm M2}(\Sigma_2 \times \gamma) &= 
    \frac{3\,\ell_\gamma}{4\pi }\frac{F_{S^3}}{ N} \sum_p \left( 1 - \kappa_p\,\frac{b_2^{(p)}}{b_1^{(p)}} \right) \, , \quad \quad F_{S^3} = \sqrt{\frac{2\pi^6}{27\, \Vol(\mathrm{SE}_7)}}\, N^{3/2} \, , 
\end{align}
up to boundary terms. Here $p$ label the fixed points of $V$ on $\Sigma_2$, where we write $V = b_1^{(p)}\partial_{\phi_1} + b_2^{(p)}\partial_{\phi_2}$, with $\partial_{\phi_1}$ rotating $T_p\Sigma_2$ and $\partial_{\phi_2}$ its normal plane, and we used that $S|_p = \frac{1}{2}\big(b_1^{(p)} - \kappa_p\, b_2^{(p)}\big)$, as in \cite{BenettiGenolini:2019jdz}, with $\kappa_p=\pm1$ the chirality.
For non-compact $\Sigma_2$, the action is divergent, and we regularize it using a local counterterm given by the length of the boundary curve at the cutoff, as in \cite{Farquet:2013cwa, Farquet:2014bda}.
Here $F_{S^3}$ is the large $N$ free energy of the dual SCFT on the round $S^3$ \cite{Herzog:2010hf}, and we used $\frac{\pi}{4}T_{\rm M2}L^3 = \frac{3F_{S^3}}{4\pi N}$. 
For the circular Wilson loop in round EAdS$_4$, \eqref{eq:M2_21_Eucl} gives 
\begin{equation}
    \log\langle W_{\rm round}\rangle = \frac{3\ell_\gamma}{2\pi }\frac{F_{S^3}}{ N} \, , 
\end{equation}
which for ABJM theory, with $\ell_\gamma = 2\pi/k$ and $F_{S^3} = \frac{\pi\sqrt{2k}}{3}N^{3/2}$, is $\pi\sqrt{2N/k}$.

\paragraph{Wilson loops in (squashed) EAdS$_4$.}

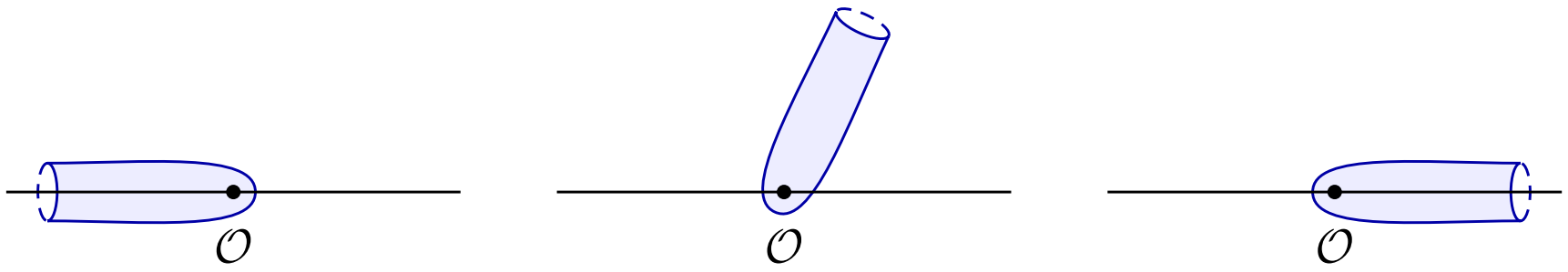
\begin{figure}[t]
\centering
\begin{tikzpicture}[
  x=1cm, y=1cm,
  rod/.style={draw=black, line width=0.55pt},
  probe/.style={draw=blue!65!black, line width=0.55pt},
  every node/.style={font=\small}
]

\newcommand{\HopfDisk}[2]{%
  \begin{scope}[shift={(#1,0)}]
    \begin{scope}[rotate=#2]
      \draw[probe, fill=blue!7]
        (-0.21,1.35)
        .. controls (-0.21,0.65) and (-0.30,-0.16) .. (0,-0.16)
        .. controls ( 0.30,-0.16) and ( 0.21,0.65) .. (0.21,1.35)
        arc[start angle=0, end angle=-180,
            x radius=0.21, y radius=0.07]
        -- cycle;
      \draw[probe, densely dashed]
        (0.21,1.35)
        arc[start angle=0, end angle=180,
            x radius=0.21, y radius=0.07];
    \end{scope}
    \draw[rod] (-1.65,0) -- (1.65,0);
    \fill[black] (0,0) circle[radius=1.5pt];
    \node[below=4pt] at (0,0) {$\mathcal{O}$};
  \end{scope}%
}

\HopfDisk{0}{90}
\HopfDisk{4}{-25}
\HopfDisk{8}{-90}

\end{tikzpicture}
\caption{Three representative M2 embeddings in round Euclidean
$\mathrm{AdS}_4$. The external disc $\Sigma_2$ ends on a Hopf fibre
of the boundary $S^3$ (the $S^1$ wrapped by the dual Wilson loop) and caps at the unique nut: the origin $\mathcal{O}$ of (squashed) EAdS$_4$.
On the left (right) figure the $S^1$ is situated at the south (north) pole of the $S^3$. The figure in the middle shows a generic wrapping for which the cone may be singular. The internal circle
wrapped by the M2 is suppressed. }
\label{fig:eads4-hopf-disks}
\end{figure}

Here $M_4$ is homeomorphic to $\R^4 = \R^2_1 \oplus \R^2_2$ and $V = b_1\partial_{\phi_1} + b_2\partial_{\phi_2}$, with $\partial_{\phi_i}$ rotating each factor $\R^2_i$. 
There is a single nut at the origin, where $V$ has weights $(b_1, b_2)$. Round EAdS$_4$ has $b_1=b_2=1$ and $\kappa = -1$. More generally, regular squashed solutions have either $b_1/b_2 > 0$ and $\kappa = -1$ or $b_1/b_2 = -1$ and $\kappa=1$.
A Wilson loop on a closed orbit of $V$ on the boundary $S^3$ is dual to an M2-brane on a disc $\Sigma_2$ that caps at the origin (figure \ref{fig:eads4-hopf-disks}). For the loops at the poles of $S^3$, where only $\partial_{\phi_i}$ survives, $\Sigma_2 = \R^2_i$, and \eqref{eq:M2_21_Eucl} gives
\begin{equation}
\label{eq:M2_WL_Squashed}
    \log\langle W_i \rangle = \frac{3\ell_\gamma}{4\pi }\frac{F_{S^3}}{ N}  \left( 1 - \kappa\,\frac{b_j}{b_i} \right) , \qquad (i, j) = (1, 2), \, (2, 1) 
\end{equation}
For the round sphere this is $\log\langle W_{\rm round}\rangle$, which for ABJM theory is the circular Wilson loop \cite{Farquet:2013cwa}. 
For a loop on a generic closed orbit, of period $2\pi\ell_V$, we reproduce \cite{Farquet:2014bda} 
\begin{equation}
\label{eq:M2_WL_Generic}
    \log\langle W \rangle = \frac{|b_1| + |b_2|}{2}\,\ell_V \log\langle W_{\rm round} \rangle \, ,
\end{equation}
which reduces to the above for $\ell_V = 1/|b_i|$ at the poles .

\paragraph{Black hole: Polyakov loops and horizon instantons.}

\begin{figure}[t]
\centering
\begin{tikzpicture}[
  x=1cm, y=1cm,
  rod/.style={draw=black, line width=0.55pt},
  probe/.style={draw=blue!65!black, line width=0.55pt},
  every node/.style={font=\small}
]

\newcommand{\PolarDisk}[2]{%
  \begin{scope}[shift={(#1,0)}, rotate=#2]
    \draw[probe, fill=blue!7]
      (-0.21,0.98)
      .. controls (-0.21,0.48) and (-0.30,-0.16) .. (0,-0.16)
      .. controls ( 0.30,-0.16) and ( 0.21,0.48) .. (0.21,0.98)
      arc[start angle=0, end angle=-180,
          x radius=0.21, y radius=0.07]
      -- cycle;
    \draw[probe, densely dashed]
      (0.21,0.98)
      arc[start angle=0, end angle=180,
          x radius=0.21, y radius=0.07];
  \end{scope}%
}

\newcommand{\BlackHoleRod}{%
  \draw[rod] (-1.65,0) -- (1.65,0);
  \fill[black] (-0.55,0) circle[radius=1.5pt];
  \fill[black] ( 0.55,0) circle[radius=1.5pt];
  \node[below=7pt] at (-0.55,0) {$S$};
  \node[below=7pt] at ( 0.55,0) {$N$};
}

\begin{scope}
  \PolarDisk{-0.55}{90}
  \BlackHoleRod
\end{scope}

\begin{scope}[shift={(4,0)}]
  \draw[probe, fill=blue!7, rounded corners=5.5pt]
    (-0.74,-0.21) rectangle (0.74,0.21);
  \BlackHoleRod
\end{scope}

\begin{scope}[shift={(8,0)}]
  \PolarDisk{0.55}{-90}
  \BlackHoleRod
\end{scope}

\end{tikzpicture}
\caption{Three M2 wrapping configurations in the rotating Euclidean
$\mathrm{AdS}_4$ black hole geometry. The left and right panels show
noncompact discs ending on the boundary thermal circle at the south
and north poles of the $S^2$, respectively. Each disc caps at the
corresponding horizon nut. The middle panel shows the compact
wrapping of the horizon $S^2$, which contains both nuts.
The internal circle wrapped by the M2 is suppressed.}
\label{fig:eads4-bh-wrappings}
\end{figure}
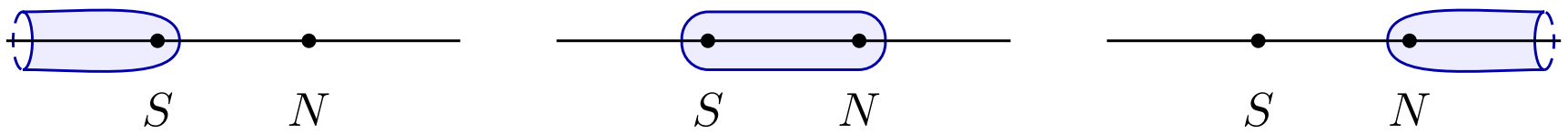

With $V = b\,\partial_{\phi_0} + \epsilon_0\,\partial_{\phi_1}$ and toric vectors $v_0 = (-1, 0)$, $v_1 = (0, -1)$ and $v_2 = (1, 0)$ in the basis $(\partial_{\phi_1}, \partial_{\phi_0})$, the weight of $V$ is $-b$ on both discs $D_{\rm S}$ and $D_{\rm N}$, in the orientations induced by the rods, and $\mp\epsilon_0$ on $H$ at $\mathrm{S}$ and $\mathrm{N}$. For the electrically charged black hole, the absence of magnetic flux through $H$ requires opposite chiralities at the poles, $\kappa_{\rm S} = - \kappa_{\rm N} \equiv \kappa$, and \cite{BenettiGenolini:2024hyd}
\begin{equation}
    S|_{\rm S} = - S|_{\rm N} = - \frac{1}{2}\left( b - \kappa\,\epsilon_0 \right) \, .
\end{equation}
The M2-branes on $D_{\rm S} \times \gamma$ and $D_{\rm N} \times \gamma$ wrap the thermal circle: they are the analytic continuations of the M2-branes dual to Polyakov loops at the two poles of $S^2$, which extend in time, and each receives the contribution of a single nut (figure \ref{fig:eads4-bh-wrappings}), so that
\begin{equation}
\label{eq:M2_Polyakov}
    \log\langle P_{\rm S} \rangle = \log\langle P_{\rm N} \rangle = \frac{3\ell_\gamma}{4\pi }\frac{F_{S^3}}{ N} \left( 1 - \kappa\,\frac{\epsilon_0}{b} \right) = \frac{3\ell_\gamma}{4\pi }\frac{F_{S^3}}{ N} \left( 1 + \kappa\,\tau_g \right) \, .
\end{equation}
In thermal AdS$_4$ there is no such brane. A $V$-invariant surface with a single boundary circle contains a fixed point of $V$, and thermal AdS$_4$ has none: the axis of rotation is a cylinder joining the thermal circles over the two poles. Classically, a single Polyakov loop therefore vanishes in thermal AdS$_4$ but not in the black hole, as for the order parameter of the deconfinement transition \cite{Witten:1998zw}.

The M2-brane on $H \times \gamma$ does not wrap the thermal circle. It is an instanton already in the Lorentzian black hole, the M-theory analogue of the D3-branes on $\cD_\tau \times l_I$, and it receives the contributions of both nuts:
\begin{align}
\label{eq:M2_Horizon}
    - I_{\rm M2}(H \times \gamma) &= 
    \frac{3\ell_\gamma}{2\pi }\frac{F_{S^3}}{ N} \left( 1 - \kappa\,\frac{b}{\epsilon_0} \right) = \frac{3\ell_\gamma}{2\pi }\frac{F_{S^3}}{ N}  \left( 1 + \frac{\kappa}{\tau_g} \right) \, .
\end{align}
It scales as $\sqrt{N}$, so it is exponentially suppressed where its real part is positive. The horizon wrapping is reminiscent of the dual giant gravitons of AdS$_4 \times$ SE$_7$, Lorentzian M2-branes on the spatial $S^2$ with momentum along the Reeb direction \cite{Grisaru:2000zn, Hashimoto:2000zp, Basu:2006id}, as observed for the horizon of the twisted black hole in \cite{Peng:2026udd}.

\paragraph{Spindles and other toric fillings.}

We now consider a spindle horizon $\mathbb{WCP}^1_{[n_{\rm S}, n_{\rm N}]}$ \cite{Ferrero:2020twa}, on the anti-twist branch. The toric vectors in the basis $(\partial_{\phi_1},\partial_{\phi_0})$ are
given by $  v_0=(-n_{\rm S},0)$, $v_1=(0,-1)$, $v_2=(n_{\rm N},0)$. The weights on the non-compact cycles are $-b$ and at the two poles of the horizon $-\epsilon_0/n_{\rm S}$ and $\epsilon_0/n_{\rm N}$. Above a pole $p$, the primitive Reeb orbit has length $\ell_\gamma/n_p$, 
\begin{align}
\label{eq:M2_Spindle}
    \log\langle P_p \rangle &= \frac{3\,\ell_\gamma}{4\pi  n_p}\frac{F_{S^3}}{N} \left( 1 - \frac{\kappa\,\epsilon_0}{n_p\, b} \right) \, ,
\end{align}
while orbifold localization on the horizon gives 
\begin{align}
    - I_{\rm M2}(H \times \gamma) &= \frac{3\,\ell_\gamma}{2\pi }\frac{ F_{S^3}}{N} \left[ \frac{1}{2}\left( \frac{1}{n_{\rm S}} + \frac{1}{n_{\rm N}} \right) - \kappa\,\frac{b}{\epsilon_0} \right] \, ,
\end{align}
where the integral over the generic fibre of the uplift gives $\ell_\gamma$.

The same structure holds for the other toric fillings of \cite{BenettiGenolini:2024hyd}, for instance the total spaces of $\mathcal{O}(-p) \to S^2$ or $\mathcal{O}(-p) \to \Sigma$. Each exterior rod gives a disc that caps at a single nut, dual to a Wilson loop on the corresponding boundary circle, and each compact rod gives a closed $(2+1)$ cycle, with the contributions of its two endpoints. When the chiralities at the two endpoints agree, the difference $S|_{\rm N} - S|_{\rm S}$ is fixed by the magnetic flux through the rod, so the action vanishes at zero flux, whereas for opposite chiralities it need not.

\paragraph{Static magnetic black hole.}
 
On $\mathrm{EAdS}_2 \times \Sigma_g$, with $g > 1$ and $\Sigma_g$ oriented so that $F|_{\Sigma_g} = \vol_{\Sigma_g}$, $V = b\,\partial_\phi$ rotates the EAdS$_2$ disc. Its fixed locus is a bolt, the copy of $\Sigma_g$ at the centre of the disc, on which the spinor is chiral. The M2-brane on the EAdS$_2$ disc at a point of $\Sigma_g$, times $\gamma$, is dual to the supersymmetric Wilson loop along the $S^1$ of the boundary $S^1 \times \Sigma_g$ \cite{Closset:2016arn}. The disc meets the bolt at a single point, where $V$ acts trivially on the normal plane $T\Sigma_g$, so $b_2 = 0$ in \eqref{eq:M2_21_Eucl} 
\begin{equation}\label{eq:Wnonrot}
    \log\langle W \rangle = \frac{1}{2}\log\langle W_{\rm round}\rangle  = \frac{3\,\ell_\gamma F_{S^3}}{4\pi N} \, ,
\end{equation}
which for ABJM theory is $\pi\sqrt{N/(2k)}$, in agreement with \cite{Boido:2023ojv}. The bolt also carries a closed M2-brane, on the total space of the Reeb circle bundle over $\Sigma_g$, which is non-trivial because of the magnetic flux, as discussed in \cite{Peng:2026udd}. Its tangent planes are not of the type $\mathrm{span}\{V, Z\} \oplus \mathrm{span}\{\xi\}$, since $V = 0$ on the bolt; it is supersymmetric because the projector on it acts on the four-dimensional spinor as $\ii\gamma_{\Sigma_g}\gamma_5$, which has the constant eigenvalue $\kappa$ on the twisted spinor. With $\vartheta = \frac{L}{2P}\eta_A$ the integrand reduces to $- \kappa F|_{\Sigma_g}$, and with $\int_{\Sigma_g} F = 2\pi(g - 1)$ and the calibrated orientation of the fibre, 
\begin{equation}
\label{eq:M2_Bolt}
    I_{\rm M2}(\Sigma_g \times \gamma) = \frac{3\,\ell_\gamma }{2\pi}\frac{ F_{S^3}}{ N} (g - 1) \, ,
\end{equation}
in the absence of a flat holonomy of $\cC$. This brane does not wrap the thermal circle, and it is an instanton of the black hole.


\subsubsection{M2-branes on \texorpdfstring{$(0+3)$}{(0+3)} cycles}
\label{subsubsec:M2_03_Examples}

By \eqref{eq:11d_M2_Nut_Action}, an M2-brane at a nut $p$ on a Sasakian three-cycle $\Sigma_3$ contributes $\me^{-I_{\rm M2}}$, with $I_{\rm M2}(p \times \Sigma_3) = T_{\rm M2}L^3\Vol(\Sigma_3)$, independently of the saddle and of the chirality at $p$, which only fixes the orientation of $\Sigma_3$. For a toric SE$_7$, the torus-invariant Sasakian three-cycles are the $\Sigma_{IJ}$ associated with the edges of the toric diagram, whose volumes are given by \eqref{eq:SE7EL3cycle}. With \eqref{eq:Lquant},
\begin{equation}
\label{eq:M2_Nut_Toric}
    I_{\rm M2}(p \times \Sigma_{IJ}) = \pi\sqrt{\frac{2N}{3}}\,\frac{\Vol(\Sigma_{IJ})}{\Vol(\mathrm{SE}_7)^{1/2}} \, .
\end{equation}
For ABJM theory, $\mathrm{SE}_7 = S^7/\Z_k$, with $\Vol(S^7/\Z_k) = \pi^4/(3k)$ and $\Vol(\Sigma_{IJ}) = 2\pi^2/k$ for all edges, so $I_{\rm M2} = 2\pi\sqrt{2N/k}$, the classical action of the worldsheet instanton on $\CP^1 \subset \CP^3$ \cite{Gautason:2025per, BenettiGenolini:2026gjn, Kurlyand:2026yke}. For the $\Z_{N_f}$ quotient dual to the ADHM theory, which acts with fixed points, the edges on which the quotient acts give $2\pi\sqrt{2N/N_f}$ and the others $2\pi\sqrt{2NN_f}$, as found in \cite{Kurlyand:2026gxi} {by an explicit computation}.

These branes sit at a fixed point of $V$, such as the origin of (squashed) EAdS$_4$ and the two poles of the horizon of the rotating black hole, but not on thermal AdS$_4$, where $V$ never vanishes. They have no extent in $M_4$, so they represent instantons: on the black hole they give non-perturbative corrections to its contribution to the index, which are absent in thermal AdS$_4$. Their classical action $T_{\rm M2}L^3\Vol(\Sigma_3)$ is the same at every nut, so classically the saddles differ only in how many nuts they have; beyond that, the one-loop determinants depend on the local data at each nut \cite{Gautason:2025per,Kurlyand:2026yke,BenettiGenolini:2026gjn}. 
For general SE$_7$, the classical actions also follow from equivariant volumes \cite{Hristov:2026avm}.

\subsubsection{M5-branes on \texorpdfstring{$(1+5)$}{(1+5)} cycles}
\label{subsubsec:M5_15_Examples}

An M5-brane on $\gamma \times \Sigma_5$ wraps a closed orbit $\gamma$ of $V$ within the locus $S = 0$ and a torus-invariant five-cycle $\Sigma_5$; for a toric SE$_7$, these are the cycles associated with the facets of the toric diagram. Writing the period of $\gamma$ as $\int_\gamma \vartheta_Y = 2\pi\beta/\omega_\gamma$, with $\gamma$ oriented by the calibration, \eqref{eq:11d_M5_Action} and \eqref{eq:BHV_4d} give
\begin{equation}
\label{eq:M5_Leaf_Ex}
    S_{\rm M5}(\gamma \times \Sigma_5) = 2\pi R_{\Sigma_5}\,\frac{\Delta}{\omega_\gamma} \, ,
\end{equation}
where recall that $R_{\Sigma_5}$ is the R-charge of the brane, as defined in \eqref{eq:RchargesSE7}, $\Delta$ the R-symmetry chemical potential and $\omega_\gamma$ the weight of $V$ on $\gamma$.
On the index saddles, {the bilinear} $S$ vanishes only on the equatorial plane $\{\theta = \frac{\pi}{2}\}$, as in thermal AdS$_4$, where $S = r\cos\theta$. The closed orbits of $V$ there are the thermal circle $L_0$ at the centre of thermal AdS$_4$ and the equatorial circle $\gamma_H$ of the horizon of the black hole. On the axis of the black hole $S \neq 0$, so there are no M5-brane giant gravitons in the black hole. We now explain these different cases.

\paragraph{Thermal AdS$_4$: giant gravitons.} On $L_0$, $V = (2\pi\ii/\beta)\partial_{\phi_0}$, so $\omega_\gamma = 2\pi\ii$ and
\begin{equation}
\label{eq:M5_Giant}
    \me^{\ii S_{\rm M5}(L_0 \times \Sigma_5)} = \me^{R_{\Sigma_5}\Delta} \, .
\end{equation}
Since $\Delta$ is conjugate to the R-charge, this is the Boltzmann weight of the M5-brane giant graviton of R-charge $R_{\Sigma_5}$, the BPS state obtained by quantizing the brane at the centre of global AdS$_4$, and the analogue of \eqref{eq:D3_Giant}. For $S^7$, $R_{\Sigma_5} = \frac{N}{2}$, and this is the maximal giant graviton \cite{McGreevy:2000cw}, the thermal $S^1 \times S^5$ probe of \cite{Beccaria:2023cuo}. 
On $S^7$, these are the giant gravitons in the expansion of the ABJM index, which relates it to the index of the six-dimensional $\mathcal{N}=(2,0)$ theory on their worldvolume \cite{Chen:2026fpe} (see \cite{Chen:2024erz} for toric SE$_7$).

\paragraph{Black hole: instantons.} On $\gamma_H$, $V = -(\omega/\beta)\partial_{\phi_1}$, so $\omega_\gamma = \omega$ and
\begin{equation}
\label{eq:M5_Horizon}
    S_{\rm M5}(\gamma_H \times \Sigma_5) = 2\pi R_{\Sigma_5}\,\frac{\Delta}{\omega} \, .
\end{equation}
This brane does not wrap the thermal circle, and it is an instanton of the black hole, the analogue of the D3-branes on $L_a \times \Sigma_I$. For $S^7$ it is $\pi N\varphi_g/\tau_g$, the action found in \cite{Suh:2026ikt}, where the brane gives an exponentially suppressed contribution when $\mathrm{Im}\,S_{\rm M5} > 0$.
Stability conditions of this kind were proposed to restrict the sum over complex saddles in \cite{Aharony:2021zkr, BenettiGenolini:2023rkq}.

\paragraph{Spindles and other toric fillings.} More generally, suppose $S$ vanishes on a regular orbit $\gamma$ of $V$ in the interior of a rod, on which $V = b' \, \partial_\phi$ with $\phi$ $2\pi$-periodic. Then \eqref{eq:11d_M5_Action} gives $S_{\rm M5} = 2\pi R_{\Sigma_5}(P - V \hook A)/b'$. Since $P - V \hook A$ is constant in a gauge where $\cL_VA=0$, the action does not depend on where along the rod $S$ vanishes, and it can be computed without locating $\gamma$. 
On a compact rod on which $S$ has a constant phase, opposite signs of $S$ at the two endpoints guarantee such a zero. For a spindle horizon, in the gauge in which $A$ is symmetric under the exchange of the poles, $P - V \hook A = \frac{1}{2}(P|_{\rm N} + P|_{\rm S})$.

\paragraph{Comparison with D3-branes.} In both theories, a brane on a closed orbit $\gamma$ of $V$ times a torus-invariant cycle of the internal space has
\begin{equation}
\label{eq:Leaf_Common}
    S = 2\pi R\,\frac{\Delta_R}{\omega_\gamma} \, , \qquad \me^{\ii S}\big|_{\omega_\gamma = 2\pi\ii} = \me^{\Delta_R R} \, ,
\end{equation}
with $R$ the R-charge of the dual operator and $\Delta_R$ its conjugate chemical potential, $\frac{3}{2}\Delta$ in type IIB and $\Delta$ in eleven dimensions. On the leaves of the horizon, where $\omega_\gamma = \omega_a$ or $\omega$, these are instantons; on the thermal circle of thermal AdS, where $\omega_\gamma = 2\pi\ii$, they give the Boltzmann weights of giant gravitons. This is the formula \eqref{eq:Intro_S_R} cited in the Introduction.

\subsubsection{M5-branes on \texorpdfstring{$(3+3)$}{(3+3)} cycles}
\label{subsubsec:M5_33_Examples}

Finally, we consider M5-branes on $\Sigma_3 \times \Sigma_3'$, where $\Sigma_3 \subset M_4$ is a $V$-invariant hypersurface within the locus $S = 0$, with normal along $Z$ and $*_4 F|_{\Sigma_3} = 0$, and $\Sigma_3'$ is a Sasakian three-cycle, for instance one of the $\Sigma_{IJ}$ of section \ref{subsubsec:M2_03_Examples}, so that $\Vol(\Sigma_3')$ is the contact volume that also enters the action of the M2-branes at nuts.
Compared with M2-branes on $(2+1)$ cycles, the conditions required to preserve supersymmetry in this case are more restrictive: as stated above \eqref{eq:11d_M5_33_Action}, we need $S=0$ on $\Sigma_3$, and $*_4F\rvert_{\Sigma_3}=0$ (the normal is along $Z$ automatically).
On the Kerr--Newman-AdS$_4$ black hole, they are satisfied by the equatorial hypersurface $E = \{\theta = \frac{\pi}{2}\}$: $S$ vanishes there, $*_4 F|_E = 0$ because of the $\theta \to \pi - \theta$ symmetry and $Z\propto\rd\theta$. $E$ contains the thermal circle and reaches the conformal boundary on the thermal circle times the equator of $S^2$, which has codimension one, so these M5-branes are the continuations of Lorentzian branes dual to interfaces. In thermal AdS$_4$, $E$ is the equatorial slice through the centre.
For round $S^7$, the local embedding of the thermal reference brane
is the zero-flux $\mathrm{AdS}_3\times S^3$ M5-brane in
$\mathrm{AdS}_4\times S^7$ \cite{Lunin:2007ab,Chen:2007tt}.

The action is a boundary term: in \eqref{eq:11d_M5_33_Action}, $\Vol(\Sigma_3) = \int_{\Sigma_3}\vartheta_Y \wedge *_4 U$ for any $\vartheta_Y$ with $\vartheta_Y(V) = 1$, and on $E$ we take it to be a closed one-form $\lambda$. At $S = 0$ the Killing spinor equation gives $*_4 U = \frac{1}{2}\rd V^\flat + PF$, and with $\rd P = - V \hook F$, 
\begin{equation}
\label{eq:M5_33_Exact}
    \lambda \wedge *_4 U - \frac{1}{2}A \wedge F = - \frac{1}{2}\rd\left( \lambda \wedge \mathcal{B} \right) , \qquad \mathcal{B} \equiv V^\flat + \left( P + \frac{\Delta}{\beta} \right) A \, , \qquad V \hook \mathcal{B} = - \frac{\Delta^2}{\beta^2} \, ,
\end{equation}
the last by $\langle V, V \rangle = - P^2$ at $S = 0$. On the black hole, the thermal circle shrinks at the horizon, and a smooth choice is $\lambda_{\rm BH} = - (\beta/\omega)\rd\phi_1$. In thermal AdS$_4$, the rotation degenerates at the centre, and a smooth choice is $\lambda_{\rm th} = (\beta/2\pi\ii)\rd\phi_0$. We subtract the same brane in thermal AdS$_4$ at a matching cutoff. The pullbacks of $\mathcal{B}$ to the cutoff torus agree up to terms that vanish as the cutoff is removed, and since $(\lambda_{\rm BH} - \lambda_{\rm th})(V) = 0$, only $V \hook \mathcal{B}$ contributes to the difference. With the calibrated orientation,
\begin{equation}
\label{eq:11d_M5_33_Reg}
    S^{\rm reg}_{\rm M5}(E \times \Sigma_3') = \frac{\pi^2}{4}\,T_{\rm M5}L^6 \Vol(\Sigma_3')\,\frac{\Delta^2}{2\pi\ii\,\omega} = \frac{\pi^3 N}{12}\,\frac{\Vol(\Sigma_3')}{\Vol(\mathrm{SE}_7)}\,\frac{\Delta^2}{2\pi\ii\,\omega}\,,
\end{equation}
for $\Sigma_3' = S^3/\Z_k \subset S^7/\Z_k$ it is $\frac{\pi N}{2}\varphi_g^2/\tau_g$. As for the surface defects of type IIB discussed in \cite{BenettiGenolini:2026hmz}, the regularized action comes from the leaf $\gamma_H$ of $E$, where the thermal circle shrinks. 


\begin{acknowledgments}
\noindent We thank Davide Cassani, Jerome Gauntlett, Ohad Mamroud, Paul Luis Roehl, Alejandro Ruipérez, and James Sparks for helpful discussions.
PBG is supported by the SNSF Ambizione grant PZ00P2\_208666. 
AL is supported by the University of Padua and the Fondazione Cariparo under the STARS@UNIPD programme (GRASBH – The gravitational path integral, supersymmetric black holes and higher-derivative corrections) and the Italian MUR FIS3 grant ``Topological calculus for quantum fields, strings and gravity" (TOPHOLOGR) FIS-2024-04390.

\medskip

\noindent This work was started before the rise of AI tools and almost all of the computations were done by hand. 
We acknowledge the use of ChatGPT Astra and Claude Opus for independent cross checks, drawing figures, and editing the manuscript.
All the results were independently derived and verified by the authors.
\end{acknowledgments}

\appendix

\section{Supergravity conventions and bilinears}
\label{app:Spinors}

\subsection{Type IIB supergravity}
\label{app:IIB}

We work in Lorentzian type IIB supergravity, with the conventions of \cite{Gauntlett:2005ww}. 
We only consider solutions with non-zero metric and self-dual RR five-form flux $\cF = \rd \cC$. The relevant equations of motion are
\begin{equation}
\label{eq:IIB_EOMs}
    0 = R_{MN} - \frac{1}{96} \cF_{MP_1P_2P_3P_4}\cF_N^{\ph{N}P_1P_2P_3P_4} \, , \qquad 0 = \rd *_{10}\cF \, , \qquad \cF = *_{10}\cF \, .
\end{equation}
A supersymmetric solution admits a non-vanishing Weyl spinor $\varepsilon$ satisfying
\begin{align}
\label{eq:IIB_KSE}
    0 &= \left[ \nabla_M + \frac{\ii}{192} \cF_{MP_1P_2P_3P_4}\Gamma^{P_1P_2P_3P_4} \right] \varepsilon \, , \nn \\
    0 &= ( \Gamma_{11} + \mb{1}_{32}) \varepsilon \, ,
\end{align}
where $\Gamma_M$ generate Cliff$(1,9)$, $\Gamma_{11} \equiv \Gamma_{0123456789}$. 
They satisfy the following conditions, with unitary $B_{10}$ and $C_{10}$
\begin{align}
\label{eq:10d_Clifford_Intertwiners}
    \Gamma^\dagger_M &= - A_{10} \Gamma_M A_{10}^{-1} \, , &\qquad \Gamma_M^T &= - C_{10} \Gamma_M C_{10}^{-1} \, , &\qquad \Gamma_M^* &=  B_{10} \Gamma_M B_{10}^{-1}  \, , \nn \\
    A_{10} &= \Gamma_0 \, , &\qquad C^T_{10} &= - C_{10} \, , &\qquad B_{10} &= \ii C_{10} \Gamma_0 \, . 
\end{align}
The charge conjugate of the spinor $\lambda$ is $\lambda^c \equiv B_{10}^{-1}\lambda^*$ and from the Weyl spinor $\varepsilon$ we can construct two Majorana--Weyl spinors $\varepsilon_1$, $\varepsilon_2$ satisfying
\begin{equation}
    \Gamma_{11} \varepsilon_i = - \varepsilon_i \, , \qquad \varepsilon_i^c = \varepsilon_i \, , \qquad \varepsilon = \varepsilon_1 + \ii \varepsilon_2 \, .
\end{equation}
The barred spinor used in bilinears is defined as $\overline{\lambda} \equiv \lambda^\dagger \Gamma_0$.

\subsection{\texorpdfstring{$11d$}{11d}  supergravity}
\label{app:11d}

We work in Lorentzian signature with the conventions of \cite{Gauntlett:2002fz, Ferrero:2020twa}. 
The bosonic fields are the metric and the three-form field $\cC$, with curvature $\cG = \rd \cC$, and the equations of motion are
\begin{equation}
\label{eq:11_SUGRA_EOM}
    0 = R_{MN} - \frac{1}{12} \left( \cG_{MP_1P_2P_3} \cG_N^{\ph{N}P_1P_2P_3} - \frac{1}{12} g_{MN} \langle \cG, \cG \rangle \right) \, , \qquad 0 = \rd *_{11} \cG + \frac{1}{2} \cG \wedge \cG \, ,
\end{equation}
so that the seven-form $\widetilde{\cG} \equiv *_{11}\cG + \frac{1}{2}\cC \wedge \cG$ is closed. A supersymmetric solution admits a Majorana spinor $\varepsilon$ satisfying
\begin{equation}
\label{eq:11_SUGRA_KSE}
    \nabla_M \varepsilon + \frac{1}{288} \left( \Gamma_M^{\ph{M}P_1P_2P_3P_4} - 8 \delta_M^{P_1} \Gamma^{P_2P_3P_4} \right) \cG_{P_1P_2P_3P_4} \varepsilon = 0 \, ,
\end{equation}
where $\Gamma_M$ generate Cliff$(1,10)$, with $\Gamma_{0\cdots10} = \mb{1}_{32}$. 
They satisfy the following conditions, with unitary $B_{11}$ and $C_{11}$
\begin{align}
\label{eq:11d_Clifford_Intertwiners}
    \Gamma^\dagger_M &= - A_{11} \Gamma_M A_{11}^{-1} \, , &\qquad \Gamma_M^T &= - C_{11} \Gamma_M C_{11}^{-1} \, , &\qquad \Gamma_M^* &=  B_{11} \Gamma_M B_{11}^{-1}  \, , \nn \\
    A_{11} &= - \ii \Gamma_0 \, , &\qquad C^T_{11} &= - C_{11} \, , &\qquad B_{11} &= \ii C_{11} \Gamma_0 \, . 
\end{align}
The charge conjugate of the spinor $\lambda$ is $\lambda^c \equiv B_{11}^{-1}\lambda^*$, and the barred spinor is defined by $\overline{\lambda} \equiv \lambda^\dagger A_{11} = - \ii \lambda^\dagger \Gamma_0$.
Note that the authors of \cite{Gauntlett:2002fz} select $C_{11, {\rm GP}} = - \ii C_{11}$, and they define the barred spinor as $(\overline{\lambda})_{\rm GP} = \lambda^T C_{11,{\rm GP}}$. Therefore, for a Majorana spinor $\varepsilon$ our bilinears and those in \cite{Gauntlett:2002fz} differ by an imaginary unit
\begin{equation}
    (\overline{\varepsilon}\Gamma_{(r)} \varepsilon)_{\rm GP} = \ii \, \overline{\varepsilon}\Gamma_{(r)} \varepsilon \, , 
\end{equation}
which explains the factor in \eqref{eq:11d_Bilinears}.


\subsection{\texorpdfstring{$5d$}{5d}  minimal gauged supergravity}
\label{app:Bilinears_5d}


\label{subsec:5d_Minimal}

The bosonic sector of five-dimensional minimal gauged supergravity describes the interaction between the metric and a $U(1)$ gauge field $A$ with curvature $F=\rd A$, with Lorentzian action
\begin{equation}
\begin{split}
    S_5 &= \frac{1}{16\pi G_5} \int_{M_5} \left[ ( R + 12 \g^2 - \rlambda^2 F^2 ) \vol - \frac{8\rlambda^3}{3\sqrt{3}} F \wedge F \wedge A \right] \\
\end{split}
\end{equation}
and equations of motion
\begin{align}
    0 &= R_{mn} +4 \g^2 g_{mn} - 2 \rlambda^2\left( F_{mp}F_n^{\ph{n}p} - \frac{1}{6} g_{mn}F^2 \right) \, , \nn \\
    0 &= \rd *_5 F + \frac{2\rlambda}{\sqrt{3}} F \wedge F \,.
\end{align}
This theory has a vacuum AdS$_5$ solution with radius $\g^{-1}$. The parameter $\rlambda$ changes the normalization of the gauge field. 

A supersymmetric solution has a Dirac spinor $\epsilon$ and its charge conjugate $\epsilon^c$ that satisfy
\begin{equation}
    \label{eq:app_5d_KSE}
\begin{split}
    0 &= \left[ \nabla_m + \sqrt{3}\g \ii \rlambda A_m - \frac{1}{2}\g \gamma_m + \frac{\ii}{4\sqrt{3}} \rlambda F_{np} \left( \gamma_m^{\ph{m}np} - 4 \delta_m^n \gamma^p \right) \right] \epsilon \, .
\end{split}
\end{equation}
Here $\gamma_m$ generate Cliff$(1,4)$ with $\gamma_{01234} = \ii \epsilon_{01234} \mb{1}$, and the maps to the conventions of other references are collected in table \ref{tab:app_5d_Conventions}.\footnote{For \cite{Cabo-Bizet:2018ehj} the map assumes $\gamma_{01234}^{\rm there} = \ii\epsilon_{01234}$, which is the choice consistent with their Chern--Simons term, and for \cite{BenettiGenolini:2025icr} the comparison is with the Lorentzian theory of appendix B there.}
There are unitary $B_5$ and $C_5$ such that
\begin{align}
    \gamma_m^\dagger &= -A_5 \gamma_m A_5^{-1} \, , &\qquad \gamma_m^T &= C_5 \gamma_m C_5^{-1} \, , &\qquad \gamma_m^* &= - B_5 \gamma_m B_5^{-1} \, , \\
    A_5 &= \gamma_0 \, , &\qquad C_5^T &= - C_5 \, , &\qquad B_5 &= \ii C_5 \gamma_0 \, .
\end{align}
The charge conjugate of the spinor $\lambda$ is $\lambda^c \equiv B_5^{-1}\lambda^*$, and though it is not possible to impose a Majorana condition, it is possible to consider a doublet of symplectic Majorana spinors satisfying the condition $(\epsilon^a)^c = \varepsilon^{ab}\epsilon^b$, as in \cite{Gauntlett:2003fk}.

\begin{table}[t]
\centering
\small
\renewcommand{\arraystretch}{1.6}
\begin{tabular}{llllll}
\toprule
Reference & $\g$ & $\rlambda$ & $g_{mn}$ & $\gamma_m$ & Spinor \\
\midrule
\cite{Cabo-Bizet:2018ehj} & $g^{\rm there}$ & $-\dfrac{1}{\sqrt{3}\,g^{\rm there}}$ & --- & --- & $\epsilon = \epsilon^{\rm there}$ \\
\cite{Colombo:2025ihp} & $\dfrac{1}{\ell}$ & $\dfrac{\curly{x}}{2}$ & --- & $- \Gamma_m^{\rm there}$ & $\epsilon^c = \epsilon^{\rm there}$ \\
\cite{BenettiGenolini:2025icr} & --- & $1$ & --- & --- & $\epsilon^c = \chi^{\rm there}$ \\
\cite{Gauntlett:2003fk} & $\dfrac{\chi^{\rm there}}{2\sqrt{3}}$ & $1$ & $- g_{mn}^{\rm there}$ & $\ii\gamma_m^{\rm there}$ & $\epsilon = \dfrac{1}{\sqrt{2}}(\epsilon^1 - \ii\epsilon^2)^{\rm there}$ \\
\bottomrule
\end{tabular}
\caption{Maps from the conventions of other references to those of this appendix. A dash means that the quantity is unchanged.}
\label{tab:app_5d_Conventions}
\end{table}

When forming bilinears, we define the barred spinor as the Dirac conjugate $\overline{\epsilon} \equiv \epsilon^\dagger A_5 = \epsilon^\dagger \gamma_0$.
This allows us to define\footnote{The 2-form bilinear was called $X$ in \cite{BenettiGenolini:2026hmz}. We rename it here to avoid confusion with the scalar fields $X^I$ in the STU model.}
\begin{equation}
\label{eq:app_5d_Bilinears}
\begin{split}
    f &\equiv \ii\overline{\epsilon}\epsilon \, , \qquad  V^\flat \equiv \overline{\epsilon} \gamma_{(1)} \epsilon \, , \qquad \cX \equiv - \overline{\epsilon}\gamma_{(2)}\epsilon \, ,
\end{split}
\end{equation}
which are related to the bilinears of \cite{Gauntlett:2003fk} by $(f, V^\flat, \cX) = - (f, V^\flat, X^{(1)})^{\rm there}$, while $V = V^{\rm there}$ as a vector field, since the two metrics differ by a sign. These bilinears satisfy the algebraic conditions
\begin{equation}
    \label{eq:app_5d_BilinearEqs_Algebraic}
    \langle V, V \rangle = - f^2 \, , \qquad V \hook \cX = 0 \, , \qquad V \hook *_5 \cX = f \cX \, .
\end{equation}
Moreover, consistently with the last equality above, $*_5 \cX = -f^{-1} (V^\flat \wedge \cX)$.
Because of the generalized Killing spinor equations \eqref{eq:app_5d_KSE}, these bilinears satisfy differential equations
\begin{align}
    \label{eq:app_5d_BilinearEqs}
    &\rd f = \frac{2\rlambda}{\sqrt{3}} V \hook F \, , \nn \\
    &\rd V^\flat = 2\g \cX - \frac{2\rlambda}{\sqrt{3}} V \hook *_5 F + \frac{4\rlambda}{\sqrt{3}} f F \, , \nn \\
    &\rd \cX = 0 \, , \nn \\
    &\rd *_5 \cX = - 4 \g V \hook \vol - \frac{2\rlambda}{\sqrt{3}} F \wedge \cX \, ,
\end{align}
and $V$ is a Killing vector.
From these, we find that $\cL_{V}F = 0$, so $V$ generates a symmetry of the entire solution, and that the following polyform is equivariantly closed under $\rd - V \hook $
\begin{equation}
    \Phi^{F} = F + \frac{\sqrt{3}}{2\rlambda} f  \, . 
\end{equation}
Working in a patch $\cU_a$ where $A$ is defined and denoted by $A_a$, and choosing a gauge where $\cL_V A_a = 0$, leads us to the additional condition
\begin{equation}
    \label{eq:app_5d_Patchwise_Constants}
    \rd \left( V \hook A_a + \Phi_0^F \right) = 0 \, .
\end{equation}
Therefore, we find that $V \hook A_a + \Phi_0^F \equiv \alpha_a$ is a constant on each connected component of $\cU_a$, and, more generally, on each patch where $A_a$ is defined. 
Because of this, the one-form
\begin{equation}
\label{eq:app_5d_sigma}
    \sigma_a \equiv - \frac{\sqrt{3}}{2\rlambda} f^{-1} \, V^\flat + A_a \, ,
\end{equation}
satisfies $\sigma_a(V) = \alpha_a$ in each connected component of each patch, and, in a gauge with $\cL_VA = 0$, $V \hook \dd \sigma_{a} = 0$.
This is the one-form used for localization in section \ref{subsec:D3_IndexSaddles}, where $\rlambda = \sqrt{3}/2$.
We can also define a two-form electric current, which is conserved on-shell, though defined on the same patches as $A$ and not gauge-invariant
\begin{equation}
\label{eq:5d_App_TwoForm_ElectricCurrent}
    *_5 \cJ_a \equiv *_5 F + \frac{2\rlambda}{\sqrt{3}} A_a \wedge F \, .
\end{equation}
We will assume that the gauge field is globally defined. This assumption holds for all the setups we are interested in in minimal supergravity. Therefore, from
 now on we suppress the patch label: $A$, $*_5 \cJ$, $\sigma$, $\alpha$, and the polyforms built from them below, are defined on a single patch. 
 On the other hand, the patches play a crucial role when studying the STU model in section \ref{sec:5d_STU} and appendix \ref{app:STUprobes}.

One use of the current is in the evaluation of the on-shell action, which reads
\begin{align}
        S_{5, {\rm os}} 
        &= - \frac{1}{16\pi G_5} \int_{M_{5}} \left[ 8 \g^2 \vol + \frac{4\rlambda^2}{3} F \wedge *_5 \cJ \right] \equiv - \frac{1}{16\pi G_5} \int_{M_{5}} \Phi_5 \, .
\end{align}
Note that, exactly as the current, this is not gauge-invariant, and the evaluation patchwise is intended implicitly (see \cite{Colombo:2025yqy} for details). 
Using the bilinear equations \eqref{eq:app_5d_BilinearEqs}, we find that the following polyform exists  \cite{BenettiGenolini:2025icr}
\begin{align}
\label{eq:app_5d_Phi_EqClosed}
    \Phi_\mathrm{os} =& 8 \g^2 \vol + \frac{4\rlambda^2}{3} F \wedge *_5 \cJ  \nn \\
    &+ \frac{4\rlambda^2}{3} \Phi_0^F \left( *_5 \cJ + \frac{2\rlambda}{\sqrt{3}} \, F \wedge \sigma \right) - 2 \g *_5 \cX + \frac{8\rlambda^3}{3\sqrt{3}} \alpha \, A \wedge F  \nn \\
    &+ \frac{8\rlambda^3}{3\sqrt{3}} \left[ (\Phi^{F}_0)^2 \,\sigma + \alpha \Phi_0^F \, A +  \alpha^2 \, A \right]  \, ,    
\end{align}
which satisfies
\begin{equation}
    (\rd - V \hook) \Phi_\mathrm{os} = - \frac{8\rlambda^3}{3\sqrt{3}}\alpha^3 \, ,
\end{equation}
so it is not equivariantly closed unless one chooses $\alpha = 0$.
On the other hand, an equivariantly closed polyform for any $\alpha$ is 
\begin{equation}
\label{eq:app_5d_Phi_Closed}
    \Phi_\mathrm{os} - \frac{8\rlambda^3}{3\sqrt{3}}\,\sigma\wedge\left(\rd\sigma\wedge\rd\sigma + \alpha\,\rd\sigma + \alpha^2\right) \, ,
\end{equation}
which makes contact with the bulk integrand $\sigma\wedge\rd\sigma\wedge\rd\sigma$ of \cite{Colombo:2025ihp}.

The \textit{supersymmetric} gauge choice $\alpha = 0$ used in \cite{Gauntlett:2003fk, BenettiGenolini:2025icr}, results in a simple equivariant completion of $(\Phi_\mathrm{os})_5$ in \eqref{eq:app_5d_Phi_Closed}, in $\sigma$ being basic, and in the component of $A$ along the fiber of $V$ being just a spinor bilinear. 
However, it does not correspond to a regular gauge for the gauge field: unlike in four dimensions \cite{BenettiGenolini:2024lbj}, where this gauge is singular at the zeros of $V$, in five dimensions $V$ has no zeros as long as $f\neq 0$, and the singularity is instead on the loci $\cD_a$ where a circle of the torus shrinks.
Explicitly, the supersymmetric gauge is
\begin{equation}
\label{eq:5d_App_GaugeChoice}
    V \hook A = - \Phi_0^F = - \frac{\sqrt{3}}{2\rlambda} f \, ,
\end{equation}
which corresponds to (2.23) of \cite{Gauntlett:2003fk}.
We stress that we do not fix this gauge in the main text.

\medskip

For timelike solutions \cite{Gauntlett:2003fk}, we choose coordinates with $V = \partial_t$ and write the line element as
\begin{equation}
\label{eq:5d_app_Def_sigma0}
    \rd s^2 = - f^2 \sigma_0^2 + f^{-1} h \, , \qquad \sigma_0 \equiv - f^{-2} V^\flat = \rd t + \omega \, ,
\end{equation}
with $\omega$ and $h$ basic, and $h$ K\"ahler with K\"ahler form $\cX$. Splitting $A$ along $\sigma_0$,
\begin{equation}
\label{eq:5d_app_dsigma_R}
    \sigma = \alpha \, \sigma_0 + \hat{A} \, , \qquad \hat{A} \equiv A - (V \hook A) \, \sigma_0 \, , \qquad \rd\sigma = \frac{1}{2\sqrt{3}\rlambda\g} \, \cR \, ,
\end{equation}
where $\cR$ is the Ricci form of $h$. Thus $\hat{A}$ and $\rd\sigma$ are basic, $\rd\sigma$ is gauge invariant, and the only gauge-dependent datum is the constant $\alpha = V \hook \sigma$. In the supersymmetric gauge \eqref{eq:5d_App_GaugeChoice}, $\alpha = 0$, $\sigma = \hat{A}$ is basic and the component of $A$ along the fiber is the bilinear $- \Phi^F_0$ (see (2.23), (3.10) of \cite{Gauntlett:2003fk}), but this gauge is singular on the loci $\cD_a$ where a circle of the torus shrinks. Regularity of $A$ on $\cD_a$ instead fixes $\alpha \neq 0$ as in (4.7) and (4.9) of \cite{Colombo:2025ihp}, whose one-form $\eta^{\rm there} = \frac{2\rlambda}{\sqrt{3}}\sigma$ with the map of table \ref{tab:app_5d_Conventions}. For the supersymmetric black hole this gives the value of $V \hook \sigma$ in \eqref{eq:BHV} (see (4.21) of \cite{Colombo:2025ihp}).


\subsection{\texorpdfstring{$4d$}{4d}  minimal gauged supergravity}
\label{app:Bilinears_4d}

The bosonic sector of four-dimensional minimal gauged supergravity describes the interaction between the metric and a $U(1)$ gauge field $A$ with curvature $F=\rd A$, with Lorentzian action
\begin{equation}
\label{eq:4d_App_Action}
\begin{split}
    S_4 &= \frac{1}{16\pi G_4} \int ( R + 6 \g^2 - F^2 ) \vol \, , 
\end{split}
\end{equation}
and equations of motion
\begin{equation}
\label{eq:4d_App_EOMs}   
    0 = R_{mn} + 3\g^2 g_{mn} - 2 \left( F_{mp}F_n^{\ph{n}p} - \frac{1}{4} g_{mn}F^2 \right) \, , \qquad 0 = \rd *_4 F \, .
\end{equation}
This theory has a vacuum AdS$_4$ solution with radius $\g^{-1}$.

A supersymmetric solution has a Dirac spinor $\epsilon$ satisfying
\begin{equation}
\label{eq:4d_App_KSE}
    0 = \left( \nabla_m - \ii \g A_m + \frac{1}{2} \g \gamma_m + \frac{\ii}{4} F_{ab} \gamma^{ab} \gamma_m \right) \epsilon \, .
\end{equation}
Here $\gamma_m$ generate Cliff$(1,3)$ and we define $\gamma_5 \equiv -\ii \gamma_{0123}$. There are unitary $B_4$ and $C_4$ such that
\begin{align}
    \gamma_m^\dagger &= A_4 \gamma_m A_4^{-1} \, , &\qquad \gamma_m^T &= - C_4 \gamma_m C_4^{-1} \, ,  &\qquad \gamma_m^* &= - B_4 \gamma_m B_4^{-1} \, , \nn \\
    A_4 &= - \gamma_0 \gamma_5 \, , &\qquad C_4^T &= - C_4 \, , &\qquad B_4 &= C_4 \gamma_0 \, .
\end{align}
The charge conjugate of the spinor $\epsilon$ is $\epsilon^c \equiv B^{-1}_{4}\epsilon^*$, and one can in principle impose a Majorana condition.
We define the barred spinor as the Dirac conjugate $\overline{\epsilon} \equiv \epsilon^\dagger A_4 = - \epsilon^\dagger \gamma_0\gamma_5$.

The real bilinears are 
\begin{equation}
\label{eq:Fili}
    S \equiv \bar\epsilon\epsilon \, , \qquad P \equiv \ii \bar\epsilon\gamma_5\epsilon \, , \qquad V^\flat \equiv \bar\epsilon\gamma_{(1)}\gamma_5\epsilon \, , \qquad Z^\flat \equiv \bar\epsilon\gamma_{(1)}\epsilon \, , \qquad U \equiv \ii \bar\epsilon\gamma_{(2)}\epsilon \, ,
\end{equation}
which are related to the bilinears of \cite{Caldarelli:2003pb} by $ (P, S, V, Z, *_4 U) = (f, g, V, A, \Phi)^{\rm there}$.
They satisfy the following algebraic conditions
\begin{align}
    \langle V, V \rangle &= - \langle Z, Z \rangle = - (S^2 + P^2) \, , \qquad \langle V, Z \rangle = 0 \, , \nn \\ 
    V \hook U &= P Z^\flat \, , \qquad V \hook *_4 U = - S Z^\flat \, ,
\end{align}
and the Killing spinor equation \eqref{eq:4d_App_KSE} means that they also satisfy the differential equation
\begin{align}
\label{eq:Richie}
    &\rd S = V \hook *_4 F - \g Z^\flat \, , \nn \\ 
    &\rd P = - V \hook F \, , \nn\\ 
    &\rd Z^\flat = 0 \, , \nn \\ 
    &\rd V^\flat = 2 \left( S \, *_4 F - P F + \g \, *_4 U \right) \, , \nn \\
    &\rd U = Z^\flat \wedge F + 3 \g \, V \hook \vol \, , \nn \\ 
    &\rd *_4 U = Z^\flat \wedge *_4 F \, ,
\end{align}
and $V$ is a Killing vector.
From these, and the equations of motion, follows that $\cL_V F = 0$ and the following polyforms are equivariantly closed under $\rd - V \hook $
\begin{align}
\label{eq:4d_App_Equivariant_Forms}
    &\Phi^F = F - P \, , \nn \\
    &\Phi_{\mathrm{os}} = \left( *_4 F \wedge F + 3\g^2 \vol \right) + \left( S \, F - P \, *_4 F + \g U \right) - S P\,.
\end{align}
The top form of $\Phi_{\rm os}$ is, up to normalization, the on-shell Lagrangian: that is
\begin{equation}
    S_{4,{\rm os}} = - \frac{2}{16\pi G_4} \int_{M_4} ( 3\g^2 \, \vol + *_4 F \wedge F ) = - \frac{\pi}{2 G_4} \frac{1}{(2\pi)^2} \int_{M_4} \Phi_{\mathrm{os}} \, .
\end{equation}
In a gauge with $\cL_V A = 0$, $\rd P = \rd(V \hook A)$, so $P - V \hook A \equiv \alpha$ is constant on each patch, analogously to five dimensions. 
The \textit{supersymmetric gauge} is $\alpha = 0$, that is $V \hook A = P$, but it is not a regular gauge for the gauge field, as also noted in \cite{BenettiGenolini:2024lbj}.
In parallel to \eqref{eq:5d_App_TwoForm_ElectricCurrent} we can define a two-form electric current, which is conserved on-shell and gauge-invariant $*_4\cJ = *_4F$ such that $\Phi_4 = 3\g^2 \, \vol + F \wedge *_4\cJ$ and there is an equivariantly closed completion $*_4\cJ + S$ only if $\g=0$.

\subsection{Sasaki--Einstein manifolds}
\label{app:SasakiEinstein}

The internal space of the solutions we consider is a $p$-dimensional Sasaki--Einstein manifold SE$_p$, and we are interested in $p=5, 7$. On such a manifold, there is a contact structure with contact one-form $\eta$ satisfying
\begin{equation}
    \eta \wedge (\rd\eta)^{\frac{p-1}{2}} \neq 0 \, .
\end{equation}
There is a Reeb vector field $\xi$ satisfying
\begin{equation}
    \eta(\xi) = 1 \, , \qquad \xi \hook \rd\eta = 0 \, .
\end{equation}
The manifold SE$_p$ is a $U(1)$ foliation (generated by $\xi$) over a base $B_{p-1}$ that is locally K\"ahler--Einstein. On $B_{p-1}$, there is a closed K\"ahler form $J$ that is basic with respect to $\xi$
\begin{equation}
\label{eq:SE_ContactStructure}
\begin{aligned}
    J &= \frac{1}{2} \rd\eta \, , &\quad \xi \hook J &= 0 \, , &\quad \cL_\xi J &= 0 \, .
\end{aligned}
\end{equation}

A simply connected Sasaki--Einstein manifold SE$_p$ admits at least one Dirac spinor $\chi$ satisfying
\begin{equation}
\label{eq:app_KSE_SE}
     \nabla_a \chi = \frac{\ii}{2} \rho_a \chi \, , 
\end{equation}
where $\rho_a$ are Hermitian generators of Cliff$(p,0)$.
We can express the geometric tensors above in terms of the spinors as follows
\begin{equation}
\label{eq:app_SE_Bilinears}
    \xi^a \equiv \chi^\dagger \rho^a \chi \, , \qquad \eta \equiv \xi^\flat = \chi^\dagger \rho_{(1)} \chi  \, , \qquad J \equiv - \ii \chi^\dagger \rho_{(2)} \chi \, .
\end{equation} 
We normalize the Reeb vector to have norm 1, that is, we fix
\begin{align}
\label{eq:app_SE_Normalization}
    &{\rm SE}_5: \quad \chi^\dagger \chi = 1 \, , \quad \langle \xi, \xi\rangle = 1 \, , \quad \langle J, J \rangle = 4 \, , \nn \\
    &{\rm SE}_7: \quad \chi^\dagger \chi = 1 \, , \quad \langle \xi, \xi\rangle = 1 \, , \quad \langle J, J \rangle = 6 \, .
\end{align}
With these normalizations, we can write the metric on SE$_p$ as
\begin{equation}
    \rd s^2({\rm SE}_p) = \eta^2 + \rd s^2(B_{p-1}) \, , 
\end{equation}
where $\rd s^2(B_{p-1})$ is the locally K\"ahler--Einstein base.



\section{Toric geometry and localization}
\label{sec:toric}

In this section we collect the geometric tools used in the rest of the paper:
toric data and equivariant localization in various dimensions.
For four-dimensions, we follow \cite{BenettiGenolini:2024hyd}. 
For odd-dimensions, we follow 
\cite{Goertsches:2015vga} as we did in \cite{BenettiGenolini:2026hmz}. 
We further focus on Sasaki--Einstein manifolds and illustrate the formulae on some examples. 

\subsection{Four dimensions}
\label{sec:4d}

Let $M_4$ be a non-compact simply-connected toric four-manifold with an effective
$T^2=\mathrm U(1)^2$ action generated by $\partial_{\psi_i}$, $\psi_i\sim\psi_i+2\pi$.
The orbit space $M_4/T^2$ is a polygon with edges $a=0,\dots,d+1$, where $a=0$ and
$a=d+1$ are non-compact, sometimes referred to as \textit{rod structure}. The preimage of an edge is a two-dimensional submanifold $D_a$ where a combination of the U$(1)$'s degenerate.
Each edge carries a vector $v_a\in\Z^2$ generating the circle
\begin{equation}
  \partial_{\varphi_a}=\sum_{i=1}^2 v_a^i\,\partial_{\psi_i}
\end{equation}
that fixes $D_a$. Adjacent edges intersect at a vertex where both circles degenerate, defining an isolated fixed point of the torus action. Non-adjacent edges do not intersect.

\begin{figure}[t]
\centering
\begin{tikzpicture}[
  x=1cm, y=1cm,
  rod/.style={draw=black, line width=0.55pt},
  every node/.style={font=\small}
]
  \draw[rod] (-2.50,0) -- (2.50,0);
  \fill[black] (0,0) circle[radius=1.5pt];
  \node[above=5pt] at (-1.28,0) {$v_0=(-1,0)$};
  \node[above=5pt] at ( 1.28,0) {$v_1=(0,-1)$};
  \node[below=4pt] at (0,0) {$\mathcal{O}$};
  \node at (0,-0.87) {(a) Ball, $M_4\simeq\mathbb{R}^4$};

  \begin{scope}[xshift=6.60cm]
    \draw[rod] (-3.15,0) -- (3.15,0);
    \fill[black] (-1.05,0) circle[radius=1.5pt];
    \fill[black] ( 1.05,0) circle[radius=1.5pt];
    \node[above=5pt] at (-2.16,0) {$v_0=(-1,0)$};
    \node[above=5pt] at (0,0)     {$v_1=(0,-1)$};
    \node[above=5pt] at ( 2.16,0) {$v_2=(1,0)$};
    \node[below=4pt] at (-1.05,0) {$\mathrm{S}$};
    \node[below=4pt] at ( 1.05,0) {$\mathrm{N}$};
    \node at (0,-0.87)
      {(b) Black saddle, $M_4\simeq\mathbb{R}^2\times S^2$};
  \end{scope}

  \begin{scope}[shift={(3.625,-2.35)}]
    \draw[rod] (-4.25,0) -- (-0.52,0);
    \draw[rod] ( 0.52,0) -- ( 4.25,0);
    \node[inner sep=0pt] at (0,0) {$\cdots$};
    \fill[black] (-1.38,0) circle[radius=1.5pt];
    \fill[black] ( 1.38,0) circle[radius=1.5pt];
    \node[above=5pt] at (-2.82,0) {$v_0=(-1,0)$};
    \node[above=5pt] at ( 2.82,0) {$v_{d+1}=(q,-p)$};
    \node[below=4pt] at (-1.38,0) {$x_0$};
    \node[below=4pt] at ( 1.38,0) {$x_d$};
    \node at (0,-0.87) {(c) Filling of $L(p,q)$};
  \end{scope}
\end{tikzpicture}
\caption{Rod diagrams for the ball, the rotating black saddle, and a
filling of $L(p,q)$. The vectors generate the collapsing circles, and
the filled dots mark the nuts. Both rods of the ball are non-compact.
For the black saddle, the central rod lifts to the horizon $S^2$ and
the two outer rods are non-compact. The black saddle vectors are given
in the ordered basis $(\partial_\phi,\partial_\varphi)$, where $\phi$
is the azimuth on $S^2$ and $\varphi$ is the thermal angle.
In (c), the ellipsis denotes the intermediate rods and nuts, and the
two exterior rods are non-compact.}
\label{fig:toric-ball-black-saddle}
\end{figure}
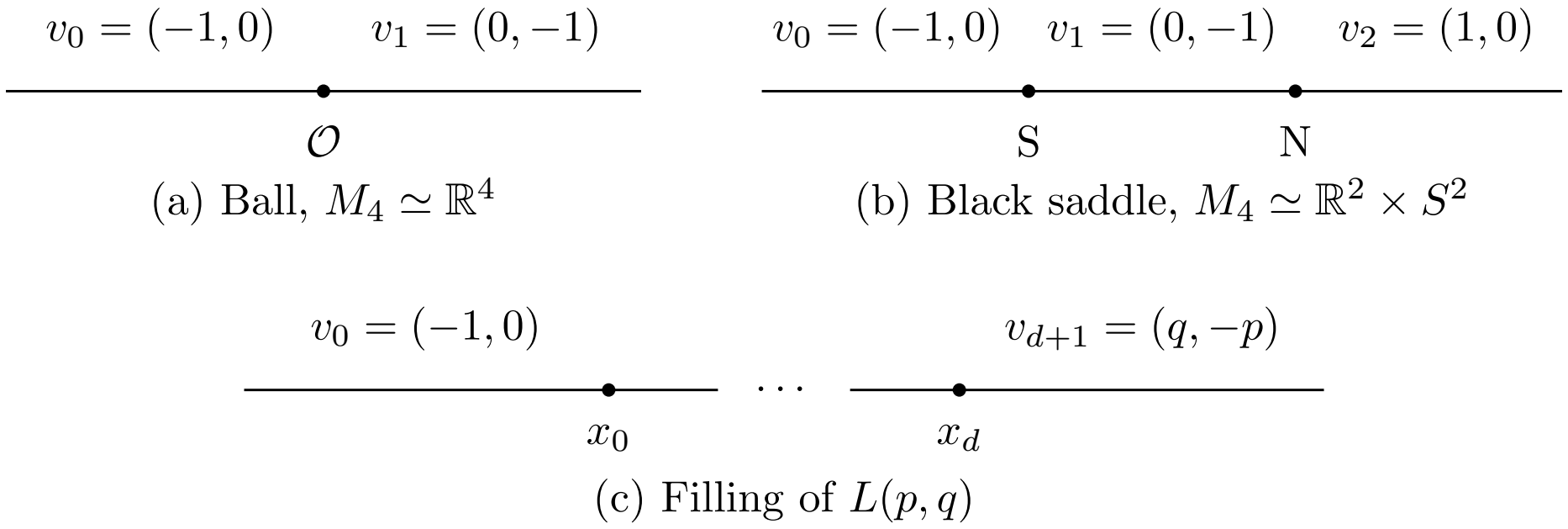

The vertex $x_a$ is smooth if $\det(v_a,v_{a+1})=1$. 
We discuss the generalization to orbifold points at the end of the subsection.
In the smooth case $D_0\cong D_{d+1}\cong\R^2$ and
$D_a\cong S^2$ for $1\le a\le d$. Moreover, we use $SL(2,\Z)$ to set $v_0=(-1,0)$ and
write $v_{d+1}=(q,-p)$ with $p,q$ coprime. The residual $SL(2,\Z)$ shifts $q\to q+np$ with $n\in\Z$.
Then the boundary $\del M_4$ is the lens space $L(p,q)\cong S^3/\Z_p$, with $\Z_p$ acting as
$(z_1,z_2)\mapsto(\omega_pz_1,\omega_p^qz_2)$, $\omega_p=\me^{2\pi \ii/p}$. 
The two exterior rods determine the topology of the boundary, while
the intervening rods describe the compact two-cycles of the filling.
For $p>0$, examples include toric resolutions of the cyclic quotient
$\mathbb C^2/\mathbb Z_p$. The case $p=0$ instead has boundary
$S^1\times S^2$, as in the black saddle in Fig.~\ref{fig:toric-ball-black-saddle}(b).

\subsubsection{Localization}

Let $\xi$ be a Killing vector on $M_4$ (i.e.\ a linear combination of $\del_{\psi_i}$) and $\Psi$ be a sum of even-degree forms that is $\dd_\xi$-closed, with
$\dd_\xi=\dd-\xi\hook$. For generic $\xi$ the fixed points are the vertices $x_a$ and
the BVAB formula gives 
\begin{equation}
  \int_{M_4}\Psi=(2\pi)^2\sum_{a=0}^d
  \frac{\Psi_{0}\big|_{x_a}}{b_a^1b_a^2}\qquad\Big(+\text{ boundary terms for non-compact }M_4\Big).
  \label{eq:BVAB4}
\end{equation}
To compute the weights, we
can expand in the basis of vectors that
degenerate at $x_a$,
\begin{equation}
  \xi=\xi_i\partial_{\psi_i}=b_a^1\,\partial_{\varphi_a}+b_a^2\,\partial_{\varphi_{a+1}}\,,
\end{equation}
such that
\begin{equation}\label{eq:weight4d}
  b_a^1=
  \det(\xi,v_{a+1}),\quad b_a^2=
  -\det(\xi,v_a)\,.
\end{equation}
In particular $b_a^2=-b_{a-1}^1$. 
The BVAB theorem also allows us to evaluate the integral of a two-form $\Psi_2$ in terms of its equivariant completion $\Psi_0$ (i.e. $\xi\hook\Psi_2=\dd\Psi_0$).
A compact two cycle $D_a$ admits two fixed points $x_{a-1}$ and $x_a$, such that localization gives
\begin{equation}\label{eq:2in4EL}
    \int_{D_a}\Psi_2=2\pi \left(\frac{\Psi_0|_{x_{a-1}}}{
    b_{a-1}^1}+\frac{\Psi_0|_{x_{a}}}{
    b_{a}^2}\right)=\frac{2\pi}{{b_{a}^2}}\left(\Psi_0|_{x_{a}}-\Psi_0|_{x_{a-1}}\right)\,.
\end{equation}
On the other hand, the non-compact cycles $D_0$ and $D_{d+1}$ include a single fixed point
\begin{equation}
    \int_{D_0}\Psi_2=  
    2\pi\frac{\Psi_0|_{x_{0}}}{b_{0}^2}\,,\qquad \int_{D_{d+1}}\Psi_2=  
    2\pi\frac{\Psi_0|_{x_{d}}}{b_{d}^1}\,.
\end{equation}
In general one should also include boundary terms. 

We can also allow for orbifold nuts. Set
$m_a=\det(v_a,v_{a+1})>0$. The nut $x_a$ is locally modelled on
$\R^4/\Gamma_a$, with $|\Gamma_a|=m_a$, and is smooth when $m_a=1$.
For $1\leq a\leq d$, the compact cycle $D_a$ is a spindle with
orbifold orders $m_{a-1}$ and $m_a$ at its two endpoints.
The non-compact cycles $D_0$ and $D_{d+1}$ have the underlying
topology of a disc.
At $x_a$, both determinant expressions in \eqref{eq:weight4d}
are divided by $m_a$. The BVAB formula uses these rescaled
weights and includes an additional factor of $1/m_a$ in the
contribution from $x_a$. 

Finally note that when $\xi$ vanishes along a compact rod $D_a$, the corresponding
two-cycle becomes a fixed surface (a bolt). The two isolated nut
contributions at its endpoints in \eqref{eq:BVAB4} are then
replaced by a single fixed-surface integral over $D_a$.

\subsection{Five dimensions}
\label{sec:5d}

Let $M_5$ be a (possibly non-compact) toric five-manifold with an effective
$\mathrm U(1)^3$ action generated by $\partial_{\phi_i}$, $i=1,2,3$, with
$\phi_i\sim\phi_i+2\pi$. The orbit space $M_5/\mathrm U(1)^3$ is a
two-dimensional (compact if $M_5$ is compact) polytope $P$.
Each edge $a=1,\dots ,d$ of $P$ carries a vector $v_a\in\Z^3$ that generates the circle
\begin{equation}
  \partial_{\varphi_a}=\sum_{i=1}^3 v_a^i\,\partial_{\phi_i}\,,
\end{equation}
collapsing over that edge. Its preimage is a three-dimensional submanifold
$\cD_a$ on which this $\mathrm U(1)$ acts trivially. Adjacent edges meet at
vertices, and the preimage of a vertex is a \emph{leaf}
\begin{equation}
  L_a=\cD_{a-1}\cap\cD_a\;\cong\;S^1 ,
\end{equation}
a circle on which a $\mathrm U(1)^2$ degenerates, while non-adjacent edges do not intersect.  
For a compact divisor $\cD_a$, define the  determinant
\begin{equation}
  p_a=(v_{a-1},v_a,v_{a+1})\,,
\end{equation}
where $(v_1,v_2,v_3)=\det(v_1,v_2,v_3)$. If $p_a=0$, then
$\cD_a\cong S^1\times S^2$. If $p_a\neq 0$, then
$\cD_a\cong L(|p_a|,q_a)$, with $q_a$ determined modulo $|p_a|$ by  $ v_{a+1}+q_a v_{a-1} \in \mathbb{Z}\,v_a+|p_a|\,\mathbb{Z}^3\,.$
In particular, $\cD_a\cong S^3$ for $|p_a|=1$. A semi-infinite edge of $P$ gives a non-compact face, which contains a single leaf.

\subsubsection{Localization}
\label{sec:5d-loc}

Let $\xi$ be a Killing vector in the torus and
$\eta$ a $\xi$-invariant one-form i.e.\
\begin{equation}
   \xi=\sum_{i=1}^3 b_i\partial_{\phi_i} \,, \qquad  \xi\hook \dd \eta=0\,.
\end{equation}
Then $\dd\eta$ is
basic with respect to the foliation by the orbits of $\xi$. For now we take $\eta$ to be globally defined and generalize the analysis to patchwise defined $\eta$ in section~\ref{sec:STUintegrals}. We will assume that
$\xi\hook\eta$ is constant on leaves. It is consistent with all our applications where it is even constant globally (or patchwise respectively).

Fix a generic vector $Y$ in the Lie algebra of the torus, not parallel to $\xi$. On the leaf space $M_5/\xi$ (an orbifold with the basic form $\dd\eta$) the fixed points of $Y$ are the leaves. Since $\mathcal L_Y\eta=0$, the form $\dd\eta-Y\hook\eta$ is the $Y$-equivariantly closed extension of $\dd\eta$ for $\dd_Y=\dd-Y\hook$. Applying the BVAB formula on the leaf space gives, for a
manifold of dimension $2k+1$,
\begin{equation}
  \int_{M}\eta\wedge(\dd\eta)^k=(-2\pi)^k\sum_{L}\Big(\int_L\eta\Big)
  \frac{(Y\hook\eta|_L)^k}{\prod_{j=1}^k\epsilon^j(L)} \, ,
  \label{eq:oddBVAB}
\end{equation}
as in the odd-dimensional localization theorem of \cite{Goertsches:2015vga}. 
At the leaf $L_a$ defined by the intersection of $(v_{a-1},v_a)$,
\begin{equation}
Y=t_a\,\xi+\epsilon_{a-1}v_{a-1}+\epsilon_a v_a \, .
\end{equation}
and the weights are defined from the toric data as
\begin{equation}
t_a=\frac{(Y,v_{a-1},v_a)}{(\xi,v_{a-1},v_a)}\,,\quad \epsilon_{a-1}=\frac{(\xi,Y,v_a)}{(\xi,v_{a-1},v_a)}\,,\quad
  \epsilon_{a}=\frac{(\xi,v_{a-1},Y)}{(\xi,v_{a-1},v_a)} \,,
\end{equation}
with \(\epsilon^1(L_a)\equiv\epsilon_{a-1}\), \(\epsilon^2(L_a)\equiv\epsilon_a\).
The same formula holds for any compact toric submanifold $\cD$: one sums
over the leaves contained in $\cD$ and includes only the weights transverse to the leaf
\emph{within} $\cD$, i.e.\ one omits the vectors that act trivially on $\cD$. In the following, we specify the formula for each value of $k$ separately.

\paragraph{Leaves ($k=0$).}
The orbit of $\xi$ on $L_a$ has period
$2\pi/|(\xi,v_{a-1},v_a)|$. We orient $L_a$ using the ordered pair
$(v_{a-1},v_a)$. With this orientation, the leaf integral retains
the sign of the determinant,
\begin{equation}
  \int_{L_a}\eta=\frac{2\pi (\xi\hook\eta|_{L_a})}{(\xi,v_{a-1},v_a)} ,
  \label{eq:leaf5}
\end{equation}
where recall that $\xi\hook\eta$ is constant on $L_a$. 

\paragraph{Compact faces ($k=1$).}
The compact face $\cD_a$ contains the two leaves $L_a=(v_{a-1},v_a)$ and
$L_{a+1}=(v_a,v_{a+1})$. Only $v_{a-1}$ (at $L_a$) and $v_{a+1}$ (at $L_{a+1}$) act
non-trivially on $\cD_a$. Summing the two contributions 
all dependence on $Y$ cancels giving
\begin{equation}
  \int_{\cD_a}\eta\wedge\dd\eta
  =(2\pi)^2(\xi\hook\eta|_{L_a})^2\,\frac{(v_{a-1},v_a,v_{a+1})}{(\xi,v_{a-1},v_a)\,(\xi,v_a,v_{a+1})}
  =p_a\int_{L_a}\!\eta\int_{L_{a+1}}\!\eta .
  \label{eq:face5}
\end{equation}

\paragraph{Non-compact faces ($k=1$).}
Suppose the non-compact face $\cD_a$ has its unique leaf at
$L_{a+1}=\cD_a\cap\cD_{a+1}$. Its leaf contribution is
\begin{equation}
  \left.\int_{\cD_a}\eta\wedge\dd\eta\right|_{\rm leaf}
  =-(2\pi)^2\bigl((\xi\hook\eta)|_{L_{a+1}}\bigr)^2
    \frac{(Y,v_a,v_{a+1})}
         {(\xi,v_a,v_{a+1})(\xi,v_a,Y)}\, .
\end{equation}
At the other end of the fan, the unique leaf is
$L_a=\cD_{a-1}\cap\cD_a$, and the tangent weight is the one
associated with $v_{a-1}$. The full integral also includes
a boundary term, which cancels the $Y$-dependence of the leaf
contribution.

\subsubsection{Sasaki--Einstein five-manifolds}
\label{sec:SE5}

For $M_5=\mathrm{SE}_5$, the polytope is compact and we label the faces $\Sigma_I$ by the outward normals
$v_I$, $I=1,\dots,d$. We choose a basis in which the Killing spinor has charge one
under $\partial_{\phi_1}$ and is neutral under the other generators. Then
$(v_I)_1=1$ and $\xi=\sum_{i=1}^3 b_i\partial_{\phi_i}$ has $b_1=3$ while the remaining two
components are fixed by volume minimization (equivalently $a$-maximization) \cite{Martelli:2005tp}. 
The Killing vector $\xi$ is known as the Reeb vector, while the contact form $\eta$ is normalized such that
\begin{equation}
    \xi\hook\eta=1\,, \qquad \int_{L_I}\eta =\frac{2\pi}{(\xi,v_{I-1},v_I)}\,.
\end{equation}
The volumes 
\begin{equation}
  \Vol(\Sigma_I)=\frac12\int_{\Sigma_I}\eta\wedge\dd\eta\, , \qquad \Vol(\mathrm{SE}_5)=\frac18\int_{\mathrm{SE}_5}\eta\wedge\dd\eta\wedge\dd\eta\, ,
\end{equation}
follow from~\eqref{eq:face5} and \eqref{eq:oddBVAB} for $k=2$ respectively. In particular, although not obvious, it can be shown that the latter is equivalent to the Sasakian volume of \cite{Martelli:2005tp, Martelli:2006yb}.

Sasaki--Einstein manifolds play an important role in holography. As described in the main text in more detail, one can uplift minimal $\mathcal{N}=2$ $5d$ gauged supergravity to type IIB on an SE$_5$ manifold. The field theory dual is a four-dimensional quiver theory whose properties are partially dictated by the geometry of the internal space. In particular,
we define the gravitational R-charges $R_I$ and the $a$-central charge of the dual field theory \cite{Butti:2005vn, Gabella:2009ni} 
\begin{equation}\label{RchargesSE5}
  R_I=\frac{\pi}{3}\frac{\Vol(\Sigma_I)}{\Vol(\mathrm{SE}_5)},\qquad
  \sum_I R_I=2,\qquad
  a_\mathrm{CFT}=\frac{\pi^3N^2}{4\,\Vol(\mathrm{SE}_5)} \,.
\end{equation}
We now specify these on two illustrative examples that give rise to interesting holographic pairs.

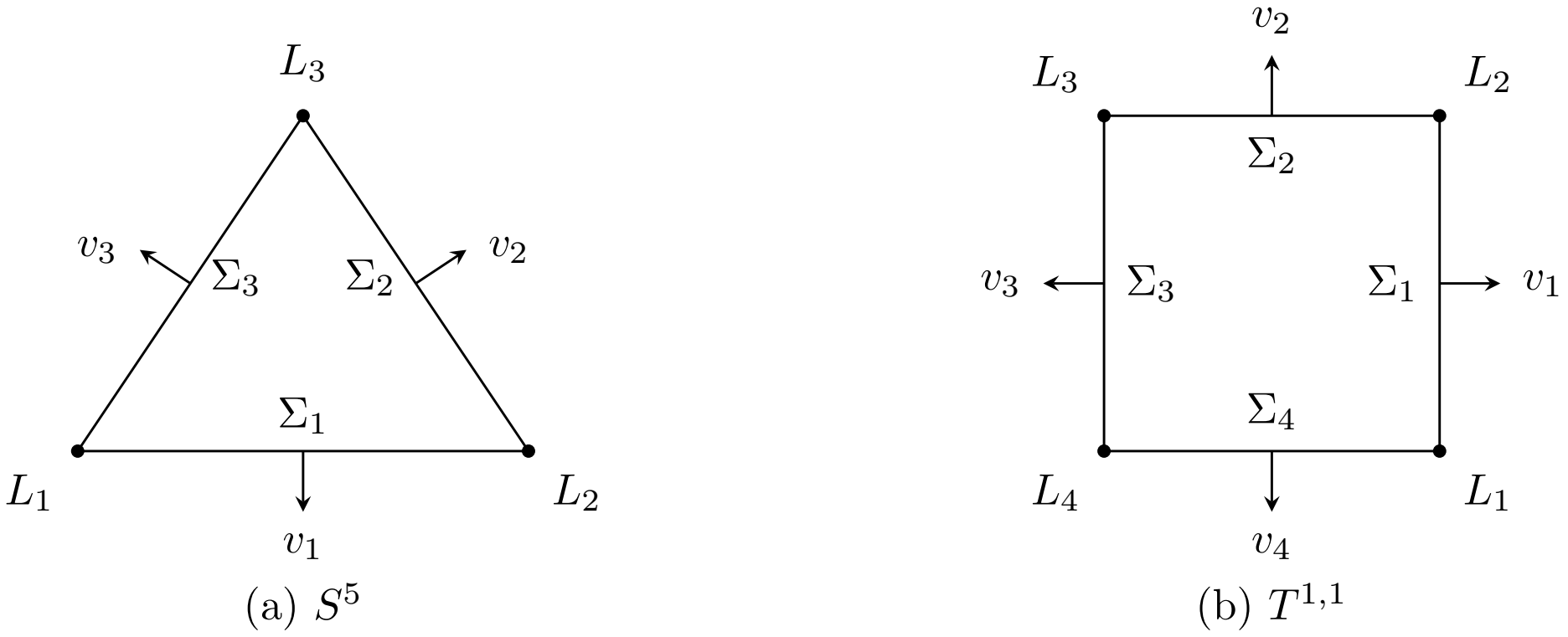
\begin{figure}[t]
\centering
\begin{tikzpicture}[
  x=1cm, y=1cm,
  rod/.style={draw=black, line width=0.55pt},
  normal/.style={rod, ->, >=stealth},
  every node/.style={font=\small}
]
  \draw[rod] (-1.78,0) -- (1.78,0) -- (0,2.65) -- cycle;
  \fill[black] (-1.78,0) circle[radius=1.5pt];
  \fill[black] ( 1.78,0) circle[radius=1.5pt];
  \fill[black] (0,2.65) circle[radius=1.5pt];

  \draw[normal] (0,0) -- (0,-0.48) node[below=1pt] {$v_1$};
  \draw[normal] ( 0.89,1.325) -- ( 1.29,1.59) node[right=1pt] {$v_2$};
  \draw[normal] (-0.89,1.325) -- (-1.29,1.59) node[left=1pt]  {$v_3$};

  \node at (0,0.28)       {$\Sigma_1$};
  \node at ( 0.53,1.37)   {$\Sigma_2$};
  \node at (-0.53,1.37)   {$\Sigma_3$};

  \node[below left=2pt]  at (-1.78,0) {$L_1$};
  \node[below right=2pt] at ( 1.78,0) {$L_2$};
  \node[above=4pt]       at (0,2.65)  {$L_3$};
  \node at (0,-1.23) {(a) $S^5$};

  \begin{scope}[xshift=7.65cm]
    \draw[rod] (-1.325,0) rectangle (1.325,2.65);
    \fill[black] (-1.325,0) circle[radius=1.5pt];
    \fill[black] ( 1.325,0) circle[radius=1.5pt];
    \fill[black] (-1.325,2.65) circle[radius=1.5pt];
    \fill[black] ( 1.325,2.65) circle[radius=1.5pt];

    \draw[normal] ( 1.325,1.325) -- ( 1.805,1.325) node[right=1pt] {$v_1$};
    \draw[normal] (0,2.65) -- (0,3.13) node[above=1pt] {$v_2$};
    \draw[normal] (-1.325,1.325) -- (-1.805,1.325) node[left=1pt] {$v_3$};
    \draw[normal] (0,0) -- (0,-0.48) node[below=1pt] {$v_4$};

    \node[left=1pt]  at ( 1.325,1.325) {$\Sigma_1$};
    \node[below=1pt] at (0,2.65)       {$\Sigma_2$};
    \node[right=1pt] at (-1.325,1.325) {$\Sigma_3$};
    \node[above=1pt] at (0,0)          {$\Sigma_4$};

    \node[below right=2pt] at ( 1.325,0)    {$L_1$};
    \node[above right=2pt] at ( 1.325,2.65) {$L_2$};
    \node[above left=2pt]  at (-1.325,2.65) {$L_3$};
    \node[below left=2pt]  at (-1.325,0)    {$L_4$};
    \node at (0,-1.23) {(b) $T^{1,1}$};
  \end{scope}
\end{tikzpicture}
\caption{Toric polygons for $S^5$ and $T^{1,1}$.
The outward arrow $v_I$ labels the edge that lifts to the three-cycle $\Sigma_I$.
Each filled vertex lifts to the circle $L_I=\Sigma_{I-1}\cap\Sigma_I$,
with indices understood cyclically.}
\label{fig:toric-se5}
\end{figure}

\paragraph{$S^5$.}
First, on the five-sphere the quantities defined above simplify drastically. The toric vectors for $S^5$ are given by
\begin{equation}
    v_1=(1,0,0)\,,\quad v_2=(1,1,0)\,, \quad v_3=(1,0,1) \, .
\end{equation}
Then the on-shell Reeb vector 
is simply
\begin{equation}
    \xi=(3,1,1)\,,
\end{equation}
such that the various volume integrals give for all $I=1,2,3$
\begin{equation}
    \ell_\xi^{I}=2\pi \,, \quad \Vol(\Sigma_{I})=2\pi^2  \,, \quad \Vol(S^5)=\pi^3 \,.
\end{equation}
Note that the cycles are simply $S^1$ and $S^3$.
Finally the dual field theory is $\mathcal{N}=4$ SYM with SU$(N)$ gauge group and the on-shell R-charges, and central charge are simply
\begin{equation}
    R_I=\frac{2}{3}\,, \qquad a=\frac{N^2}{4}\,.
\end{equation}

\paragraph{$T^{1,1}$.}
Second, we describe the geometry of $T^{1,1}$. Firstly the toric vectors are 
\begin{equation}
    v_1=(1,1,1)\,,\quad v_2=(1,0,1)\,, \quad v_3=(1,0,0)\,, \quad v_4=(1,1,0) \, .
\end{equation}
Then on-shell the Reeb vector is 
\begin{equation}
    \xi=(3,3/2,3/2)\,,
\end{equation}
such that the volume integrals give for all $I=1,2,3,4$
\begin{equation}
    \ell_\xi^{I}=\frac{4\pi}{3} \,, \quad \Vol(\Sigma_{I})=\frac{8\pi^2}{9}  \,, \quad \Vol(T^{1,1})=\frac{16\pi^3}{27} \, ,
\end{equation}
and the on-shell R-charges and central charge read \cite{Gubser:1998fp}
\begin{equation}
    R_I=\frac{1}{2}\,,  \qquad a=\frac{27N^2}{64}\,.
\end{equation}

\subsection{Seven dimensions}
\label{sec:7d}

Let $M_7$ be a toric seven-manifold with an effective $\mathrm U(1)^4$ action. The
orbit space is a three-dimensional polytope $P$ with facets labelled by the vectors $v_a\in\Z^4$. For the purpose of this work we can restrict to compact $M_7$ and correspondingly compact polytope. The structure is the natural extension of the previous subsection. The preimages of the facets are five-dimensional submanifolds $\cD_a$, on which one of the circles degenerates. The intersection of two adjacent facets defines an edge whose preimage is a three-cycle $\cD_{ab}=\cD_a\cap\cD_b$ on which both associated circles degenerate, while non-adjacent facets do not intersect. Finally, the intersection of three facets $\{v_a,v_b,v_c\}$ defines a vertex\footnote{We exclude having more than three facets intersecting at a vertex, to avoid making the space singular.}. By definition, three circles degenerate there and the remaining one is the leaf $L_{abc}$.

\subsubsection{Localization}

The theorem~\eqref{eq:oddBVAB}  and its specification for various $k$ naturally extend to $M_7$.
For a leaf
\begin{equation}
  \int_{L_{abc}}\eta=\frac{2\pi (\xi\hook\eta|_{L_{abc}})}{(\xi,v_a,v_b,v_c)}\,,
\end{equation}
where again we denote $\det(\xi,v_a,v_b,v_c)\equiv(\xi,v_a,v_b,v_c)$.
Next, introducing an auxiliary vector field $Y$
\begin{equation}
  \int_{M_7}\eta\wedge(\dd\eta)^3=(-2\pi)^3\sum_L\int_L\eta\;
  \frac{(Y\hook\eta|_L)^3}{\epsilon_a\epsilon_b\epsilon_c} \,,
\end{equation}
with
\begin{equation}
    \epsilon_a=\frac{(\xi,Y,v_b,v_c)}{(\xi,v_a,v_b,v_c)}\,,\quad \epsilon_b=\frac{(\xi,v_a,Y,v_c)}{(\xi,v_a,v_b,v_c)}\,,\quad \epsilon_c=\frac{(\xi,v_a,v_b,Y)}{(\xi,v_a,v_b,v_c)}\, . 
\end{equation}
For compact submanifolds one sums over the leaves they contain, with the weights
transverse within the submanifold:
\begin{align}
  \int_{\cD_{ab}}\eta\wedge\dd\eta
  &=(-2\pi)\sum_{c}\int_{L_{abc}}\eta\;\frac{Y\hook\eta|_{L_{abc}}}{\epsilon_c}
  =\big|(v_a,v_b,v_c,v_{c'})\big|\int_{L_{abc}}\!\eta\int_{L_{abc'}}\!\eta \,,
  \label{eq:edge7}\\
  \int_{\cD_a}\eta\wedge(\dd\eta)^2
  &=(2\pi)^2\sum_{L\in\cD_a}\int_L\eta\;\frac{(Y\hook\eta|_L)^2}{\epsilon_b\epsilon_c} \,.
  \label{eq:facet7}
\end{align}
In~\eqref{eq:edge7}, $c,c'$ label the two vertices of the edge, and the determinant is
the order of the lens space $\cD_{ab}$.

\subsubsection{Sasaki--Einstein seven-manifolds}
\label{sec:SE7}

The discussion for $M_7=\mathrm{SE}_7$ a Sasaki--Einstein seven-manifold is a direct extension of the five-dimensional one simply adding a complex dimension.
Again, the polytope is compact and we label the faces $\cS_I$ by the outward normals
$v_I$, $I=1,\dots,d$. We pick a basis such that
$(v_I)_1=1$ and $\xi=\sum_{i=1}^4 b_i\partial_{\phi_i}$ has $b_1=4$.  
The Reeb vector and contact form $\eta$ are normalized as in the five-dimensional case 
\begin{equation}
    \xi\hook\eta=1\,, \qquad \ell_\xi^{IJK}=\int_{L_{IJK}}\eta =\frac{2\pi}{(\xi,v_I,v_J,v_K)}\,,
\end{equation}
such that
\begin{equation}\label{eq:SE7EL3cycle}
    \Vol(\Sigma_{IJ})=\frac{1}{2}\int_{\Sigma_{IJ}}\eta\wedge\dd\eta=2\pi^2 \bigg| \frac{(v_I,v_J,v_K,v_{K'})}{(\xi,v_I,v_J,v_K)(\xi,v_I,v_J,v_{K'})} \bigg| \,,
\end{equation}
and similarly the volumes
\begin{equation}
  \Vol(\cS_I)=\frac18\int_{\cS_I}\eta\wedge(\dd\eta)^2 \,, \qquad
  \Vol({\rm SE}_7)=\frac1{48}\int_{{\rm SE}_7}\eta\wedge(\dd\eta)^3\,,
\end{equation}
can again be evaluated using the localization formulae above.

Similarly to the five-dimensional discussion, 
one can uplift minimal $\mathcal{N}=2$ $4d$ gauged supergravity (living for instance on the geometries discussed in section \ref{sec:4d}) to M-theory on an SE$_7$ manifold. The field theory dual is now a three-dimensional quiver theory whose properties are partially dictated by the geometry of the internal space. In particular,
we define the gravitational R-charges $R_I$ and the free energy of the dual field theory on $S^3$ \cite{Herzog:2010hf}
\begin{equation}\label{eq:RchargesSE7}
  R_I=\frac{\pi}{6}\frac{\Vol(\cS_I)}{\Vol({\rm SE}_7)},\qquad
  \sum_IR_I=2,\qquad
  F_{S^3}=\sqrt{\frac{2\pi^6}{27\,\Vol({\rm SE}_7)}}\;N^{3/2} .
\end{equation}
At leading order in $N$, an M5-brane wrapped on the supersymmetric five-cycle $ \mathcal S_I$ gives a state of conformal dimension $NR_I$ \cite{Benishti:2010jn}.
We now turn to two examples of geometry relevant in holography. 

\begin{figure}[t]
\centering
\begin{tikzpicture}[
  x=1cm, y=1cm,
  edge/.style={draw=black, line width=0.55pt, line join=round},
  normal/.style={edge, ->, >=stealth},
  marked edge/.style={draw=black, line width=1.05pt},
  facet label/.style={inner sep=1pt},
  vector label/.style={inner sep=0pt},
  cycle label/.style={inner sep=0pt},
  every node/.style={font=\small}
]

\begin{scope}[shift={(-3.15,0)}]
  \coordinate (p0) at (-0.642,1.729);
  \coordinate (p1) at (-0.112,-0.557);
  \coordinate (p2) at (1.785,-0.980);
  \coordinate (p3) at (-1.785,-1.729);
  \fill[white] (p3) -- (p2) -- (p1) -- cycle;
  \fill[white] (p3) -- (p1) -- (p0) -- cycle;
  \fill[white] (p1) -- (p2) -- (p0) -- cycle;
  \draw[edge] (p0) -- (p1);
  \draw[edge] (p0) -- (p2);
  \draw[edge] (p0) -- (p3);
  \draw[edge] (p1) -- (p2);
  \draw[edge] (p1) -- (p3);
  \draw[edge] (p2) -- (p3);
  \draw[marked edge] (p0) -- (p2);
  \fill[black] (p0) circle[radius=1.4pt];
  \fill[black] (p1) circle[radius=1.4pt];
  \fill[black] (p2) circle[radius=1.4pt];
  \fill[black] (p3) circle[radius=1.8pt];
  \draw[normal] (-0.037,-1.089) -- (0.071,-1.595);
  \node[facet label] at (-0.088,-0.854) {\(\mathcal S_1\)};
  \node[vector label] at (0.117,-1.810) {\(v_1\)};
  \draw[normal] (-0.846,1.111) -- (-1.011,1.487);
  \node[vector label] at (-1.099,1.688) {\(v_2\)};
  \draw[normal] (-0.846,-0.186) -- (-1.475,0.004);
  \node[facet label] at (-0.617,-0.255) {\(\mathcal S_3\)};
  \node[vector label] at (-1.686,0.068) {\(v_3\)};
  \draw[normal] (0.344,0.064) -- (0.824,0.468);
  \node[facet label] at (0.160,-0.091) {\(\mathcal S_4\)};
  \node[vector label] at (0.992,0.609) {\(v_4\)};
  \node[cycle label] at (0.22,1.272) {\(\Sigma_{24}\)};
  \node[cycle label] at (-2.065,-2.000) {\(L_{123}\)};
\end{scope}

\begin{scope}[shift={(3.15,0)}]
  \coordinate (p1) at (0.300,1.741);
  \coordinate (p2) at (-1.498,-0.717);
  \coordinate (p3) at (-1.498,1.058);
  \coordinate (p4) at (1.498,-1.058);
  \coordinate (p5) at (1.498,0.717);
  \coordinate (p6) at (-0.300,-1.741);
  \coordinate (p7) at (-0.300,0.034);
  \fill[white] (p7) -- (p5) -- (p1) -- (p3) -- cycle;
  \fill[white] (p2) -- (p6) -- (p7) -- (p3) -- cycle;
  \fill[white] (p6) -- (p4) -- (p5) -- (p7) -- cycle;
  \draw[edge] (p1) -- (p3);
  \draw[edge] (p1) -- (p5);
  \draw[edge] (p2) -- (p3);
  \draw[edge] (p2) -- (p6);
  \draw[edge] (p3) -- (p7);
  \draw[edge] (p4) -- (p5);
  \draw[edge] (p4) -- (p6);
  \draw[edge] (p5) -- (p7);
  \draw[edge] (p6) -- (p7);
  \draw[marked edge] (p4) -- (p5);
  \fill[black] (p1) circle[radius=1.4pt];
  \fill[black] (p2) circle[radius=1.4pt];
  \fill[black] (p3) circle[radius=1.8pt];
  \fill[black] (p4) circle[radius=1.4pt];
  \fill[black] (p5) circle[radius=1.4pt];
  \fill[black] (p6) circle[radius=1.4pt];
  \fill[black] (p7) circle[radius=1.4pt];
  \draw[normal] (-0.000,0.888) -- (-0.000,1.877);
  \node[facet label] at (-0.000,0.648) {\(\mathcal S_1\)};
  \node[vector label] at (-0.000,2.097) {\(v_1\)};
  \draw[normal] (-0.899,-0.341) -- (-1.731,-0.658);
  \node[facet label] at (-0.674,-0.256) {\(\mathcal S_2\)};
  \node[vector label] at (-1.937,-0.736) {\(v_2\)};
  \draw[normal] (1.498,0.569) -- (1.881,0.715);
  \node[vector label] at (2.087,0.793) {\(v_3\)};
  \draw[normal] (-0.000,-1.627) -- (-0.000,-2.037);
  \node[vector label] at (-0.000,-2.257) {\(v_4\)};
  \draw[normal] (0.599,-0.512) -- (1.508,-1.289);
  \node[facet label] at (0.417,-0.356) {\(\mathcal S_5\)};
  \node[vector label] at (1.675,-1.432) {\(v_5\)};
  \draw[normal] (-1.318,1.126) -- (-1.630,1.393);
  \node[vector label] at (-1.797,1.536) {\(v_6\)};
  \node[cycle label] at (1.9,-0.171) {\(\Sigma_{35}\)};
  \node[cycle label] at (-1.978,1.178) {\(L_{126}\)};
\end{scope}

\node at (-3.15,-2.87) {(a) $S^7$};
\node at (3.15,-2.87) {(b) $Q^{1,1,1}$};
\end{tikzpicture}
\caption{Toric polytopes of $S^7$ and $Q^{1,1,1}$.
The facet $I$ labels by the outward normal vector $v_I$ lifts to the five-cycle $\mathcal S_I$, an edge lifts to the
three-cycle $\Sigma_{IJ}=\mathcal S_I\cap\mathcal S_J$, and a vertex lifts
to the circle  (leaf) $L_{IJK}=\mathcal S_I\cap\mathcal S_J\cap\mathcal S_K$.
}
\label{fig:toric-se7}
\end{figure}
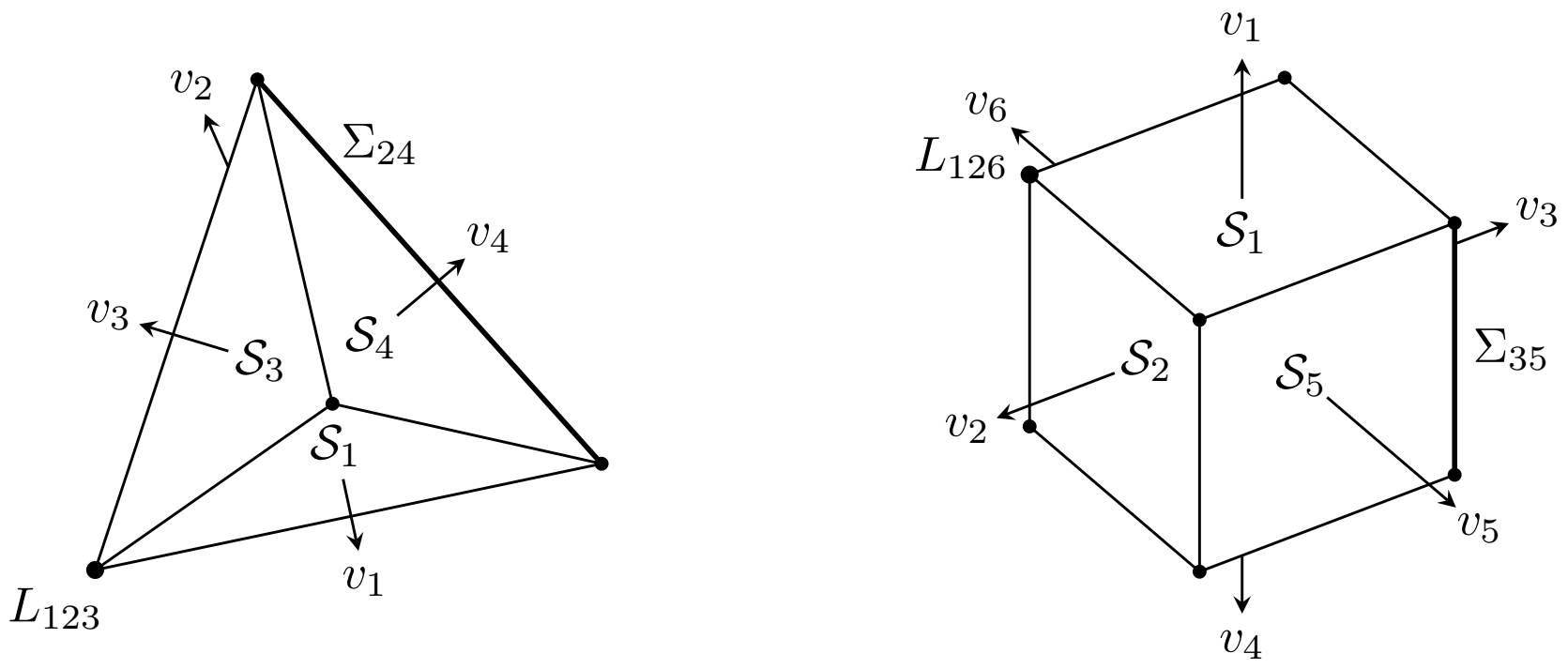

\paragraph{$S^7$.}
First, the simplest example of an SE$_7$ is the seven-sphere $S^7$, for which the toric vectors are 
\begin{equation}
    v_1=(1,0,0,0)\,,\quad v_2=(1,1,0,0)\,, \quad v_3=(1,0,1,0)\,, \quad v_4=(1,0,0,1) \, .
\end{equation}
Then the on-shell Reeb vector is simply
\begin{equation}
    \xi=(4,1,1,1)\,,
\end{equation}
such that the volume integrals reduce to 
\begin{equation}
    \ell_\xi^{IJK}=2\pi \,, \quad \Vol(\Sigma_{IJ})=2\pi^2  \,, \quad \Vol(\cS_I)=\pi^3 \,, \quad \Vol(S^7)=\frac{\pi^4}{3}\,, 
\end{equation}
for all $I=1,2,3,4$. 
Note that the topology of the various cycles are simply $S^1$, $S^3$ and $S^5$, and the volumes are simply those of odd-dimensional spheres.
The dual field theory is ABJM at level $k=1$ (we explain below how to include $k>1$). The on-shell R-charges and free energy are simply 
\begin{equation}
    R_I=\frac{1}{2}\,,  \qquad F_{S^3}=\frac{\sqrt{2}\pi N^{3/2}}{3}\,.
\end{equation}

\paragraph{$Q^{1,1,1}$.}
Second, we describe the geometry of $Q^{1,1,1}$. The toric vectors are 
\begin{align}
    &v_1=(1,0,0,0)\,, \quad v_2=(1,0,0,1)\,, \quad v_3=(1,0,1,0)\,, \nn \\ &v_4=(1,0,1,1)\,, \quad v_5=(1,1,1,1)\,, \quad v_6=(1,-1,0,0) \, .
\end{align}
Then the on-shell Reeb vector is simply
\begin{equation}
    \xi=(4,0,2,2)\,,
\end{equation}
such that the various volume integrals give for all $I=1,\dots,6$
\begin{equation}
    \ell_\xi^{IJK}=\pi \,, \quad \Vol(\Sigma_{IJ})=\frac{\pi^2}{2}  \,, \quad \Vol(\cS_I)=\frac{\pi^3}{4} \,, \qquad \Vol(Q^{1,1,1})=\frac{\pi^4}{8}\,. 
\end{equation}
The dual three-dimensional $\mathcal N=2$ SCFT admits a description
as flavoured ABJM \cite{Benini:2009qs}. Its on-shell R-charges and sphere free energy are 
\begin{equation}
    R_I=\frac{1}{3}\,, \qquad F_{S^3}=\frac{4\sqrt{3}\pi N^{3/2}}{9}\,.
\end{equation}

We conclude this section by explaining how the expressions above transform to accommodate a quotient by $\Z_k$.
Consider a quotient by a cyclic subgroup
$\Gamma=\mathbb Z_k\subset U(1)^4$ that preserves $\xi$, $\eta$ and
the Killing spinor. For a torus-invariant cycle $D\subset {\rm SE}_7$, let
$K_D\subset\Gamma$ be the subgroup that fixes $D$ pointwise. The action
on $D$ has effective order $k/|K_D|$, so the volume of the quotient
cycle with the induced metric is
\begin{equation}
  \Vol(D/\Gamma)
  = \frac{|K_D|}{k}\,\Vol(D).
\end{equation}
The same factor applies to the contact integrals on $D$, including
the lengths of the leaves. Thus a cycle on which $\Gamma$
acts effectively has its volume divided by $k$, while a pointwise
fixed cycle retains its original volume.

For the quotient $S^7/\mathbb Z_k$ corresponding to ABJM at level $k$, the action is effective on
the ambient space and on each of the cycles considered above.  The
volumes therefore all scale by $1/k$, so the ratios defining
$R_I$ are unchanged and $F_{S^3}$ is multiplied by $\sqrt{k}$
\begin{equation}
  \text{ABJM:}\qquad F_{S^3}=\frac{\pi\sqrt{2k}}{3}\,N^{3/2}\,.
\end{equation}


\section{Details of the STU derivations}\label{app:STUprobes}

In this appendix we will present the more technical aspects for deriving the probe brane actions in equations  \eqref{eq:STU1+3} and \eqref{eq:STU3+1}. 

\subsection{STU model}
\label{subsec:5d_STU}

We consider the five-dimensional gauged STU model, whose bosonic sector contains the metric, three Abelian gauge fields $A^I$ and three constrained scalars $X^I$, both labelled by $I,J,K \in \{1,2,3\}$. The action can be written as
\begin{align}
    S = \frac{1}{16\pi G_5}\int \bigg[ & (R-2 \mathcal{V}) \vol -Q_{IJ} \, *_5 \dd X^{I}\wedge \dd X^{J}\nonumber\\
    &-Q_{IJ} \, *_5 F^{I}\wedge F^{J}-\frac{1}{6}C_{IJK}F^{I}\wedge F^{J} \wedge A^{K}\bigg]\, .
\end{align}
The Chern--Simons term is determined by the constant symmetric tensor $C_{IJK}$ which is given by 
\begin{equation}
    C_{IJK}=C^{IJK}=|\epsilon_{IJK}|\,.
\end{equation}
The scalars $X^I$ are constrained to satisfy 
\begin{equation}
    X^I X_I=1\, ,\qquad X_{I}\equiv \frac{1}{6}C_{IJK}X^{J}X^{K}\, ,
\end{equation}
which implies $X^1 X^2 X^3=1$. 
The kinetic terms are specified by the matrix $Q_{IJ}$, which is defined by
\begin{equation}
    Q_{IJ}=\frac{9}{2} X_I X_J -\frac{1}{2}C_{IJK}X^{K}\, .
\end{equation}
The potential takes the form
\begin{equation}
    \mathcal{V}=-27 \, C^{IJK}\zeta_I \zeta_J X_K\, ,
\end{equation}
with the $\zeta_I=\tfrac{1}{3}$ the Fayet--Iliopoulos parameters. 
The equations of motion following from the action are
\begin{align}
0 &= R_{mn} + \frac{4}{3}g_{mn}\sum_{I=1}^3\frac{1}{X^I} - \frac{1}{2}\sum_{I=1}^3(X^I)^{-2} \partial_m X^I\partial_n X^I \nonumber\\
&  -\frac{1}{2}\sum_{I=1}^3(X^I)^{-2} \left( F^I_{mr}\tensor{F}{^I_{n}^r} -\frac{1}{6}g_{mn}F^I_{rs}F^{Irs} \right)  \, , \nonumber \\
0 &= \dd\left[(X^I)^{-2}*_5 F^I\right]+\frac{1}{2} C_{IJK}F^J\wedge F^K \, , \nonumber \\
0 &= \mathcal{E}^I-\frac{1}{3} \sum_{J=1}^{3}\mathcal{E}^J \, , 
\end{align}
where
\begin{equation}
   \mathcal{E}^I \equiv \dd *_5 \dd \log X^I +(X^I)^{-2} F^I \wedge *_5 F^I -4 (X^{I})^{-1} \vol 
\end{equation}
is used to write the scalar equations of motion.
This theory admits a vacuum AdS$_5$ solution with unit radius and $X^I \equiv 1$ for all $I$.

A solution preserves supersymmetry provided it admits a Dirac spinor $\epsilon$ satisfying the following differential and algebraic equations
\begin{align}
\label{eq:KSE}
 0={}&
 \bigg[
 \nabla_m+\frac{3\ii}{2}\zeta_I A^I_m
 -\frac{1}{2} \zeta_I X^I\gamma_m
 +\frac{\ii}{8}X_I F^I_{nr}
 \left(\gamma_m{}^{nr}
 -4\delta_m^n\gamma^r\right)
 \bigg]\epsilon \, ,
 \nn \\[2mm]
 0={}&
 \bigg[
 \frac{3}{4}\gamma^m\partial_m X_I
 +\ii\left(\frac14Q_{IJ}-\frac38X_I X_J\right)
 F^J_{mn}\gamma^{mn}
 +\frac32\left(X_I \zeta_JX^J-\zeta_I\right)
 \bigg]\epsilon \, .
\end{align}
In order to study the implications of supersymmetry, it is useful to consider the bilinears \eqref{eq:app_5d_Bilinears}, together with $\omega \equiv \overline{\epsilon^c}\gamma_{(2)}\epsilon$.
The algebraic conditions \eqref{eq:app_5d_BilinearEqs_Algebraic} remain, in addition to
\begin{equation}
    V \hook \omega = 0 \, , \qquad V \hook *_5 \omega = f \, \omega \, , 
\end{equation}
and the differential conditions \eqref{eq:app_5d_BilinearEqs} become 
\begin{align}\label{eq:STUtorsion}
    &\dd(f X^I) = V\hook F^I \, , \nn \\
    &\dd V^\flat = 2\zeta_I X^I\mathcal{X} -X_I\,V\hook*_5 F^I + 2f X_I F^I \, , \nn \\
    &\rd \mathcal{X} = 0 \, , \nn \\
    &\dd\omega =3\ii \left(\frac{1}{f}\zeta_I X^I V^{\flat}- \zeta_IA^I\right)\wedge\omega \, , \nn \\
    &\mathcal{L}_V X^I = 0 \, .
\end{align}
We see that $V$ is a Killing vector and defines a symmetry of the entire solution. Again it is timelike when $f\neq 0$ and null when the scalar $f$ vanishes identically.

As for the minimal case, we can complete the gauge field curvature to an equivariantly closed polyform
\begin{equation}
    \Phi^{I}=F^I+f \, X^I\, ,
\end{equation}
and working in a gauge where $\cL_VA^I=0$, we can define patchwise constants
\begin{equation}\label{eq:patchwiseconstantsSTU}
    \alpha^I \equiv V\hook A^I+f X^I\, .
\end{equation}
Restricting to the subclass of timelike supersymmetric solutions, we also define the triplet of one-forms $\sigma^I$ as
\begin{equation}
    \sigma^{I}=A^I +f X^I \sigma_0\,,\qquad V\hook \sigma^I=\alpha^I\, ,
\end{equation}
where $\sigma_0 \equiv - f^{-2}V^\flat$ as in \eqref{eq:5d_app_Def_sigma0}.
These one-forms play a central role in the localization in section \ref{sec:STUintegrals}. 
We also note that in the $\cL_VA=0$ gauge, the Killing spinor is charged and it satisfies
\begin{equation}\label{eq:STUspinorcharge}
\mathcal{L}_{V}\epsilon=-\frac{\ii}{2}(\alpha_{1}+\alpha_2+\alpha_3)\epsilon\, .
\end{equation}


\subsection{Killing spinors in \texorpdfstring{$10d$}{10d}}\label{app:STU10dspinors}

In addition to the bosonic fields we need to give the uplift of the five-dimensional Killing spinor. This entails computing the Killing spinor on the $S^5$ in the warped metric. Since a frame rotation leads to a rotation of the spinor it is useful to pick a frame on the warped $S^5$ in which the spinor is as simple as possible. Let us first consider the round $S^5$ and introduce the following frame on $\mathbb{C}^3$
\begin{equation}\label{eq:cEround}
    \cE^{r_I}_{(0)}=\dd \mu_I\, ,\qquad \cE^{\varphi_I}_{(0)}=\mu_I \dd \varphi_I\, .
\end{equation}
Define the unit normal $\boldsymbol{\mu}=(\mu_1,\mu_2,\mu_3)$ which gives
\begin{equation}
    \sum_{I=1}^{3}\mu_I \cE^{r_I}_{(0)}=\dd \sum_{I=1}^{3} \mu_I^2 =0\, ,
\end{equation}
where the last equality follows upon pulling back to the five-sphere. Now, choose an oriented orthonormal completion of this normal such that
\begin{equation}\label{eq:round-normal-completion}
     p_I^{(a)}\mu_I=0,\qquad p_I^{(a)}p_I^{(b)}=\delta^{ab},\qquad \epsilon_{IJK}p_I^{(1)}p_J^{(2)}\mu_K=1\, .
 \end{equation}
For example, on a patch with $\mu_1^2+\mu_2^2\neq0$, one may take 
\begin{align} \label{eq:explicit-round-normal-completion}
 \boldsymbol{p}^{(1)}&=\frac{1}{\sqrt{\mu_1^2+\mu_2^2}}\Big(-\mu_2,\mu_1,0\Big)\, ,\nonumber\\
 \boldsymbol{p}^{(2)}&=\frac{1}{\sqrt{\mu_1^2+\mu_2^2}}\Big(-\mu_1\mu_3,-\mu_2\mu_3,\mu_1^2+\mu_2^2\Big)\, .
\end{align}
This allows us to define a canonical tangent frame on the round $S^5$ as
\begin{align}
    e^6&= p_I^{(1)} \cE^{r_I}_{(0)}\, ,\quad e^7= p_I^{(2)} \cE^{r_I}_{(0)}\, ,\nonumber\\
    e^{8}&=p_I^{(1)} \cE^{\varphi_I}_{(0)}\, ,\quad e^9= p_I^{(2)} \cE^{\varphi_I}_{(0)}\, , \nonumber\\
    e^{10}&=\mu_I \cE^{\varphi_I}_{(0)}\, .
\end{align}
The frame inherits a complex structure $j$ from $\mathbb{C}^3$ such that $j\cdot e^6=e^8$, $j\cdot e^7=e^9$ and $e^{10}=j\cdot e^{\perp}$ where $e^{\perp}$ is the discarded radial leg which vanishes on the $S^5$. 
The utility of this frame is that the Killing spinor satisfying
\begin{equation}
    \nabla_{\mu}^{(S^5)}\chi=\frac{\ii}{2}\rho_{\mu}\chi\, ,
\end{equation} 
with equal charge under each of the U$(1)$'s is given by
\begin{equation}\label{eq:chispinS5}
    \chi=\me^{\tfrac{\ii}{2}(\varphi_1+\varphi_2+\varphi_3)}\chi_0\, ,\qquad \rho_{68}\chi_0=\rho_{79}\chi_0=\ii \chi_0\, ,
\end{equation}
with $\chi_0$ a constant spinor. Normalising $\chi_0$ such that  $\overline{\chi}\chi=1$ we find that the bilinears are given by:
\begin{align}\label{eq:S5bilinears}
  &\eta=\overline{\chi}\rho_{(1)}\chi= e^{10}\, ,\nn \\ &J=-\ii \overline{\chi}\rho_{(2)}\chi= e^{6}\wedge e^{8}+e^{7}\wedge e^{9}\, ,\nn \\
    &\Omega=\overline{\chi}^c \rho_{(2)}\chi=\me^{\ii (\varphi_1+\varphi_2+\varphi_3)}(e^6+\ii e^8)\wedge (e^7 +\ii e^9)\, .
\end{align}
It follows that the Reeb vector field $\xi=\eta^{\sharp}$ is given by
\begin{equation}
    \xi =\sum_{I=1}^{3}\partial_{\varphi_I}\, .
\end{equation}

This all holds for the round five-sphere however we want to extend to the five-sphere in the uplift which is squashed by the scalars $X^I$. The goal is to work in a frame which satisfies the same conditions as the previous frame however this requires a more sophisticated frame in this case. First, introduce the analogue of the round canonical frame in equation \eqref{eq:cEround} to the squashed sphere
\begin{equation}
    \cE^{r_I}=\hat\Delta^{-1/4}\frac{\dd \mu_I}{\sqrt{X^I}}\, ,\qquad \cE^{\varphi_I}=\hat\Delta^{-1/4}\frac{\mu_I}{\sqrt{X^I}}\cD \varphi_I\, .
\end{equation}
 One now introduces the unit normal 
\begin{equation}
    n_I=\frac{\sqrt{X^{I}}\mu_I}{\sqrt{\hat\Delta}}\, ,
\end{equation}
such that 
\begin{equation}
    \sum_{I=1}^{3} n_I \cE^{r_I}=0\, ,
\end{equation}
and defines the constraint on the radial vielbein. With this unit normal, $\boldsymbol{n}$ and the unit vector $\boldsymbol{\mu}$ we may construct the following SO(3) rotation 
\begin{equation}
    \lambda= \boldsymbol{1} +\boldsymbol{n}\boldsymbol{\mu}^{\mathrm{T}} -\boldsymbol{\mu}\boldsymbol{n}^{\mathrm{T}} +\frac{1}{1+\boldsymbol{\mu}^{\mathrm{T}} \boldsymbol{n}}\Big(\boldsymbol{n}\boldsymbol{\mu}^{\mathrm{T}} -\boldsymbol{\mu}\boldsymbol{n}^{\mathrm{T}} \Big)^2\, ,
\end{equation}
which satisfies
\begin{equation}
    \lambda \boldsymbol{\mu}=\boldsymbol{n}\, .
\end{equation}
Using $\lambda$ we may further rotate the basis $\cE$ as
\begin{equation}
    \widehat{\cE}^{r_I}=(\lambda^{-1})_I{}^J{\cE}^{r_J},
 \qquad
 \widehat{\cE}^{\varphi_I}
 =(\lambda^{-1})_I{}^J{\cE}^{\varphi_J}\, .
\end{equation}
The canonical tangent frame is then
\begin{align}
    e^6&= p_I^{(1)} \widehat{\cE}^{r_I}\, ,\quad e^7= p_I^{(2)} \widehat{\cE}^{r_I}\, ,\nonumber\\
    e^{8}&=p_I^{(1)} \widehat{\cE}^{\varphi_I}\, ,\quad e^9= p_I^{(2)} \widehat{\cE}^{\varphi_I}\, ,\\
    e^{10}&=\mu_I \widehat{\cE}^{\varphi_I}\, .
\end{align}
Observe that this final SO(6) rotation is required to preserve the canonical complex structure on $\mathbb{C}^3$. With this somewhat obscure looking choice\footnote{Rather than rotating the vielbein extensively one could have instead rotated the spinor. We found this more inconvenient for working out the bilinears and used this rotation of the frame instead.} the spinor required for the uplift is precisely the spinor for the round $S^5$ in equation \eqref{eq:chispinS5}. This has the obvious benefit that the bilinears constructed using this spinor have the exact same form as those in \eqref{eq:S5bilinears} in terms of the vielbein. It follows that
\begin{equation}
    \eta_A= \hat\Delta^{-3/4} \sum_{I=1}^{3} \mu_I^2 \cD \varphi_I\,, 
\end{equation}
with dual vector (in the warped $S^5$)
\begin{equation}
    \xi =\eta^{\sharp}_A=\hat\Delta^{-1/4} \sum_{I=1}^{3} X^{I} \partial_{\varphi_I}\, .
\end{equation}
For later it is convenient to also define 
\begin{equation}\label{eq:reebroundS5}
    {\eta}=\sum_{I=1}^{3}\mu_I^2 \dd \varphi_I\, ,
\end{equation}
which is the one-form dual to the Reeb vector in the round $S^5$. 
Furthermore the two-form bilinear takes the simple form
\begin{equation}
    J= \hat\Delta^{-1/2} \sum_{I=1}^{3} \frac{\mu_I}{X^I} \dd \mu_I\wedge \cD \varphi_I\, .
\end{equation}
Finally we can write the ten-dimensional spinor as 
\begin{equation}
    \varepsilon=\varepsilon_1+\ii \varepsilon_2=\hat \Delta^{1/8}\epsilon \otimes \chi \otimes \Theta\, ,
\end{equation}
with $\Theta=(1,0)$ required for the spinor dimension to be correct and the spinor to have the correct chirality.

\subsection{Probe brane action}
\label{app:STUcalib}

\subsubsection{Spinor bilinears}

We  first need to compute the various spinor bilinears. First consider the two one-form spinor bilinears:
\begin{equation}
    K=\frac{1}{2}\Big(\overline{\varepsilon_1}\Gamma_{(1)}\varepsilon_1+\overline{\varepsilon_2}\Gamma_{(1)}\varepsilon_2\Big)\, ,\qquad \widetilde{K}=\frac{1}{2}\Big(\overline{\varepsilon_1}\Gamma_{(1)}\varepsilon_1-\overline{\varepsilon_2}\Gamma_{(1)}\varepsilon_2\Big)\, ,
\end{equation}
where the dual vector of $K$ is a Killing vector for the full ten-dimensional solution. 
Let $K_i=\tfrac{1}{2}\overline{\varepsilon_i}\Gamma_{(1)}\varepsilon_i$, then explicit computation shows that
\begin{align}
    K_i^{\flat}
    &=\frac{\hat\Delta^{1/4}}{4}\Big(\overline{\chi}\chi \, \overline{\epsilon}\gamma_{a}\epsilon \, e^a+\ii \overline{\epsilon}\epsilon \, \overline{\chi}\rho_{\alpha}\chi \, e^{\alpha+5}\Big)\nn \\
    &=\frac{1}{4}\Big(\hat\Delta^{1/2} V^{\flat}+ f \hat\Delta^{-1/2}\sum_{I=1}^{3} \mu_I^2 \, \D\varphi_I\Big)\, .
\end{align}
In particular it follows that the two one-form bilinears are given by
\begin{equation}
    K^{\flat}=\frac{1}{2}\Big(\hat\Delta^{1/2} V^{\flat}+ f \hat\Delta^{-1/2}\sum_{I=1}^{3} \mu_I^2 \, \D\varphi_I\Big)\, ,\qquad \widetilde{K}=0\, .
\end{equation}
Using \eqref{eq:patchwiseconstantsSTU} the Killing vector is found to be
\begin{equation}
    K=\frac{1}{2}\bigg(V+ \sum_{I=1}^{3} \alpha^{I} \partial_{\varphi_I}\bigg)\, ,
\end{equation}
and in particular the ten-dimensional Killing spinor is uncharged under $K$ as required, which follows upon application of \eqref{eq:STUspinorcharge} and \eqref{eq:chispinS5}.

Next consider the spinor bilinear
\begin{equation}
    \Phi_3=-\overline{\varepsilon_1}~\Gamma_{(3)}\varepsilon_2\, . 
\end{equation}
Explicit computation gives
\begin{align}
        \Phi_3&=-\frac{\hat\Delta^{1/4}}{2\ii }\Big[\overline{\epsilon}\gamma_{(3)}\epsilon +\ii \overline{\epsilon}\gamma_{(2)}\epsilon \wedge \overline{\chi}\rho_{(1)}\chi +\overline{\epsilon}\gamma_{(1)}\epsilon \wedge \overline {\chi}\rho_{(2)}\chi +\ii \overline{\epsilon}\epsilon \overline{\chi}\rho_{(3)}\chi\Big] \nn\\
        &=\frac{1}{2}\Big[\frac{\hat\Delta}{f} V^{\flat}\wedge \cX +\hat\Delta^{3/4} \eta_A\wedge \cX -\hat\Delta^{1/2} V^{\flat}\wedge J -\hat\Delta^{1/4}f \eta_A \wedge J \Big]\nn\\
        &=\frac{\hat\Delta^{1/4}}{2}\bigg(\frac{\hat\Delta^{1/4}}{f} V^{\flat}+\eta_A \bigg)\wedge \Big(\hat\Delta^{1/2} \cX -f J\Big)\,,
\end{align}
which is a globally well defined three-form. 

\subsubsection{Patches and potentials}\label{sec:patchandpot}

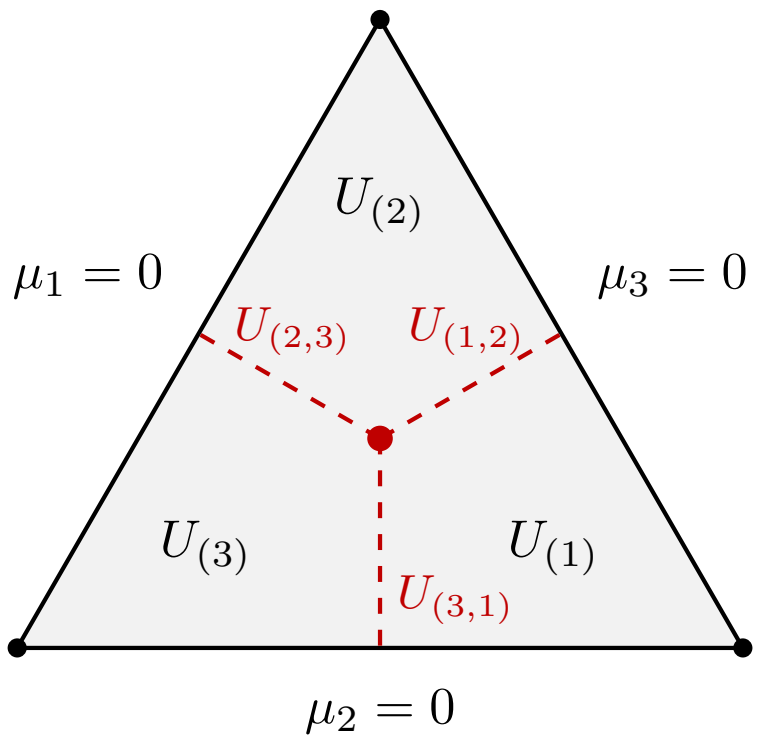
\begin{figure}[t]
\centering
\begin{tikzpicture}[
  every node/.style={font=\small},
  edge/.style={black,thick},
  iface/.style={red!75!black,thick,dashed},
  iflabel/.style={font=\footnotesize,text=red!75!black,inner sep=3pt},
  junction/.style={circle,fill=red!75!black,inner sep=1.7pt},
]
  \coordinate (A) at (0,0);
  \coordinate (B) at (4.8,0);
  \coordinate (C) at (2.4,{2.4*sqrt(3)});
  \coordinate (O) at (2.4,{0.8*sqrt(3)});
  \coordinate (M31) at ($(A)!0.5!(B)$);
  \coordinate (M12) at ($(B)!0.5!(C)$);
  \coordinate (M23) at ($(C)!0.5!(A)$);

  \fill[gray!10] (A) -- (B) -- (C) -- cycle;
  \draw[edge] (A) -- (B) -- (C) -- cycle;
  \foreach \vertex in {A,B,C}
  \fill[black] (\vertex) circle[radius=1.8pt];
  \draw[iface] (O) -- (M31);
  \draw[iface] (O) -- (M12);
  \draw[iface] (O) -- (M23);
  \node[junction] at (O) {};

  \node[below=4pt] at (M31) {$\mu_2=0$};
  \node[above right=4pt] at (M12) {$\mu_3=0$};
  \node[above left=4pt] at (M23) {$\mu_1=0$};

  \node at (3.55,.66) {$U_{(1)}$};
  \node at (2.4,2.93) {$U_{(2)}$};
  \node at (1.25,.66) {$U_{(3)}$};

  \node[iflabel,right] at ($(O)!0.77!(M31)$) {$U_{(3,1)}$};
  \node[iflabel,above=3pt] at ($(O)!0.48!(M12)$) {$U_{(1,2)}$};
  \node[iflabel,above=3pt] at ($(O)!0.48!(M23)$) {$U_{(2,3)}$};
\end{tikzpicture}
\caption{Gauge patches on $S^5$ shown on the orbit space $S^5/U(1)^3$.
Each edge is the locus $\mu_I=0$, which the patch $U_{(I)}$ avoids.
The red dashed interfaces $U_{(I,J)}$ meet at the central dot.}
\label{fig:S5patches}
\end{figure}

To define the brane action we need to provide a potential for the self-dual five-form $\cF$. This is of course gauge dependent and so we need to be careful where it is well-defined. Consider introducing U$(1)^3$ invariant patches on the five-sphere which have null measure on their overlaps, see figure \ref{fig:S5patches}. Their intersection is called an interface. Let the patch $U_{(I)}$ intersect the loci $\mu_{I+1}=0$ and $\mu_{I+2}=0$ (defined cyclically) but not $\mu_I=0$. Let $U_{(I,J)}$ denote the four-dimensional interface such that $\partial U_{(I)}=U_{(I,I+1)}-U_{(I-1,I)}$.

From \cite{Page:2002xz} one can read off the patchwise dependent potential. On the patch $U_1$, that is $\mu_1\neq0$, we have that the potential is given by:
\begin{align}
\cC^{(1)}&=
 \frac{1}{2}\sum_{I=1}^{3}\mu_I^2
 \left[
   (X^I)^{-1}*_5\dd X^I
   -(X^I)^{-2}\cD\varphi_I\wedge*_5 F^I
 \right]
-\frac{1}{2} C_{1 JK}\mu_J^2\,
  \cD\varphi_1\wedge\cD\varphi_J\wedge F^K\nonumber\\
 & -\frac{\epsilon_{1 JK}
  X^J\mu_J^2\,\dd(\mu_K^2)
 }{2\hat\Delta}
 \wedge\cD\varphi_1\wedge\cD\varphi_2
 \wedge\cD\varphi_3- \frac{1}{4} C_{1 J K} \cD \varphi_1\wedge A^J\wedge F^K +\Xi_4\, ,\label{eq:C4STU}
\end{align}
where $\Xi_4$ is a local four-form on the five-dimensional spacetime
satisfying
\begin{equation}
\dd \Xi_4=
 -\frac43\sum_{I=1}^{3}(X^I)^{-1}\vol_5
 -\frac16\sum_{I=1}^{3}(X^I)^{-2}
       F^I\wedge*_5 F^I \, .
\end{equation}
The expressions on the other patches follow by cyclic permutation of the $(1,2,3)$ indices. Note that the first term in \eqref{eq:C4STU} and $\Xi_4$ are universal to all patches whilst the remaining terms depend on the chosen patch. 


\subsubsection{Calibration condition}

We can now use that the probe brane action is 
\begin{equation}
    S_{\mathrm{D3}}=-\mu_\mathrm{D3}\int_\Sigma \Big[\sqrt{-\det(g|_\Sigma+\hat{\mathcal{F}})}\dd^{4}\xi- \cC\Big]\, ,
\end{equation}
where $\hat{\mathcal{F}}$ is the gauge invariant two-form on the brane worldvolume, which will be set to vanish in the following.
For the brane to be supersymmetric we require that it is calibrated. From \cite{Martucci:2011dn} we have for a probe D3-brane, with worldvolume $\Sigma$ tangent to $K$, one has
\begin{equation}\label{eq:calibSTU}
     \dd X^M \wedge \Phi_3|_\Sigma= K^{M}\sqrt{-\det(g|_\Sigma)}\dd^{4}\xi\, ,
\end{equation}
where we have set the brane worldvolume two-form to 0. Let $\vartheta$ be a one-form satisfying $\vartheta(K)=1$, then we have
\begin{equation}
    S_{D3}=-T_{{\rm D}3}\int_{\Sigma}[\vartheta \wedge \Phi_3- \cC]\, .
\end{equation}
A natural choice for the one-form $\vartheta$ is $\vartheta=2\sigma_0$ defined in \eqref{eq:main_5d_sigma0}. 

The calibration condition \eqref{eq:calibSTU} is equivalent to the $\kappa$-symmetry projection $\Gamma_{\Sigma}\epsilon=-\ii \epsilon$, where $\Gamma_{\Sigma}$ is the worldvolume chirality operator of the probe brane. One of the consequences is that $K$ must be tangent to $\Sigma$. Moreover, the cycles that the brane may wrap are restricted. 
Assume that the embedded cycle preserves the full symmetries of the background. This forces us to consider only certain cycles which split as $(3+1)$ and $(1+3)$. Write $C(S^5)=\mathbb{C}^3$ and introduce local coordinates on $\mathbb{C}^3$ as $z_I=\mu_I \me^{\ii \varphi_I}$. Supersymmetric cycles on the internal space are links of a complex cone, 
\begin{equation}
    Y_{2k-1}= S^5 \cap V_{k}\, ,
\end{equation}
where $V_k\subset \mathbb{C}^3$ has complex dimension $k$. Imposing that the cycles are invariant under the full torus action we have that for complex dimension 2 the only option is
\begin{equation}
    V_{I}^{(2)}=\{ z_I=0\}\simeq \mathbb{C}^2\, ,
\end{equation}
whose link is
\begin{equation}
    \Sigma_{I}=\{z_I=0\} \cap S^5 =\{\mu_I=0\}\simeq S^3\, .
\end{equation}
For complex dimension 1 we have
\begin{equation}
    V_I^{(1)}=\{z_J=z_K=0\}\simeq \mathbb{C}\, ,
\end{equation}
and the link is then 
\begin{equation}
    L_I=\{z_J=z_K=0\}\cap S^5 =\{\mu_I=1\}\simeq S^1\, .
\end{equation}
We therefore have two cases to consider, either a $(1+3)$ split or a $(3+1)$ split. One could also consider giant gravitons defined by a holomorphic surface however these will not preserve the full toric symmetry and therefore we ignore this possibility here. 


\subsubsection{$(1+3)$ split}

Let us first consider the $(1+3)$ split.
Let the closed curve in the external spacetime directions be $\gamma$. Consider the four-cycle $W_4^{(\gamma,I)}=[\gamma\ltimes \Sigma_{I}]$. Recall that $\Sigma_{I}$, which is a squashed three-sphere, is defined by $\mu_I=0$. In the remainder of this section let $I\neq J\neq K$ hold. It follows that on $\Sigma_I$ we have $\mu_J^2+\mu_K^2=1$. Let $\eta_I$ be the contact one-form
\begin{equation}
   {\eta}_I={\eta}|_{\mu_I=0}=\mu_J^2\dd \varphi_J+\mu_K^2 \dd \varphi_K\,.
\end{equation}
This is globally well defined on $\Sigma_I$.

The DBI action is somewhat simple to compute since $\vartheta=2\sigma_0$ already supplies the spacetime leg. We have
\begin{equation}
    \vartheta \wedge \Phi_3|_{W_4^{(\gamma,I)}}=-\frac{f X^{I}}{2}\sigma_0 \wedge {\eta}_I\wedge \dd {\eta}_I \,.
\end{equation}

Next, consider the Wess--Zumino term. $\Sigma_{I}$ is covered by the two patches $U_{(J)}$ and $U_{(K)}$ of section \ref{sec:patchandpot}. However, both $\cC^{(J)}$ and $\cC^{(K)}$ vanish when pulled back to $\gamma\times \Sigma_I$. Instead the full contribution comes from the patching.  
One has
\begin{equation}
    \Big(\cC^{(J)}-\cC^{(K)}\Big)=-\frac{1}{2}F^{I}\wedge\dd \varphi_J\wedge \dd \varphi_K+...=\dd \Lambda_3^{(JK)}=\dd \Big(-\frac{1}{2}A^I \wedge \dd \varphi_J\wedge \dd\varphi_K+...\Big)\, ,
\end{equation}
with the ellipsis denoting terms that do not contribute on $\gamma\times \Sigma_I$. Since the pullbacks of the potentials vanish one has
\begin{equation}
    \int_{\gamma\times \Sigma_I}\cC =\int_{\gamma\times\Sigma_I^{(J)}}\cC^{(J)}+\int_{\gamma\times\Sigma_I^{(K)}}\cC^{(K)}+\int_{\gamma\times T^{(JK)}}\Lambda^{(JK)}\, ,
\end{equation}
where $\Sigma_{I}^{(J)}=\Sigma_I\cap U_{(J)}$, $\Sigma_{I}^{(K)}=\Sigma_I\cap U_{(K)}$ 
and $T^{(JK)}$ denotes the interface between the two patches, oriented at $T^{(JK)}=\partial\Sigma_I^{(J)}$. The full contribution comes from the interface. 

One therefore has 
\begin{equation}
   \int_{\gamma\times \Sigma_I}\cC= -\frac{1}{2}\int_{\gamma\times T^{(JK)}}A^{I}\wedge \dd\varphi_J\wedge \dd \varphi_{K}\, .
\end{equation}
Using that $\gamma\times T^{(JK)}$ is the boundary to $\gamma \times \Sigma_{I}^{(J)}$ we may complete the form into the bulk using the globally well-defined one-form $\eta_{I}$ on $\Sigma_I$ and use Stokes' theorem to find
\begin{equation}
 \int_{\gamma\times \Sigma_I}\cC=\frac{1}{2}\int_{\gamma\times \Sigma_{I}}A^{I}\wedge   {\eta}_I \wedge \dd {\eta}_I\, .
\end{equation}
Putting everything together we find that the probe brane action is given by
\begin{equation}
 S_{\mathrm{D3}}^{(1+3;\{\gamma,I\})}=\frac{T_{\rm D3}}{2}\int_{\gamma\times\Sigma_I}\sigma^I\wedge\eta_I\wedge\dd\eta_I\, .
\end{equation}

Though we have treated the potential carefully on the different patches on the five-sphere, we have not treated the gauge dependence of $\sigma^{I}$ so far. This is considered carefully in section~\ref{sec:STUintegrals}.


\subsubsection{$(3+1)$ split}
Let us now consider the $(3+1)$ split. We take $\vartheta=2\sigma_0$. Then the pullback of the DBI action to the probe brane worldvolume is
\begin{equation}
    P(\vartheta \wedge \Phi_3)=\sigma_0\wedge \cX\wedge \dd \varphi_I\, .
\end{equation}
For the Chern--Simons term we find that the term pulling back to the probe brane worldvolume is
\begin{equation}
    P\big(\cC^{(I)}\big)=-\frac{1}{2}\dd \varphi_I \wedge \Big[ (X^{I})^{-2} *_5 F^{I} +\frac{1}{2}C_{IJK}A^{J}\wedge F^{K}\Big]\, .
\end{equation}
Putting things together we have
\begin{align}
    P[\vartheta\wedge \Phi_3-\cC]&= \bigg[\sigma_0\wedge \cX -(X^{I})^{-2} *_5 F^{I} -\frac{1}{2}C_{IJK}A^{J}\wedge F^{K}\bigg]\wedge \dd \varphi_I
\end{align}
Using that the worldvolume of the probe brane is tangent to $V$ we can write 
\begin{equation}
    *_5 F^{I}=\sigma_0\wedge (V\hook *_5F^{I})\, ,
\end{equation} 
so that the pull back of the integrand reads
\begin{equation}
    P[\vartheta\wedge \Phi_3-\cC]= \bigg[\sigma_0\wedge \Big(\cX -(X^{I})^{-2}V\hook *_5 F^{I}\Big) -\frac{1}{2}C_{IJK}A^{J}\wedge F^{K}\bigg]\wedge \dd \varphi_I\,.
\end{equation}
From the supersymmetry equations we have that we may write $F^I$ as \cite{Gauntlett:2002nw,Gutowski:2005id}
\begin{equation}
    F^I=-\dd(fX^I\sigma_0)-\frac{X^I(\sum_{J\neq I} X^J)}{f}\cX+\frac{2f}{3}X^I(\dd\sigma_0)_-+\Theta^I\, ,
\end{equation}
where $(\dd \sigma_0)_-$ denotes the anti-self dual part of $\dd \sigma_0$, and the $\Theta^I$ are anti-self dual two-forms on the base perpendicular to $V$ and are constrained to satisfy $X_I \Theta^I=0$. Inserting this into the above we find that (up to a total derivative term which we drop)  the on-shell action for such a probe brane is given by
\begin{equation}
    S_{\mathrm{D3}}^{(3+1,\{I\})}=\frac{T_{\text{D3}}}{4}
    \int_{W^I} C_{IJK}~ \sigma^{J}\wedge \dd \sigma^{K}\wedge {\eta}\, ,
\end{equation}
where in the final step we have replaced $\dd \varphi_I$ with the one-form ${\eta}$ defined in \eqref{eq:reebroundS5}. 

\subsection{Localization}\label{sec:STUintegrals}

The actions naturally split into an integral over the five-sphere and an integral over the external spacetime which we can consider separately. First consider the integrals over the $S^5$. Using the results in section \ref{sec:SE5} we find the following on-shell results
\begin{equation}
    \frac{T_{\mathrm{D3}}}{2}\int_{L_I}\eta =\frac{N}{2\pi }   \, ,\qquad  \frac{T_{\mathrm{D3}}}{2}\int_{\Sigma_I}\eta \wedge \dd \eta = N \, ,
\end{equation}
where we have used that
\begin{equation}
    T_{\mathrm{D3}}=\frac{N}{2\pi^2}\, ,
\end{equation}
in the $S^5$ case.

It remains to provide formulae to evaluate the integrals over the external spacetime. These are more subtle than the ones over the $S^5$ because $\sigma^{I}$ is not a globally well-defined form, instead it undergoes gauge transformations when moving between patches. 
In the following we will consider toric saddles which allows us to write explicit formulae for these two classes of integrals. 

Consider toric saddles which are described by a toric fan, see for example figure \ref{fig:toricfan}. 
Let the fan have rays $\vv_a\in \mathbb{Z}^3$ so that the vector field $\vv^i_{a}\partial_{\psi_i}$ degenerates on the divisor $\cD_a$ defined by $\vv_a$. Order the vectors such that $\cD_{a}\cap \cD_{b}=\emptyset$ if $ b\neq a-1$ and $b \neq a+1$. The ends of the divisor are the leaves $\gamma_a=\cD_{a-1}\cap \cD_{a}$. The topology of the $\cD_a$ is determined by the determinant \cite{Colombo:2025yqy}
\begin{equation}
    p_a=\det(\vv_{a-1},\vv_a, \vv_{a+1})\, .
\end{equation}
For $p_a=0$ one has $\cD_a\cong S^1\times S^2 $ while for $|p_a|=1$ one has that $\cD_a\cong  S^3$ and is a lens space $L(|p_a|,q)$ otherwise. At each leaf one needs to introduce the patchwise constants 
\begin{equation}\label{eq:patchwiseconsts}
\alpha_{(a)}^{I}\equiv V\hook \sigma^{I}_{(a)}
\end{equation}
where $\sigma^{I}_{(a)}$ is a smooth representative of $\sigma^{I}$ at the leaf. In going between patches we perform a large gauge transformation 
\begin{equation}
    \sigma_{(a+1)}^{I}-\sigma_{(a)}^{I}=-n^{I}_{a}\cdot \dd\vec{\psi}\, ,
\end{equation}
where $\vec{\psi}$ are the toric coordinates on $M_5$ and $n^{I}_{a}\in (\mathbb{Z}^3)^*$. Regularity of the gauge transformation imposes that 
\begin{equation}
     n_a^{I}(\vv_a)=0\, .
\end{equation}
From the definition of the patchwise constants \eqref{eq:patchwiseconsts} it follows that $n_{a}^{I}$ constrains their form via
\begin{equation}
    n_a^{I}(V)=\alpha^{I}_{(a)}-\alpha^{I}_{(a+1)}
\end{equation}
For a well defined toric background one must therefore supply the toric fan and the patching data $n_a^{I}$ in order to fully define the global completion of the background.

For a closed leaf $\gamma_a$, defined by the intersection of two toric divisors $\cD_{a-1}$ and $\cD_{a}$, that is  $\gamma_{a}=\cD_{a-1}\cap \cD_{a}$, we have
\begin{equation}
    \int_{\gamma_a} \sigma^{I}= \frac{2\pi \alpha_{(a)}^I}{V_{a}^{-}}\, ,
\end{equation}
where we defined
\begin{equation}
    V^\pm_a=\det(\vv_a,\vv_{a\pm1},V)\, .
\end{equation}
Note that this is nothing but the holonomy of $\sigma^{I}$ around the closed loop. Therefore \eqref{eq:STU1+3} gives
\begin{equation}
 S_{\mathrm{D3}}^{(1+3;\{\gamma_a,I\})}
 =\frac{2\pi N\,\alpha^I_{(a)}}{V^-_a}\, .
\end{equation}

For the three-form we are interested in integrating it over divisors $\cD_a$ defined by a choice of toric vector $\vv_a$. Since the $\sigma^{I}$ are not globally well-defined in general the method used to compute similar integrals for the Sasaki--Einstein manifold requires modification. Instead one should use the patchwise extension in \cite{Colombo:2025yqy} or the relative equivariant localization in \cite{Cassani:2026teb,BenettiGenolini:2026cdw}. In the following we will pursue this second method, though the former can be shown to give the same results. 

To proceed we identify the integrand $C_{IJK}\sigma^{J}\wedge \dd \sigma^K$ as a Chern--Simons form with anomaly form $P_I=C_{IJK} \dd \sigma^{J}\wedge \dd \sigma^{K}$. On $\cD_a$ we have that $V\hook \dd \sigma^{I}=-\dd \alpha^{I}=0$ and so $\dd \sigma^{I}$ is equivariantly closed with respect to $\dd_V=\dd-V\hook$ with vanishing zero-form part. 
We want to find an equivariantly closed extension $\Phi_W^I$ of $\dd\sigma^{I}$ to a filling $W$ of $\cD_a$ with $\partial W=\cD_a$. Then $(0,C_{IJK}\Phi_W^{J}\wedge \Phi_W^{K})$ defines a relative equivariant class on $(\cD_a, W)$ and it follows that
\begin{equation}
    \int_{\cD_a}C_{IJK}\sigma^J\wedge \dd \sigma^{K}=\int_{W} C_{IJK}\Phi_{W}^{J}\wedge \Phi_W^{K}=\sum_{W^{V}}\frac{C_{IJK} \Phi_W^{J}\wedge \Phi_W^{K}}{e_V(\mathcal{N}_p)}\bigg|_{p}\, ,
\end{equation}
with $W^V$ denoting the fixed point set of $V$ in $W$ and $\mathcal{N}_p$ the normal bundle to the fixed point. We have restricted to isolated fixed points though one could extend this to bolts if necessary. 

We now need to explain how to perform the filling. For all of the geometries it is convenient to perform a disc filling. Let $\ell$ be a circle acting freely on $\cD_a$ with
\begin{equation}\label{eq:STUlpm}
l_{\mp}=\det(\vv_a,\vv_{a\mp1},\ell)=\pm 1\, .
\end{equation}
Then $B=\cD_a/ U(1)_{\ell}\cong S^2$. We may then take $W$ to be the disc bundle over $B$ obtained by filling the $\ell$-circles. Let $\nu$ denote the angular form, normalized such that $\ell \hook \nu=1$, and introduce a radial coordinate $r\in[0,1]$ on the disc. We take $\cD_a=\partial W= \{r=1\}$ and $B=\{ r=0\}$. Define the function $\tau^{I}$ which satisfies $\ell \hook \dd \sigma^{I}=-\dd\tau^I$. 
This is a global function on $\cD_a$. To see this note that $\ell\hook \dd \sigma^{I}$ is closed and globally defined, it is basic with respect to $\ell$ and must therefore descend to a closed one-form on $B\cong S^2$. Since $H^1(S^2)=0$ it must be exact and therefore $\tau^I$ is unique up to a constant. To evaluate it we use the local primitive on $U_{(a)}$ which gives
\begin{equation}\label{eq:taudef}
    \tau^{I}_a= \ell \hook \sigma_{(a)}^{I} +k^{I} \qquad k^{I}\in\mathbb{Z}\, .
\end{equation}
Near $\gamma_{a+1}$ the one-form $\sigma_{(a)}=\sigma_{(a+1)}+n_a\cdot \dd \psi$ is singular, but $\ell \hook \sigma_{(a)}=\ell\hook \sigma_{(a+1)}+n_a(\ell)$ is smooth which allows us to relate $\tau$ at the two leaves of $\cD_a$. 
The extension of the form $\dd \sigma^{I}$ to $W$ is 
\begin{equation}
    \Phi_{W}^{I}=\dd \sigma^{I}-\dd_{V}\big((1-r^2)\tau^{I} \nu\big)\, .
\end{equation}

On $W$ the vector field $V$ has two fixed points. The first is the centre of the disc at $r=0$ and at the leaf $\gamma_{a}$, and we denote this with a minus. The second is once again at the centre of the disc but now at the second leaf $\gamma_{a+1}$ and we denote this with a $+$. 
It is simple to compute the weights at the two fixed points, one finds
\begin{equation}
    w_{1 \pm}=\frac{\det(\vv_a,\vv_{a\pm1},V)}{\det(\vv_a,\vv_{a\pm1},\ell)}=\frac{V_{a}^{\pm}}{l_{\pm}}\, ,\qquad w_{2\pm}= \frac{\det(V,\ell, \vv_{a})}{\det(\vv_a,\vv_{a\pm1},\ell)}\equiv \frac{w}{l_{\pm}}\, ,
\end{equation}
where $w_1$ corresponds to the weight of the disc and $w_2$ for the base such that on $\cD_a$ we have $V=w_{1 \pm}\ell +w_{2\pm} \vv_{a\pm 1}\mod \vv_a$.

It now remains to evaluate the zero-form part of $\Phi_W^I$ at the two fixed points. The zero-form part at the fixed point is given by $\tau^I V\hook \nu$. Since at the leaf $\gamma_{a}$ $V$ is proportional to $\ell$ with weight $w_{1-}$ one has that the zero-form part at the two leaves is
\begin{equation}
    \Phi^{I}_{W}\Big|_{\text{zero-form on }\gamma_{a}}=w_{1 -} \tau^{I}\, ,\quad \Phi^{I}_{W}\Big|_{\text{zero-form on }\gamma_{a+1}}=w_{1 +} \tau^{I}\, .
\end{equation}
Using \eqref{eq:taudef} we may evaluate $\tau^{I}$ at the leaf and then the zero-form part of $\Phi_W^{I}$ reads
\begin{equation}
    \Phi^{I}_{W}\Big|_{\text{zero-form on }\gamma_{a}}=\alpha^{I}_{(a)}+w_{1-} k^{I}\, ,\quad \Phi^{I}_{W}\Big|_{\text{zero-form on }\gamma_{a+1}}=\alpha^{I}_{(a+1)}+w_{1+}\big(k^{I}+n^{I}_{a}(\ell)\big)
\end{equation}
Using this it is simple to compute the integral of $\Phi_W^{I}$, i.e. the flux $F^I$ through $B$, 
\begin{align}
    \frac{1}{2\pi}\int_B F^{I}_W&=\frac{\Phi^I_{W}\big|_{0, \gamma_{a}}-\Phi^I_{W}\big|_{0, \gamma_{a+1}}}{w}\nonumber\\
    &= - n_a^{I}(\vv_{a+1})+p_a k^{I}\, ,\label{eq:fluxB}
\end{align}
where we have used the determinant identity
\begin{equation}
    V_a^-+V_a^+ =w p_a\, ,
\end{equation}
and the values of $l_{\pm}$ in equation \eqref{eq:STUlpm}. This is manifestly integer for $k^{I}\in \mathbb{Z}$ and implies that $\sigma_{W}$ is a connection on a line bundle over $W$. The $k^I$ define a family of inequivalent lifts to $W$, and it tensors the line bundle on $W$ by that of the disc fibration. 

Finally we find that the integral of interest is given by
\begin{align}
    \frac{1}{(2\pi)^2} \int_{\cD_a}&C_{IJK}\sigma^{J}\wedge \dd \sigma^{K}=C_{IJK}\Bigg[ \frac{\Phi^{J}_{W}\Phi^{K}_{W}\big|_{0, \gamma_{a}}}{w_{1-}w_{2-}}+\frac{\Phi^{J}_{W}\Phi^{K}_{W}\big|_{0, \gamma_{a+1}}}{w_{1+}w_{2+}}\Bigg] \nn\\
    =& \, C_{IJK}\bigg[\frac{p_a \alpha^{J}_{(a)}\alpha_{(a)}^{K}}{V_a^+V_a^{-}}+\frac{2 \alpha_{(a)}^{J}n_a^{K}(\vv_{a+1})}{V_a^{+}}- \frac{l_+\, w\, n_a^{J}(\vv_{a+1})n_a^{K}(\vv_{a+1})}{V_a^+} \nonumber\\ 
    &\hspace{5.85cm}+k^{J}\big(p_ak^{K}-2 n_a^{K}(\vv_{a+1})\big)\bigg]
\end{align}
The final term depends on the filling through $k^{I}$ however, since $C_{IJK}$ is symmetric with no diagonal terms it is twice an integer; when exponentiating the brane action this will drop out. We therefore find that the probe action \eqref{eq:STU3+1} evaluates modulo $2\pi N$ to
\begin{equation}
\begin{split}\label{eq:STU3+1finalapp}
 S_{\mathrm{D3}}^{(3+1;\{\cD_a,I\})}
 &=-\pi N\,C_{IJK}\bigg[\frac{p_a \alpha^{J}_{(a)}\alpha_{(a)}^{K}}{V_a^+V_a^{-}}+\frac{2 \alpha_{(a)}^{J}n_a^{K}(\vv_{a+1})}{V_a^{+}}+ \frac{w n_a^{J}(\vv_{a+1})n_a^{K}(\vv_{a+1})}{V_a^+} \bigg]\,.
\end{split}
\end{equation}
This may be extended when there is no freely acting circle on $\cD_a$, i.e.\ for a lens space $L(p,q)$ with $q\not= \pm1 \mod p$ such a circle does not exist. One can adjust the argument suitably for this case and it is needed for the black saddle but we will not present it explicitly. One can find the result by rescaling $V_a^{pm}$ and $w$ by the $l_{\pm}$'s or equivalently start with the first line and insert the results above. 

\medskip

Implicitly we have chosen the compact cycles in the above formulae. The two divisors $\D_0$ and $\D_d$ at the ends of the fan, see figure \ref{fig:toricfan}, reach the conformal boundary and are therefore non-compact. Thus the wrapped D3-branes on $\cD_a\times L_I$ reach the boundary and are holographically dual to surface defects \cite{Chen:2023lzq}. As in the minimal case, we renormalize by background subtraction. The background we subtract with is obtained by taking the toric diagram with only vectors $\vv_0$ and $\vv_d$, taking the same Killing vector $V$ and the same boundary data. For the examples considered here the background reference geometry is thermal AdS$_5$. 

Since near the boundary the two integrands agree we may glue $\cD_a$ to $-\cD_{a}^{\text{ref}}$ along a cut-off surface which we then allow to go to infinity. The result is a compact toric three-manifold 
\begin{equation}
    X_a=\cD_a\cup (-\cD_a^{\text{ref}})\, .
\end{equation}
This has two leaves, one in $\cD_a$ and the other in $\cD_{a}^{\text{ref}}$. Thermal AdS is covered by a single regular gauge which we choose to be the same as the boundary patch of the five-dimensional geometry of interest so that the gluing is well defined. Let $n_a^{I}$ define the large gauge transformations between the boundary and the leaf of the spacetime. Define $\alpha_{(0)}^{I}=\alpha_{(d+1)}^{I}$ to be the value of $\alpha^{I}$ at the leaf of the reference geometry, which by construction is also the boundary value in the spacetime geometry. We may then use the formula in \eqref{eq:STU3+1finalapp} with our now compact divisor. For the divisor $\cD_0$ one takes $\vv_{a-1}=\vv_{d}$ (inside the reference background) and $\vv_{a+1}=\vv_{1}$ whilst for the divisor $\cD_{d}$ one takes $\vv_{a-1}=\vv_{d-1}$ and $\vv_{a+1}=\vv_{0}$ (inside the reference background).

Then we find
\begin{align}
    S_{\text{D3, ren}}^{(3+1; \{\cD_0,I\})}=\pi N C_{IJK}\bigg[\frac{p_0 \alpha_{(0)}^{J}\alpha_{(0)}^{K}}{V_0^+V_0^{-}}+\frac{2 \alpha_{(0)}^{J}n_0^{K}(\vv_{1})}{V_0^{+}}- \frac{ l_+\, w\, n_0^{J}(\vv_{1})n_0^{K}(\vv_{1})}{V_0^+}\bigg]\, ,\nonumber\\
    S_{\text{D3, ren}}^{(3+1; \{\cD_d,I\})}=\pi N C_{IJK}\bigg[\frac{p_d \alpha_{(d)}^{J}\alpha_{(d)}^{K}}{V_d^+V_d^{-}}+\frac{2 \alpha_{(d)}^{J}n_d^{K}(\vv_{0})}{V_d^{+}}- \frac{l_+\, w\, n_d^{J}(\vv_{0})n_d^{K}(\vv_{0})}{V_d^+}\bigg]\, ,
\end{align}
where one obtains an overall minus sign for the change of orientation. Note that on $\cD_0$ we have
\begin{align}
 V_0^{-}&=\det(\vv_0, \vv_d, V)\, ,\quad V_0^{+}=\det(\vv_0, \vv_1, V)\, ,\quad p_0=\det(\vv_{d}, \vv_0,\vv_1)\, ,\quad\nonumber\\
 w&=\det(\vv_0, V, \ell)\, ,\quad l_+=\det(\vv_0, \vv_1, \ell)\, ,
\end{align}
whilst for $\cD_d$ we have
\begin{align}
 V_d^{-}&=\det(\vv_d, \vv_{d-1}, V)\, ,\quad V_d^{+}=\det(\vv_d, \vv_0, V)\, ,\quad p_d=\det(\vv_{d-1}, \vv_d,\vv_0)\, ,\quad\nonumber\\
 w&=\det(\vv_d, V, \ell)\, ,\quad l_+=\det(\vv_d, \vv_0, \ell)\, .
\end{align}


\bibliographystyle{JHEP.bst}
\bibliography{Probes.bib}

\end{document}